\documentclass[12pt,letterpaper]{article}
\usepackage[margin=1in]{geometry}
\usepackage[T1]{fontenc}
\usepackage[utf8]{inputenc}
\usepackage{lmodern}
\usepackage{amsmath,amssymb,dsfont}
\usepackage{microtype}
\usepackage{graphicx,booktabs,array}
\usepackage{subcaption}
\usepackage{titlesec}
\usepackage[numbers,sort&compress]{natbib}
\usepackage{xcolor}
\usepackage{xurl}
\usepackage[pdfusetitle]{hyperref}
\definecolor{linkink}{RGB}{22,75,102}
\hypersetup{
  pdfkeywords={eye movement, medical image perception, active vision, Bayesian optimality, digital breast tomosynthesis},
  colorlinks=true, allcolors=linkink, bookmarksnumbered=true
}
\renewenvironment{abstract}{\subsection*{Abstract}}{\par}
\titleformat{\section}{\normalfont\Large\bfseries\raggedright}{\thesection}{0.7em}{}
\titleformat{\subsection}{\normalfont\normalsize\bfseries\raggedright}{\thesubsection}{0.7em}{}
\titlespacing*{\section}{0pt}{3ex plus 1ex minus .5ex}{1.4ex}
\titlespacing*{\subsection}{0pt}{2.6ex plus .7ex minus .3ex}{.8ex}
\DeclareCaptionFont{captiontext}{\fontsize{9}{11}\selectfont}
\renewcommand{\thesubfigure}{\Alph{subfigure}}

\newlength{\gridunit}
\newlength{\panelmax}
\newcommand{\setrowh}[1]{\setlength{\panelmax}{#1\textheight}}
\newcommand{\setgrid}[1]{\setlength{\gridunit}{\dimexpr(\linewidth+1.5mm)/#1\relax}}
\newcommand{\spanw}[1]{\dimexpr #1\gridunit-1.5mm\relax}
\newcommand{\pgap}{\hspace{1.5mm}}
\newcommand{\prow}{\par\vspace{2.5mm}}
\newcommand{\panel}[4][]{%
  \begin{subfigure}[t]{#3}%
    \phantomcaption\label{#2}%
    {\raggedright\sffamily\bfseries\thesubfigure\par}\vspace{.4mm}%
    \centering
    \if\relax\detokenize{#1}\relax
      #4%
    \else
      \begin{minipage}[c][#1][c]{\linewidth}%
        \centering\setlength{\panelmax}{#1}#4%
      \end{minipage}%
    \fi
  \end{subfigure}%
}

\title{Should I Drill or Should I Scan?\texorpdfstring{\\[4pt]\normalfont\fontsize{14.4}{18}\selectfont}{ }Optimal Visual Search Strategies in Volumetric Medical Images}
\author{Anqi Zhang\texorpdfstring{\textsuperscript{a,*}\qquad}{ and }Miguel P. Eckstein\texorpdfstring{\textsuperscript{a,b,c}}{}}
\date{}

\makeatletter
\renewcommand{\maketitle}{%
  \pdfbookmark[0]{\@title}{title}
  \begin{center}
  {\fontsize{20}{24}\selectfont\bfseries\@title\par}
  \vspace{16pt}
  {\fontsize{13}{16}\selectfont\@author\par}
  \vspace{8pt}
  \fontsize{9}{11.5}\selectfont
  \textsuperscript{a}Department of Psychological and Brain Sciences, University of California, Santa Barbara, CA 93106-9660\par
  \textsuperscript{b}Department of Electrical and Computer Engineering, University of California, Santa Barbara, CA 93106-9560\par
  \textsuperscript{c}Department of Computer Science, University of California, Santa Barbara, CA 93106-5110\par
  \vspace{5pt}
  \textsuperscript{*}Correspondence to \href{mailto:anqiz@ucsb.edu}{anqiz@ucsb.edu}
  \end{center}}
\makeatother

\begin{document}
\maketitle

\begingroup
\fontsize{10.95}{13.6}\selectfont
\begin{abstract}
Radiologists search through volumetric stacks of image slices for signs of disease. Because reading time is limited, radiologists develop efficient strategies. They scroll through slices while maintaining gaze (drilling), make multiple eye movements within a slice before advancing (scanning), or combine both. In breast images, they fixate more often on regions with higher contrast and low-spatial-frequency content. Unknown is what gives rise to these strategies and whether they optimize accuracy given the interaction between target/background properties and human peripheral visual processing. We assess the causal influence of search strategy on 3D target localization accuracy by instructing human observers to drill or scan (verified with eye-tracking) while searching with different targets and backgrounds. For explanation, we compare human accuracy to image-computable foveated models constrained to drill or scan. Critically, we develop a 3D Foveated Ideal Searcher (3D-FIS) and analyze its emergent strategies. Two experiments show drilling outperforms scanning for large (mass-like) targets and low-contrast (fatty) backgrounds, in which the target is detectable in the periphery. Scanning outperforms drilling for small (microcalcification-like) targets and high-contrast (dense) backgrounds. The third experiment shows drilling in dense regions outperforms drilling in fatty regions in the mixed-density images. These interactions are predicted by foveated models matched to human peripheral visibility. The 3D-FIS shows an emergent strategy of predominant drilling with high peripheral visibility, mixed drilling and scanning with low peripheral visibility, and predominant drilling in dense regions of mixed-density images. Together, these findings suggest that radiologists' 3D search strategies may reflect a rational attempt to optimize search accuracy.
\end{abstract}

\medskip
{\small\raggedright\noindent\textbf{Keywords}\quad eye movement \textperiodcentered{} medical image perception \textperiodcentered{} active vision \textperiodcentered{} Bayesian~optimality \textperiodcentered{} digital~breast~tomosynthesis\par}

\subsection*{Significance}
Radiologists view thousands of 3D image slices hourly to detect disease. To search efficiently, radiologists scroll through slices while maintaining gaze (drilling) or inspect different locations in a slice before scrolling (scanning). Radiologists fixate more often on high-contrast regions with denser fibroglandular tissues in breast images. We investigate whether these strategies serve a perceptual function, using eye-tracking experiments and statistical observers that model human visual processing and optimize eye movements and scrolling. Our findings suggest that radiologists' search strategies may result from the goal to optimize search accuracy. We propose a method to predict when drilling or scanning is the superior strategy. These findings can inform radiologist training, display design, and integration of artificial intelligence tools to assist radiologists.
\par
\endgroup
\clearpage
\section{Introduction}

Radiologists routinely examine medical images acquired as three-dimensional (3D) or tomosynthesis volumes and viewed as stacks of image slices, including computed tomography (CT), magnetic resonance imaging (MRI), 3D ultrasound, positron emission tomography (PET), and digital breast tomosynthesis (DBT). Over the past few decades, the numbers of imaging exams and slices per exam have increased considerably \cite{EffectsChangesMcDonald2015,OptimizingAnalysisAndriole2011,HiddenWorkloadLu2026}, but the number of radiologists has grown minimally \cite{ProjectedUSChristensen2025a}. Given rising workload and large 3D search spaces, time-pressed radiologists deploy specific eye movement strategies \cite{ScannersDrillersDrew2013,EffectExpertiseBertram2013,ComparingSearchAizenman2017,WhatEyeWolfe2022,ReadingFastPillai2026,QuantitativeMetricsAu2026} to efficiently scrutinize the images before reporting the location or absence of abnormalities (Fig.~\ref{fig:drill-scan}).

Radiologists who show higher search accuracy tend to scroll through slices while maintaining gaze (drilling strategy), whereas other radiologists make multiple eye movements within a single slice (scanning strategy) before scrolling to subsequent slices \cite{ScannersDrillersDrew2013,SearchLowcontrastBa2020,EffectTeachingVanDerGijp2017}. Alternating between both strategies is also common \cite{ComparingSearchAizenman2017,SearchLowcontrastBa2020,QuantitativeMetricsAu2026}. When patient images show regions with different spatial detail and contrast (e.g., dense vs. fatty tissue areas in breast images), radiologists fixate more frequently in low-spatial-frequency areas with high contrast \cite{HowMammographicALMousa2014}.

There is little understanding of what results in these search strategies, and whether they might arise as a functional byproduct of maximizing search accuracy given the biological constraints of human vision. Also unknown is whether the fixation efficiency of search strategies (i.e., the lowest number of fixations required to attain a certain accuracy) interacts with the statistical properties of the searched target and background. Previous studies \cite{EffectTeachingVanDerGijp2017,EvaluationSearchLago2018} did not isolate the effect of search strategy on localization accuracy, because time or fixation budgets were unequal, or eye tracking was not used to verify it.

A historically useful approach in vision science to understand human perceptual strategies and mechanisms is to compare human observer performance and strategy to those of a Bayesian ideal observer (BIO) that attains upper-bound performance \cite{ContributionsIdealGeisler2011,EfficiencyHumanBurgess1981,AdditionChannelMyers1987,MrChipsLegge1997,VisualSignalEckstein1996,OptimalEyeNajemnik2005,FoundationsImageBarrett2004}. The strategies of the BIO constrained by physiological properties of the human visual system can sometimes explain human strategy as ecologically rational \cite{AdditionChannelMyers1987,OptimalEyeNajemnik2005,ContributionsIdealGeisler2011,ProbabilisticComputationsEckstein2017}.

In the case of visual search, a BIO that incorporated foveation and optimal selection of eye movements and scrolls would let us test whether human eye movement patterns reflect optimal navigation in volumetric images. Najemnik and Geisler \cite{OptimalEyeNajemnik2005} first developed a Bayesian two-dimensional (2D) ideal searcher and showed how it accounts for many aspects of human eye movements during visual search~\cite{EyeMovementNajemnik2008,OptimalRewardNavalpakkam2010,OptimalHumanEckstein2015}, while other studies have reported departures from optimality~\cite{ActiveSearchVerghese2012,HumanVisualMorvan2012,ChoiceSaccadeAckermann2013}.

Critically, because the original ideal searcher \cite{OptimalEyeNajemnik2005} is not image-computable, it cannot directly capture the influence of intersaccadic correlations arising from background statistics (e.g., fatty vs. dense-type textures) of images \cite{OptimalVisualZhou2023}, which affect optimal fixation selection. It also does not model any scrolling strategy and thus cannot be applied to search with image stacks. Other studies have developed foveated 3D search models that scan and scroll, but are not Bayes-optimal \cite{FoveatedModelLago2021,UnderexplorationThreeDimensionalLago2021}.

We developed a 3D Foveated Ideal Searcher (3D-FIS) model that chooses the eye movement/scrolling action that maximizes search accuracy and takes into account the intersaccadic and interslice correlations (Fig.~\ref{fig:foveated-searcher}).

\begin{figure}[!t]
\centering
\setgrid{7}\setrowh{0.3}
\noindent\makebox[\linewidth][c]{%
  \panel{fig:drill-scan}{\spanw{3}}{%
    \includegraphics[width=\linewidth,height=\panelmax,keepaspectratio]{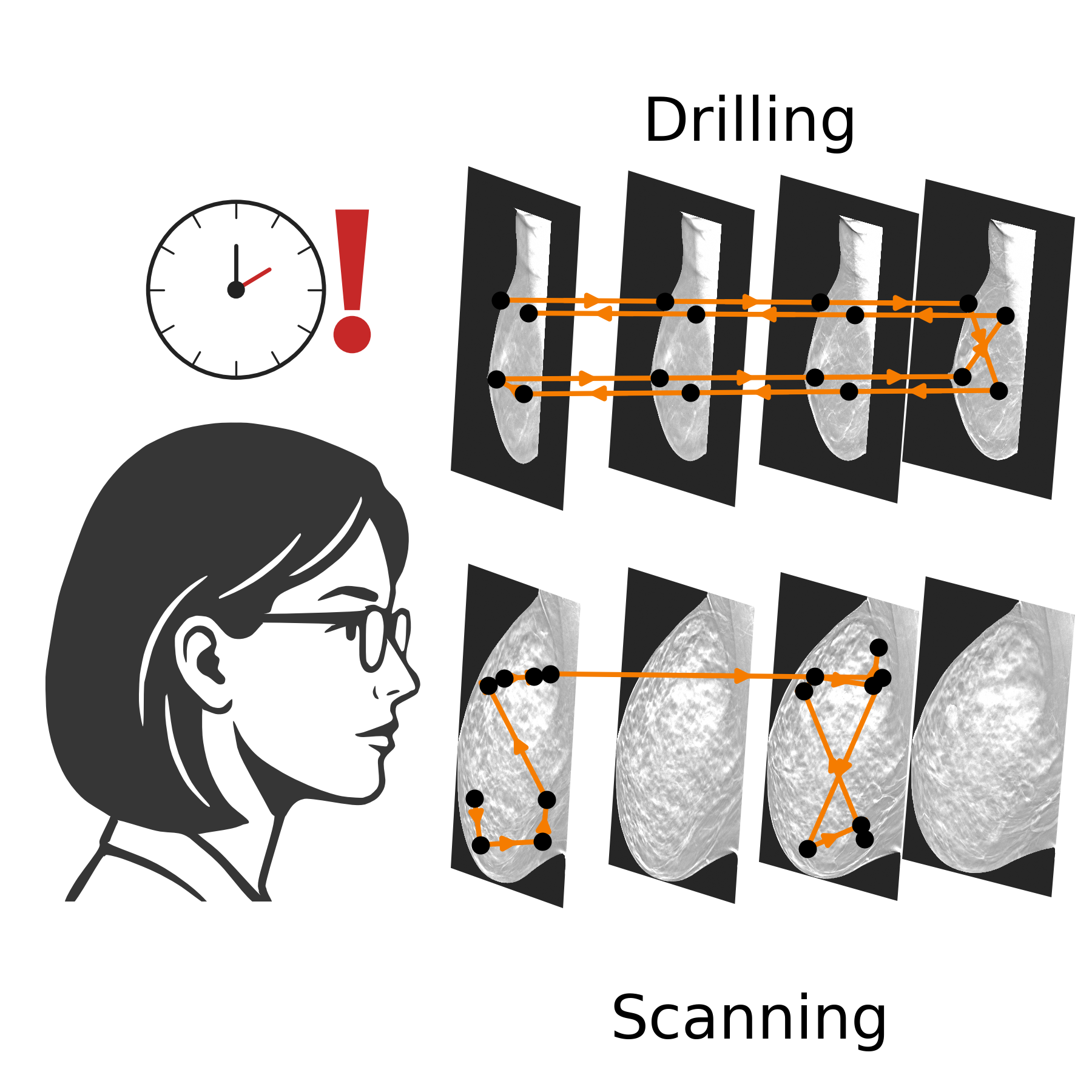}}\pgap
  \panel{fig:dense-fatty}{\spanw{2}}{%
    \includegraphics[width=\linewidth,height=\panelmax,keepaspectratio]{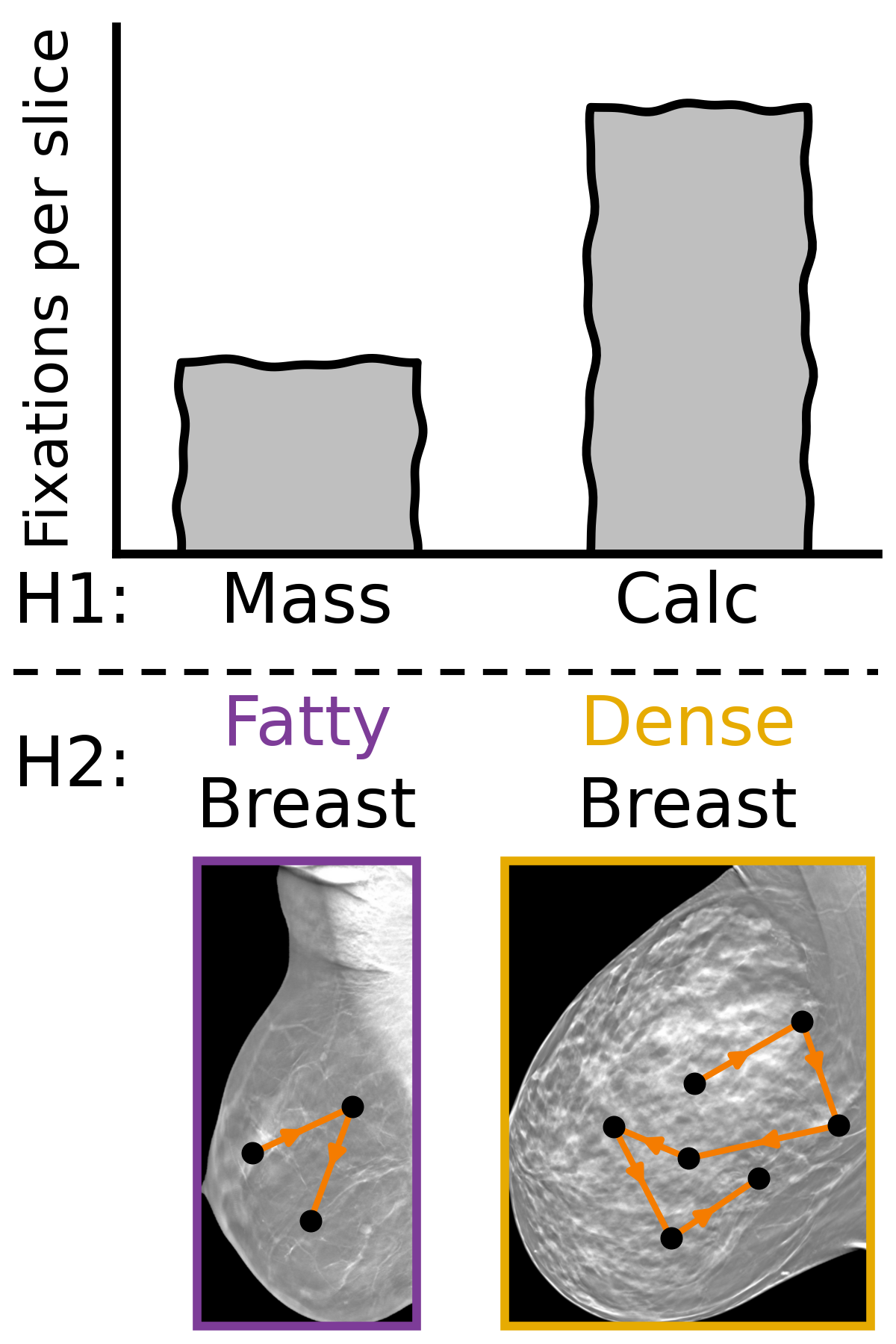}}\pgap
  \panel{fig:mix-fixation}{\spanw{2}}{%
    \includegraphics[width=\linewidth,height=\panelmax,keepaspectratio]{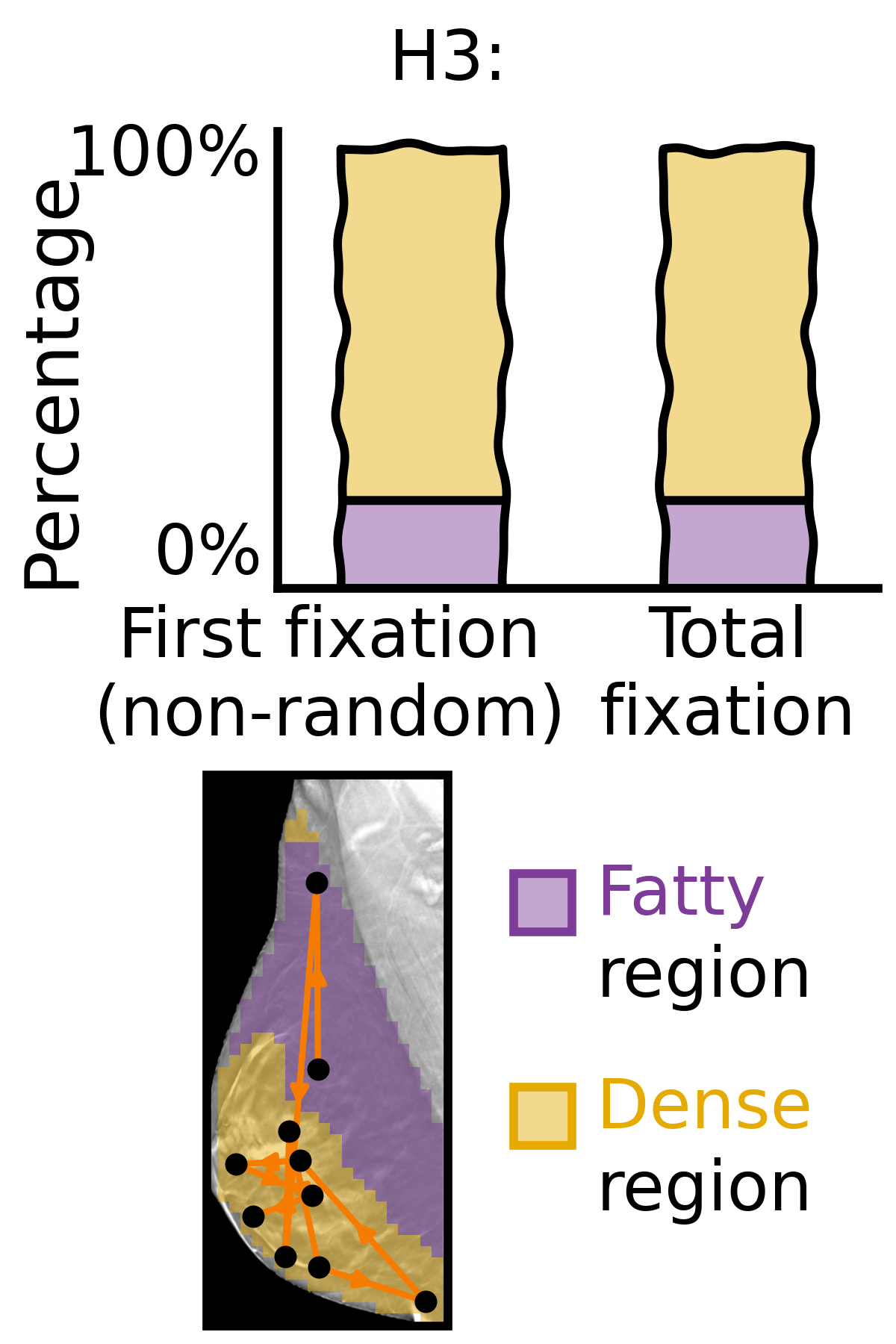}}}
\caption{Research problem and our hypotheses. (A) Radiologists' prototypical search strategies in 3D medical images: drilling and scanning. (B) Hypotheses that scanning is more fixation-efficient for small targets (H1) and in dense breast tissues (H2). (C) Hypothesis (H3) that fixating more in dense than fatty regions is a fixation-efficient search strategy in 3D.}
\label{fig:topic-hypothesis}
\end{figure}

\begin{figure}[!t]
\centering
\setgrid{1}\setrowh{0.32}
\noindent\makebox[\linewidth][c]{%
  \panel{fig:foveated-searcher}{\spanw{1}}{%
    \includegraphics[width=\linewidth,height=\panelmax,keepaspectratio]{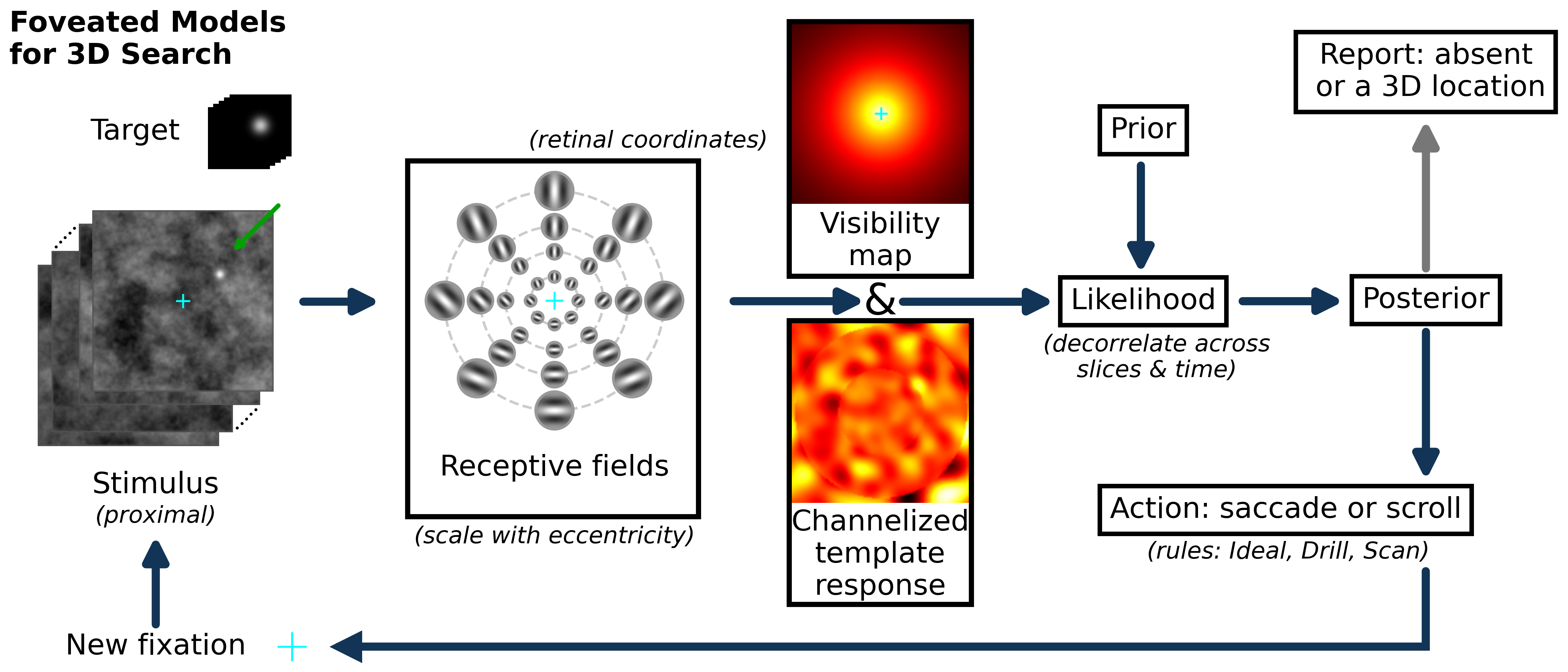}}}
\prow
\noindent\makebox[\linewidth][c]{%
  \panel{fig:localization-timeline}{\spanw{1}}{%
    \includegraphics[width=\linewidth,height=\panelmax,keepaspectratio]{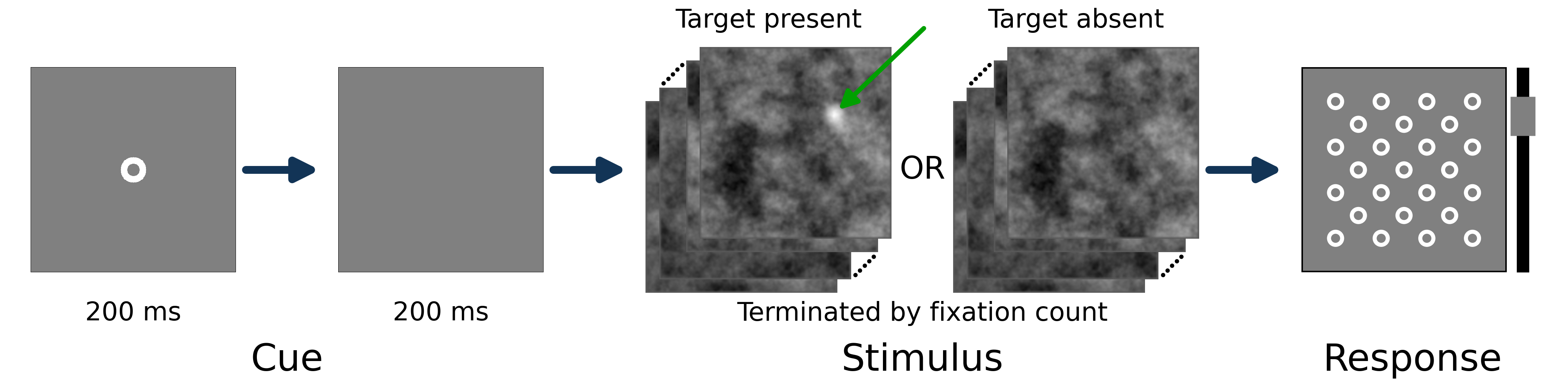}}}
\caption{Overview of search models and a search trial. (A) Conceptual illustration of our 3D foveated search models. Compared to drilling and scanning searchers, the 3D-FIS differs only in its action selection rule. (B) The timeline of our localization task. A green arrow highlights a Mass target. When participants reported target presence, they provided both a within-slice location and a slice range.}
\label{fig:model-task}
\end{figure}

The 3D-FIS allows us to understand how the optimal 3D search strategy changes with varied target signals or background textures. It also lets us compare the accuracy of foveated models and human observers following scanning or drilling strategies with the upper bound set by the 3D-FIS. Critically, we ask whether the 3D-FIS model might explain human observers' drilling and scanning in different scenarios as an approximation to the optimal strategy.

We hypothesize that for targets that are visible in the periphery, such as large targets or targets not masked by backgrounds (e.g., low-contrast backgrounds such as fatty breast tissue, Fig.~\ref{fig:dense-fatty}), drilling might be a fixation-efficient search strategy, while for targets hard to detect in the visual periphery, a scanning strategy and more fixations might be required to minimize misses. Note that a new fixation is counted whenever the observed slice changes, even if gaze stays at the same location on the monitor. We hypothesize that the 3D-FIS will show more drilling for larger targets and lower-contrast backgrounds, and more scanning for smaller targets and high-contrast backgrounds that mask the targets (e.g., dense tissue in breast images). Finally, we aim to explain why radiologists might fixate more often in dense than fatty regions (Fig.~\ref{fig:mix-fixation}) when images contain both background types \cite{HowMammographicALMousa2014}, and why radiologists' fixation patterns have a higher fractal dimension in denser breasts \cite{FractalAnalysisAlamudun2017}. We hypothesize that these observed dissociations are a byproduct of optimizing search accuracy by foveating more frequently on regions where target visibility falls off faster with eccentricity.

To test the causal influence of drilling and scanning on human localization accuracy and its interaction with target peripheral visibility, we conducted three psychophysics experiments (Fig.~\ref{fig:localization-timeline}) with practiced non-radiologist participants. We used synthetic targets and backgrounds with known statistical distributions for which the optimality of the 3D-FIS can be established, while capturing essential aspects of targets and backgrounds in breast images.

We evaluated localization accuracy of drilling and scanning strategies for human observers and foveated models and the strategies of the 3D-FIS. Our first experiment measured whether strategy interacted with target type. Observers drilled and scanned to search for a large, peripherally visible target that mimics a breast mass and, separately, a small target with low peripheral visibility that mimics a microcalcification. The second experiment used an intermediate-sized target in synthetic fatty or dense backgrounds. Then we assessed how the accuracy of different search strategies in human observers and foveated models interacted with background type. In our third experiment, observers searched for an intermediate-sized target in backgrounds with both fatty and dense regions. On each trial, observers were instructed to drill exclusively in either fatty or dense regions. We assessed human and model performance in these conditions, whether the 3D-FIS drills, and whether it does so in dense regions.

\section{Results}

\subsection{The 3D Foveated Ideal Searcher}

The 3D-FIS processes an image through a primary visual cortex (V1) model with receptive fields that scale with retinal eccentricity to capture the degradation in the visual periphery, optimally combines the information channels into templates, and then computes log-likelihood ratios (LLRs) from template responses, covariance structure, and target visibility by eccentricity. By either eye movement or scrolling, it chooses the next fixation that maximizes the expected probability that the maximum a posteriori (MAP) location after the fixation corresponds to the target location. In computing the expected probabilities, the model takes into account intersaccadic \cite{OptimalVisualZhou2023} and interslice correlations among observations from the 3D statistics of the background (Fig.~\ref{fig:foveated-searcher}). Incorporating these correlations into the 3D-FIS requires frequently inverting large-dimensional matrices (2\,000 $\times$ 2\,000) per candidate fixation, which is the major challenge for developing and testing the model. For mathematical details, see the Methods subsection \nameref{sec:foveated-models}.

To predict human performance, we also evaluated fixed-strategy models (FSM), a driller and a scanner, that have the same dependence on retinal eccentricity and combinations of V1 channels as the 3D-FIS but in which fixation selection followed a drilling or scanning strategy.

\subsection{Search strategies for targets of different sizes}

Informed by the foveated search models, we first investigated how target size interacts with the resulting accuracies of drilling and scanning strategies. We compared two targets: the large mass-like target (Mass) subtended an angle of 1.25$^\circ$ $\times$ 1.25$^\circ$, while the small microcalcification-like target (Calc) subtended an angle of 0.0625$^\circ$ $\times$ 0.0625$^\circ$ (Fig.~\ref{fig:mass-calc-stimulus}). Each slice of the targets followed a Gaussian profile, with standard deviations (SD) of 0.208$^\circ$~and 0.010$^\circ$, respectively. Targets were added to $f^{-2.8}$-filtered 3D white noise backgrounds, with the exponent of their power spectra matched to that of 2D mammograms \cite{MammographicStructureBurgess1999,StatisticalNatureHeine1999,MammographicTextureCastella2008} and DBT images \cite{ComparisonPowerEngstrom2009,NPSComparisonChen2011}.

We measured the two targets' visibility in twelve participants, using yes/no detection with 200~ms presentation, 50\% prevalence, and target conditions counterbalanced. Possible target locations were blocked, spatially cued, and at different retinal eccentricities (verified with an eye tracker). The Mass target was more visible in the periphery than the Calc target (Fig.~\ref{fig:mass-calc-pc}; Mass vs. Calc, proportion correct with optimal criterion, $p = 0.507$ for an eccentricity of 0, and $p < 0.001$ for eccentricities $>0$), consistent with previous studies \cite{RoleExtrafovealEckstein2017,VariationsFunctionalEbner2017,MeasurementUsefulLago2020,MedicalImageLago2021,GreaterBenefitsKlein2024,RelatingPerceivedKlein2026}. The $p$ values for psychophysical experiments were calculated with a two-level (participants and trials), participant-paired bootstrap. See the Methods subsection \nameref{sec:stat-method} for details of statistical analysis.

\begin{figure}[p]
\centering
\setgrid{4}\setrowh{0.22}
\noindent\makebox[\linewidth][c]{%
  \begin{minipage}[t]{\spanw{1}}
    \panel{fig:mass-calc-stimulus}{\spanw{1}}{%
      \includegraphics[width=\linewidth,height=\panelmax,keepaspectratio]{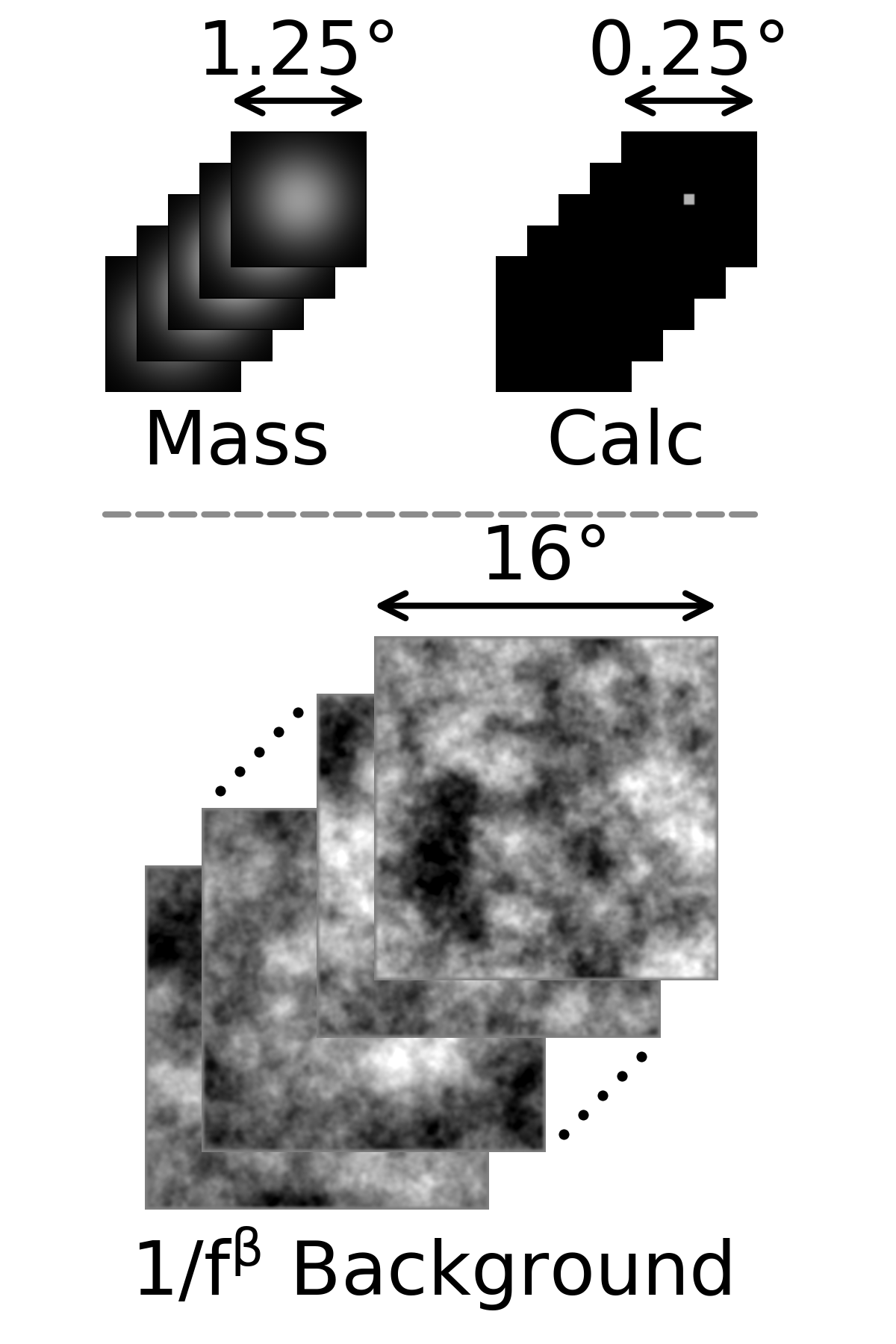}}\par\vspace{2.5mm}
    \panel{fig:mass-calc-pc}{\spanw{1}}{%
      \includegraphics[width=\linewidth,height=\panelmax,keepaspectratio]{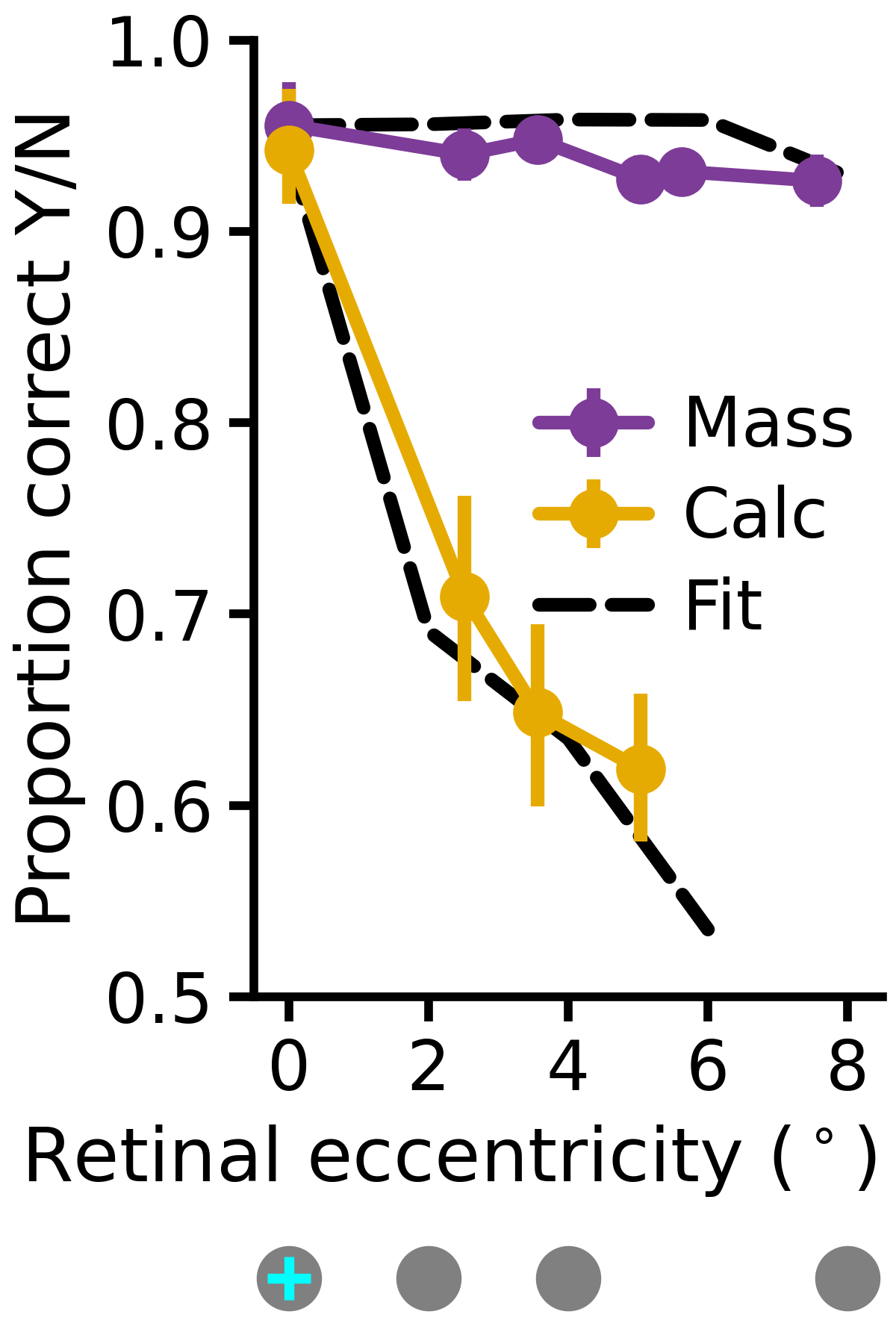}}%
  \end{minipage}\pgap
  \begin{minipage}[t]{\spanw{3}}
    \panel{fig:mass-calc-perf}{\spanw{3}}{%
      \includegraphics[width=\linewidth,height=\panelmax,keepaspectratio]{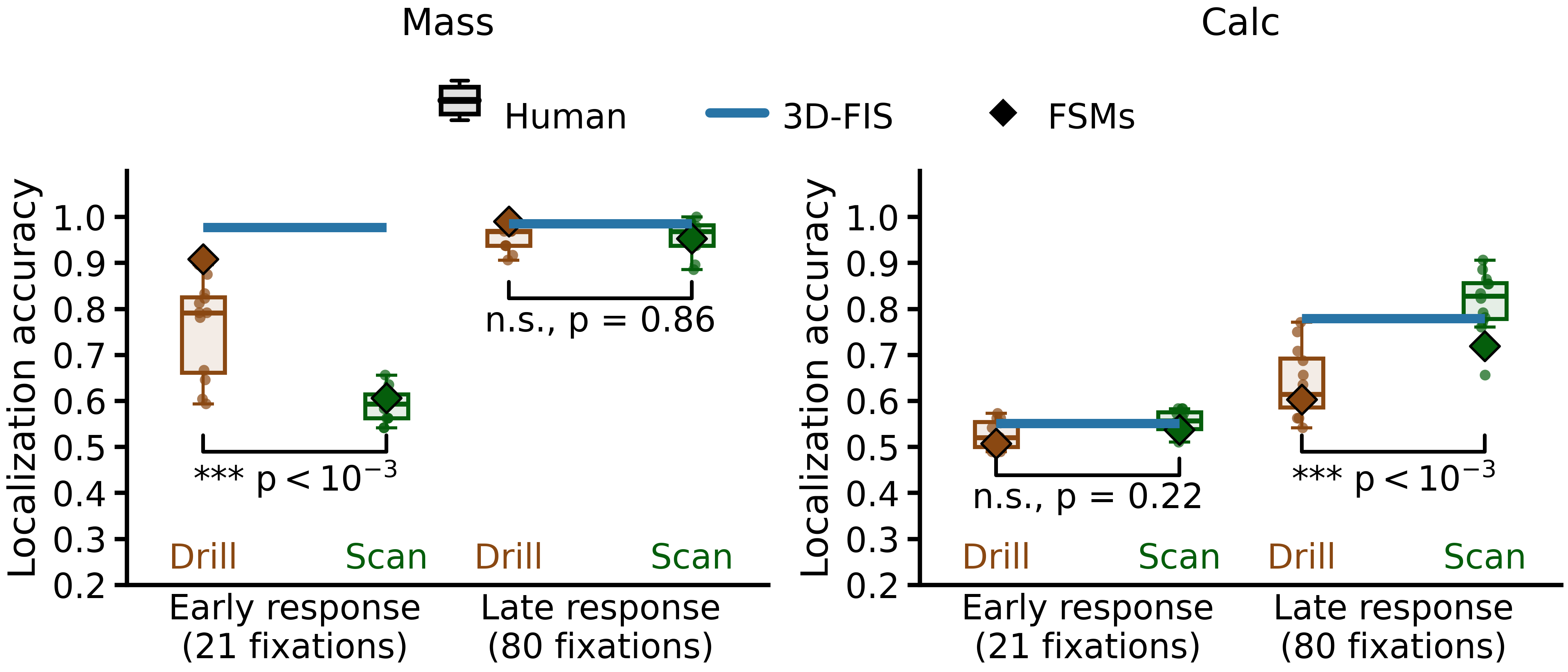}}\par\vspace{2.5mm}
    \panel{fig:mass-calc-aulroc}{\spanw{3}}{%
      \includegraphics[width=\linewidth,height=\panelmax,keepaspectratio]{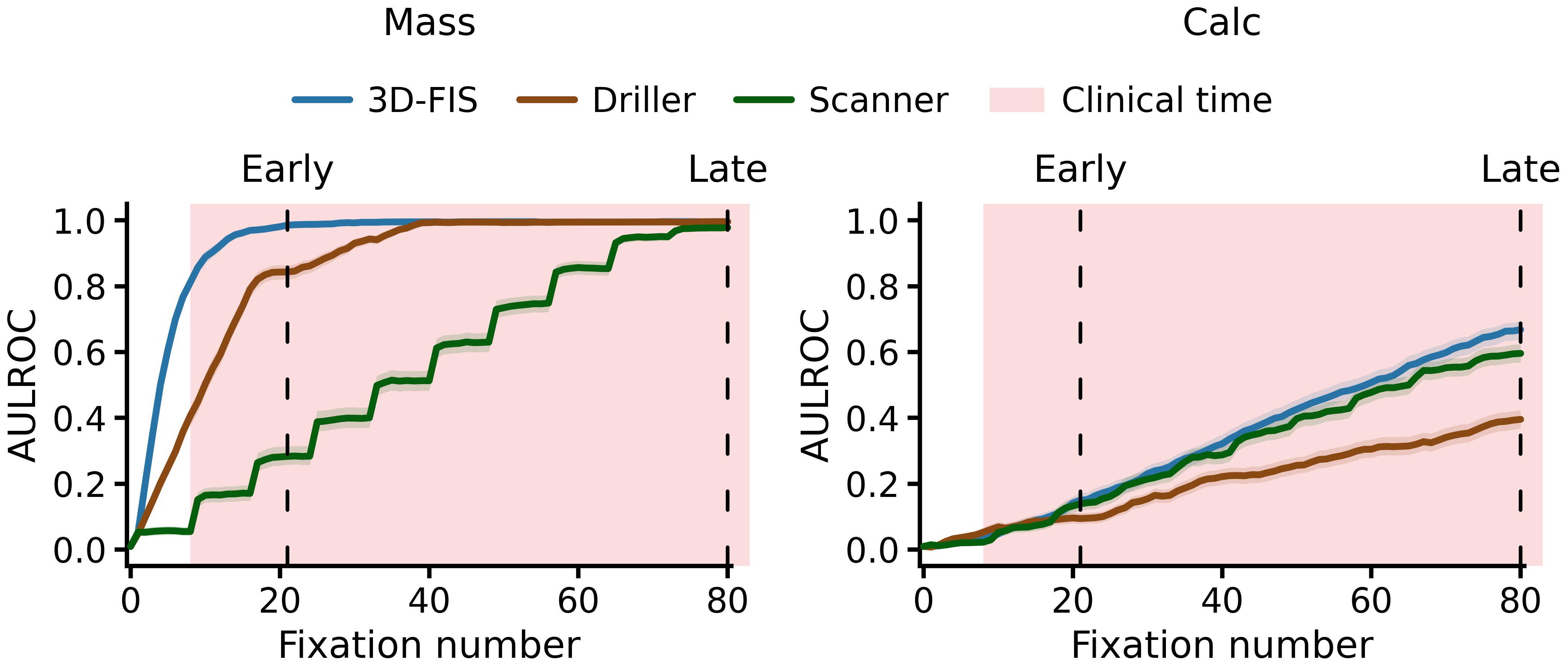}}%
  \end{minipage}}
\prow
\noindent\makebox[\linewidth][c]{%
  \panel[43mm]{fig:mass-calc-ideal-fix}{\spanw{2.5}}{%
    \includegraphics[width=\linewidth,height=\panelmax,keepaspectratio]{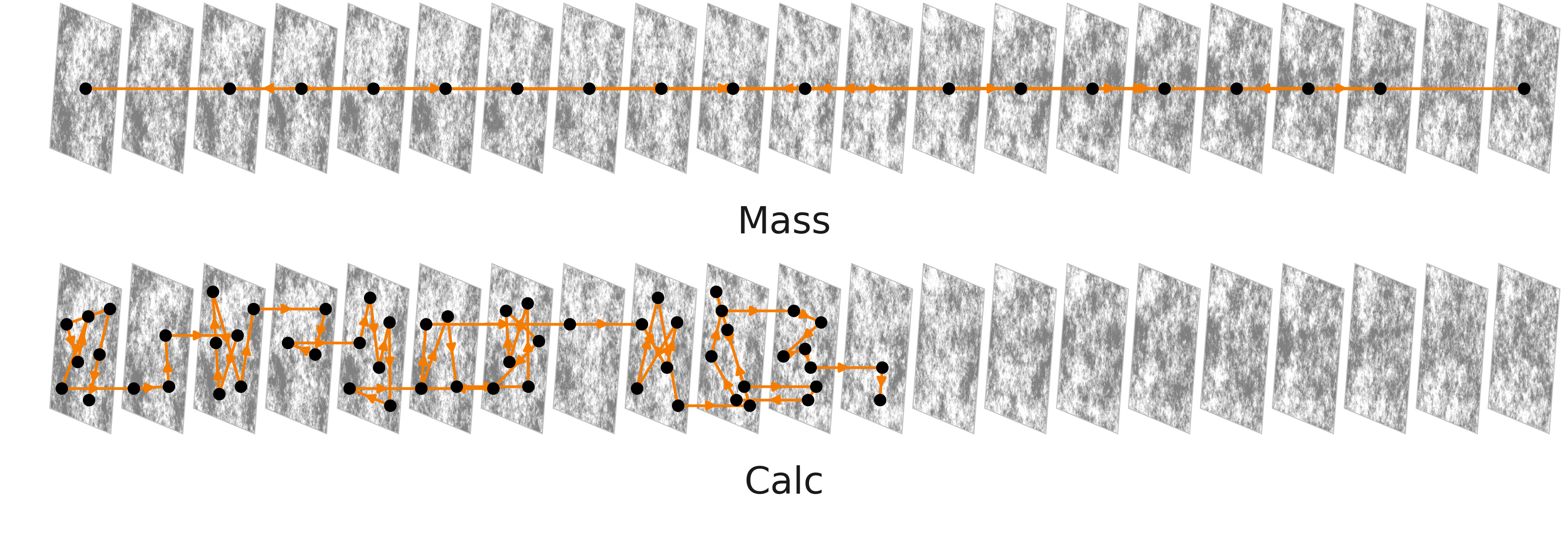}}\pgap
  \panel{fig:mass-calc-ideal-act}{\spanw{0.75}}{%
    \includegraphics[width=\linewidth,height=\panelmax,keepaspectratio]{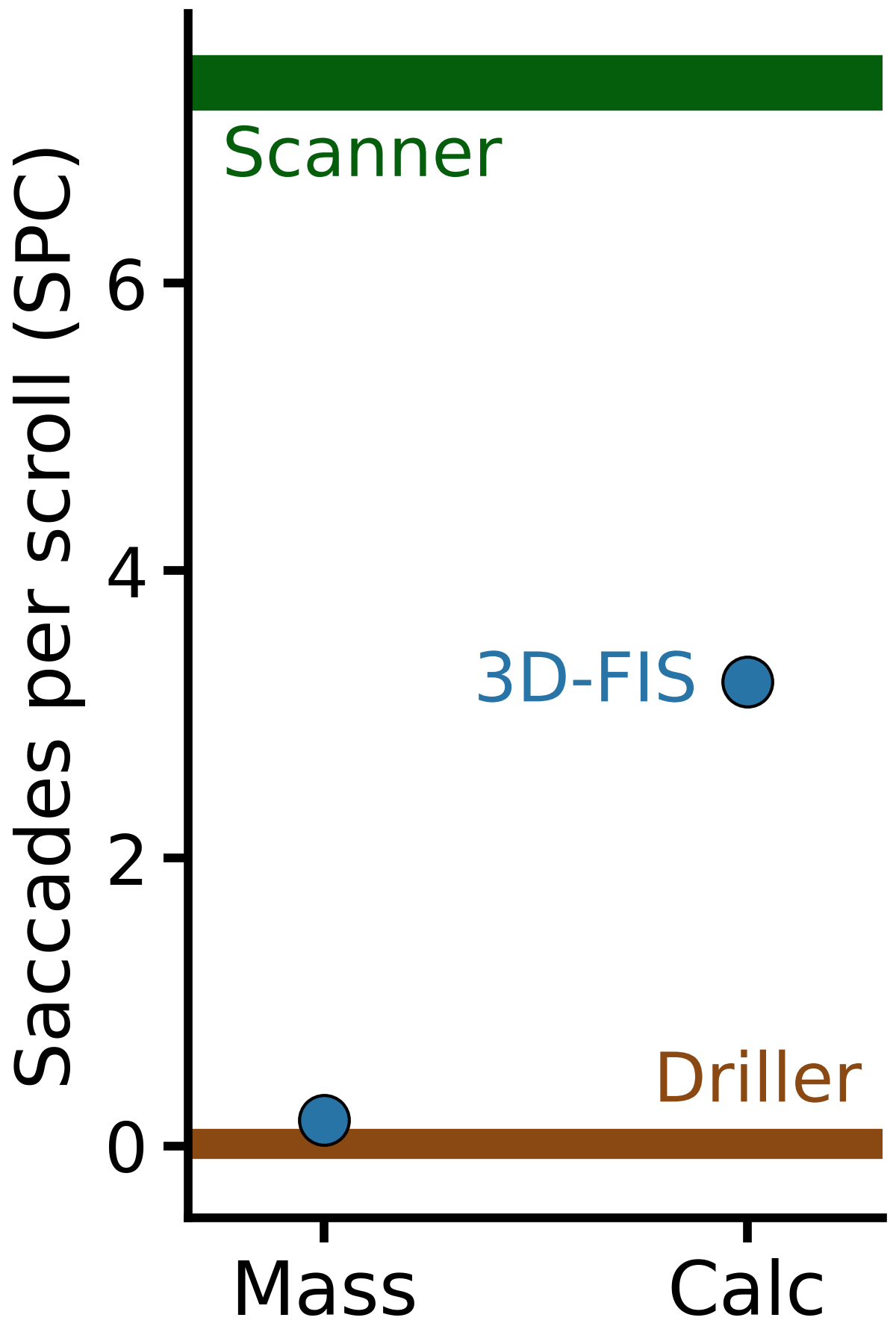}}\pgap
  \panel{fig:mass-calc-ideal-cover}{\spanw{0.75}}{%
    \includegraphics[width=\linewidth,height=\panelmax,keepaspectratio]{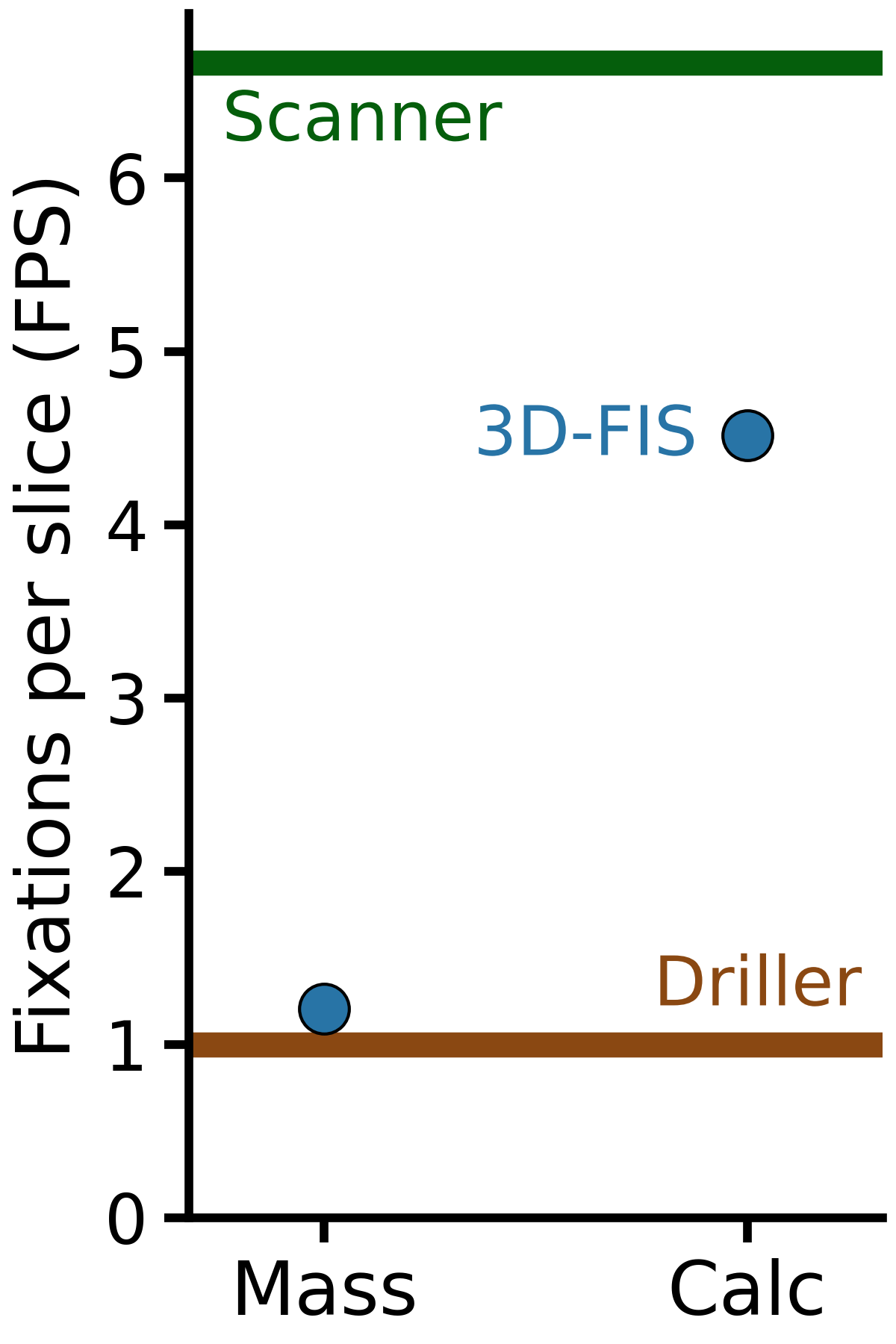}}}
\caption{Human and model search strategy and performance for the Mass and Calc targets. (A) Targets and background. (B) Proportion correct with optimal criterion for detecting Mass and Calc targets as a function of retinal eccentricity. Error bars indicate confidence intervals with two-level (participant, trial) bootstrapping. (C) Human and model search performance for Mass and Calc targets. (D) Area under the localization receiver operating characteristic (AULROC) as a function of fixation number with bootstrap confidence intervals. True positives must localize the target precisely. Dashed vertical lines mark the early (21) and late (80) fixation points used for human comparison. (E) Examples of fixation sequences of the 3D-FIS model for Mass (top) and Calc (bottom) targets. (F) Saccades per scroll of the 3D-FIS model for Mass and Calc targets, at the fixation number that reaches 90\% of the maximum proportion correct. (G) The number of fixations per slice of the 3D-FIS model for Mass and Calc targets for the first 20 fixations. In (F) and (G), horizontal lines show the driller and scanner values across both targets. Error bars for the 3D-FIS model are omitted due to minimal uncertainty.}
\label{fig:mass-calc}
\end{figure}

The 12 participants searched for and localized the Mass or Calc target while instructed to use a drilling or scanning strategy (Fig.~\ref{fig:localization-timeline}). In the drilling condition, observers were required to fixate at one drilling axis at a time, with four drilling axes in total. In the scanning condition, observers were required to make eight fixations in every other slice. Real-time eye tracking enforced and verified the search strategies: in drilling, gaze drifting more than 2.0$^\circ$~from the drilling axis paused the task, and in scanning, scrolling advanced only after eight within-slice fixations (Fig.~\ref{fig:mass-calc-human-strat}). We quantify strategies with saccades per scroll (SPS) and fixations per slice (FPS).

We evaluated perceptual decision accuracy at two fixation numbers during the search. After 21 fixations, a search trial was paused, and observers made a first perceptual judgment (early response). Subsequently, they continued searching and made a second judgment after 80 fixations (late response). Observers responded target absent or by selecting a 3D target location for a target-present decision.

\subsection{Drilling is more fixation-efficient for large, peripherally visible targets while scanning is more fixation-efficient for small, peripherally less visible targets}

For the Mass target that is more visible in the periphery, human observers attained higher localization accuracy (proportion of trials in which the target is correctly localized or correctly reported absent) for the early responses by drilling than by scanning ($p < 0.001$, Fig.~\ref{fig:mass-calc-perf}). With extended search (late response), humans attained near-perfect accuracy irrespective of strategy (Fig.~\ref{fig:mass-calc-perf}; mean accuracy: drilling, 95.5\%; scanning, 95.8\%). Both the 3D-FIS and the FSMs have target visibility matched to human participants (Fig.~\ref{fig:mass-calc-pc}). These dissociations in both the FSMs and humans mainly lie in the hit rate rather than the correct rejection rate (Fig.~\ref{fig:mass-calc-all2}). The driller FSM attains higher search accuracy than the scanner FSM for early responses (Fig.~\ref{fig:mass-calc-perf}; $p < 0.001$), but has lower accuracy than that of the 3D-FIS ($p < 0.001$). The FSMs attain near-perfect accuracy for both search strategies for late responses.

In contrast to the Mass target, for the smaller Calc target, which is less visible in the periphery, early responses showed low and comparable accuracy between drilling and scanning for humans, the FSMs, and the 3D-FIS. Importantly, late responses showed higher accuracy by scanning than by drilling for both humans and FSMs (Fig.~\ref{fig:mass-calc-perf} and \subref{fig:mass-calc-aulroc}; both $p < 0.001$). Human scanning accuracy did not differ from 3D-FIS ($p = 0.139$), whereas the scanner FSM has lower accuracy than the 3D-FIS ($p < 0.001$).

\subsection{Predominant drilling is optimal for the Mass target while a combination of drilling and scanning is optimal for the Calc target}

To understand how the optimal search strategy compares to drilling and scanning strategies over the course of search, we assessed whether the fixation strategy of the 3D-FIS varies with target type. The saccades per scroll and fixations per slice of the 3D-FIS match those of a drilling strategy for the Mass target, and become closer to those of a scanner for the Calc target (Fig.~\ref{fig:mass-calc-ideal-fix}--\subref{fig:mass-calc-ideal-cover}; see Movies~\ref{mv:3dfis-mass} and~\ref{mv:3dfis-calc} for examples). To quantify the strategies, we calculated a normalized position $R$ along the drilling–scanning axis with respect to a strategy metric $M$ in~\eqref{eq:strat-metric-position}, where position values near 0 and 1 indicate drilling-like and scanning-like strategies, respectively. Each measure was averaged across all trials. For the Mass target, $R(\mathrm{SPS})=0.024$ and $R(\mathrm{FPS})=0.036$, indicating predominant drilling. For the Calc target, $R(\mathrm{SPS})=0.440$ and $R(\mathrm{FPS})=0.620$, indicating a combination of scanning and drilling.

\subsection{Search strategies for varying background textures}

If peripheral visibility determines optimal search strategy, changes in background texture that change target peripheral visibility may also influence the relative advantage of drilling and scanning. Therefore, we investigated how the spatial frequency and contrast of a background interact with the fixation efficiency of drilling and scanning strategies. We aligned target size, background power exponents and contrast with images in the Breast Cancer Screening--Digital Breast Tomosynthesis (BCS-DBT) dataset \cite{DataSetBuda2021}. We selected extremely fatty and dense DBT images (examples in Fig.~\ref{fig:DBT-target-background}) and computed their per-slice and interslice power-law exponents and contrasts to create power-law noise backgrounds (Fig.~\ref{fig:fatty-dense-stimulus}). The target was an intermediate-sized Gaussian profile with a size of 0.40$^\circ$ $\times$ 0.40$^\circ$~spanning six slices. Each slice of the target had an SD of 0.20$^\circ$.

\begin{figure}[p]
\centering
\setgrid{4}\setrowh{0.22}
\noindent\makebox[\linewidth][c]{%
  \begin{minipage}[t]{\spanw{1}}
    \panel{fig:fatty-dense-stimulus}{\spanw{1}}{%
      \includegraphics[width=\linewidth,height=\panelmax,keepaspectratio]{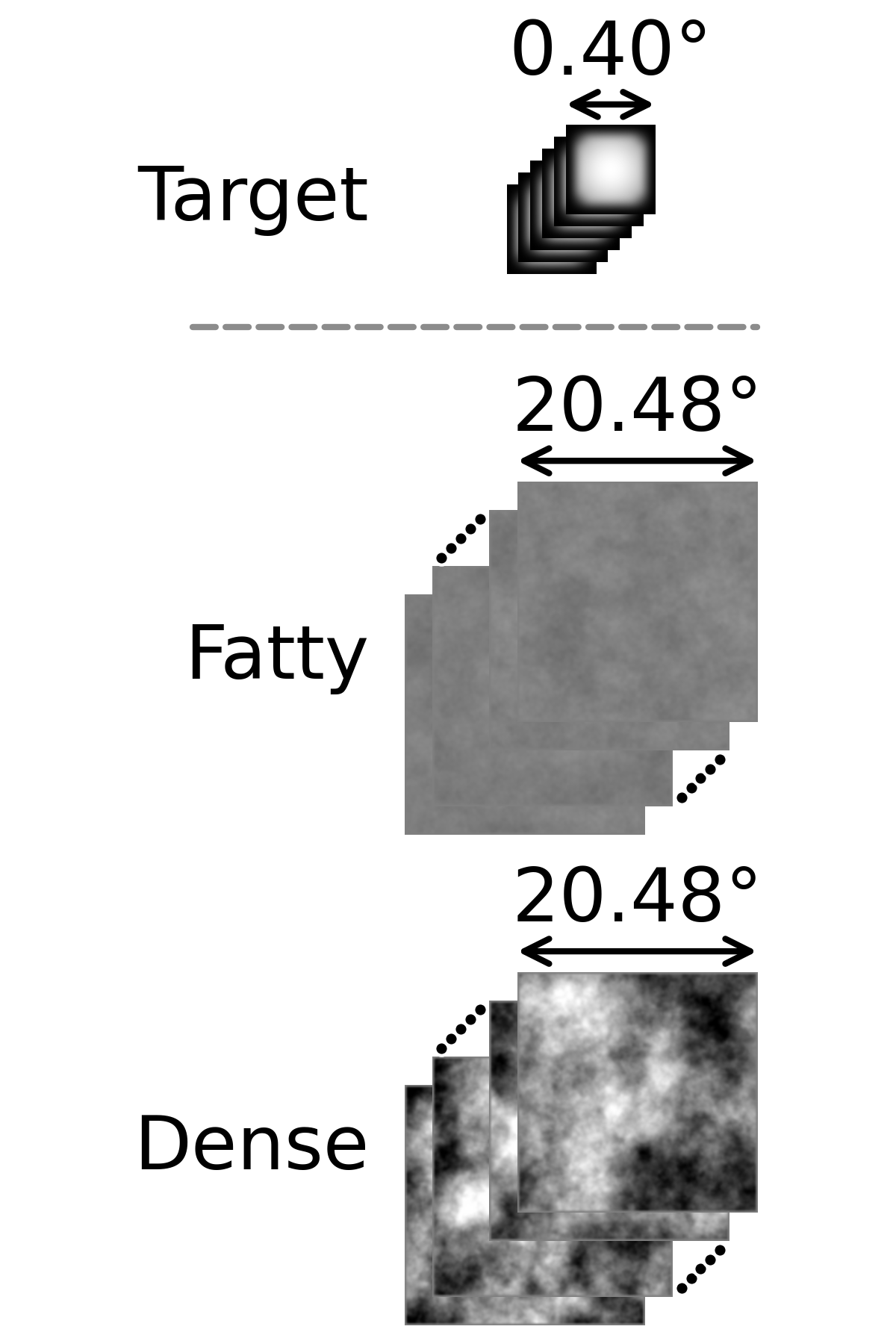}}\par\vspace{2.5mm}
    \panel{fig:fatty-dense-pc}{\spanw{1}}{%
      \includegraphics[width=\linewidth,height=\panelmax,keepaspectratio]{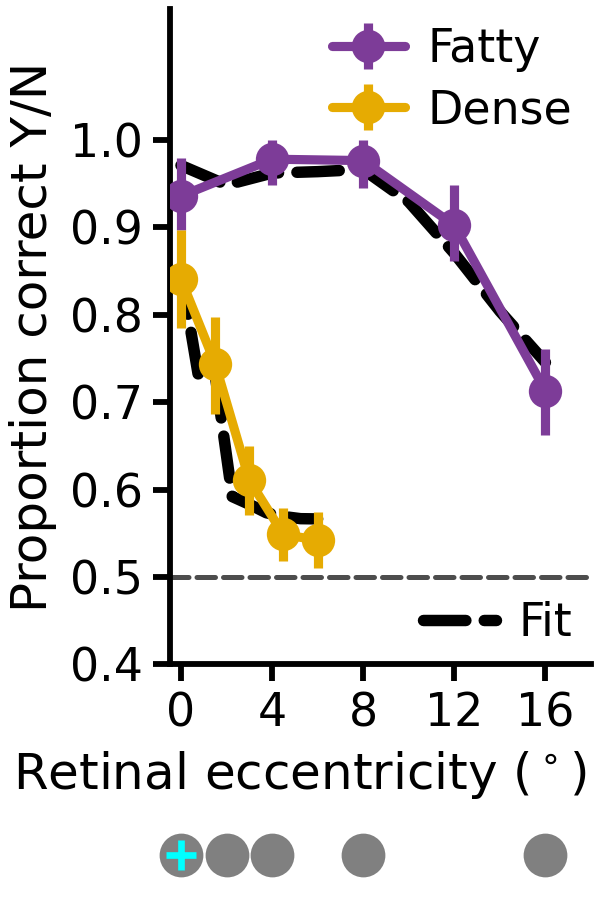}}%
  \end{minipage}\pgap
  \begin{minipage}[t]{\spanw{3}}
    \panel{fig:fatty-dense-perf}{\spanw{3}}{%
      \includegraphics[width=\linewidth,height=\panelmax,keepaspectratio]{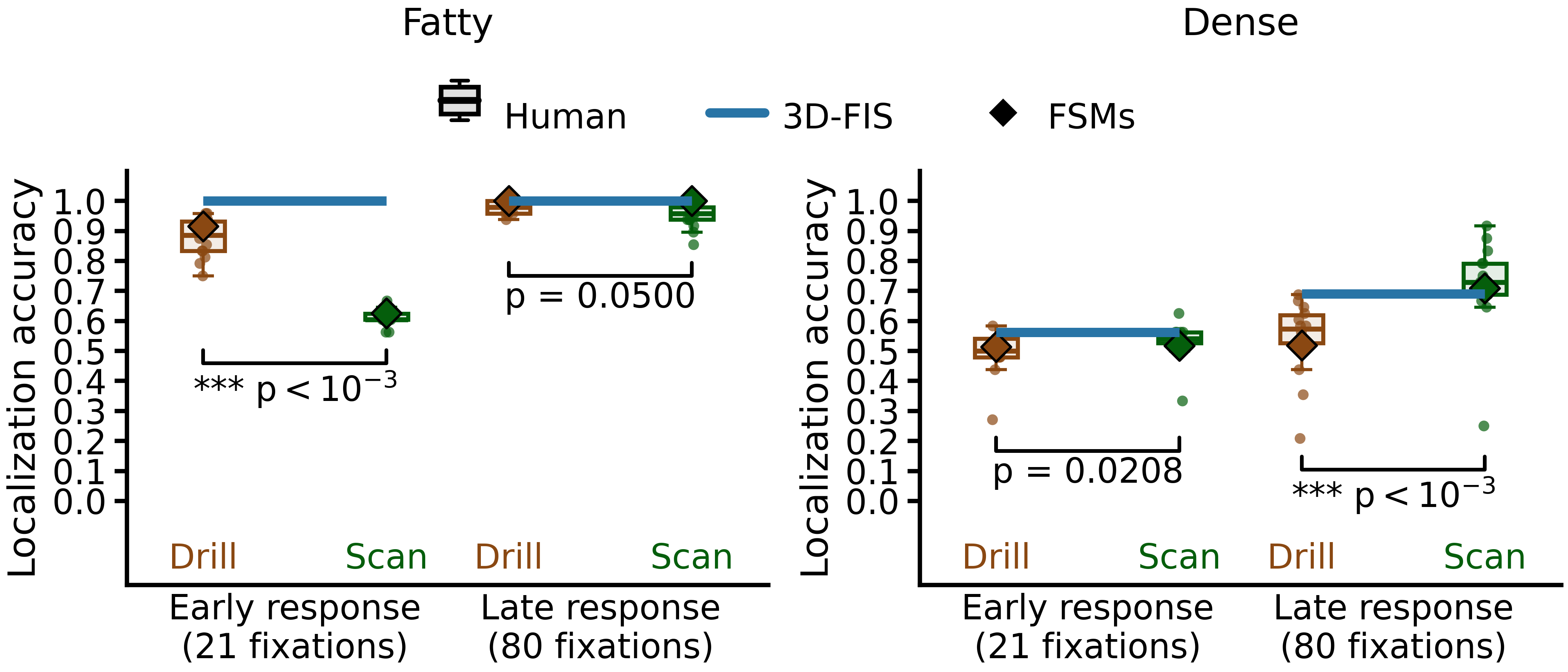}}\par\vspace{2.5mm}
    \panel{fig:fatty-dense-aulroc}{\spanw{3}}{%
      \includegraphics[width=\linewidth,height=\panelmax,keepaspectratio]{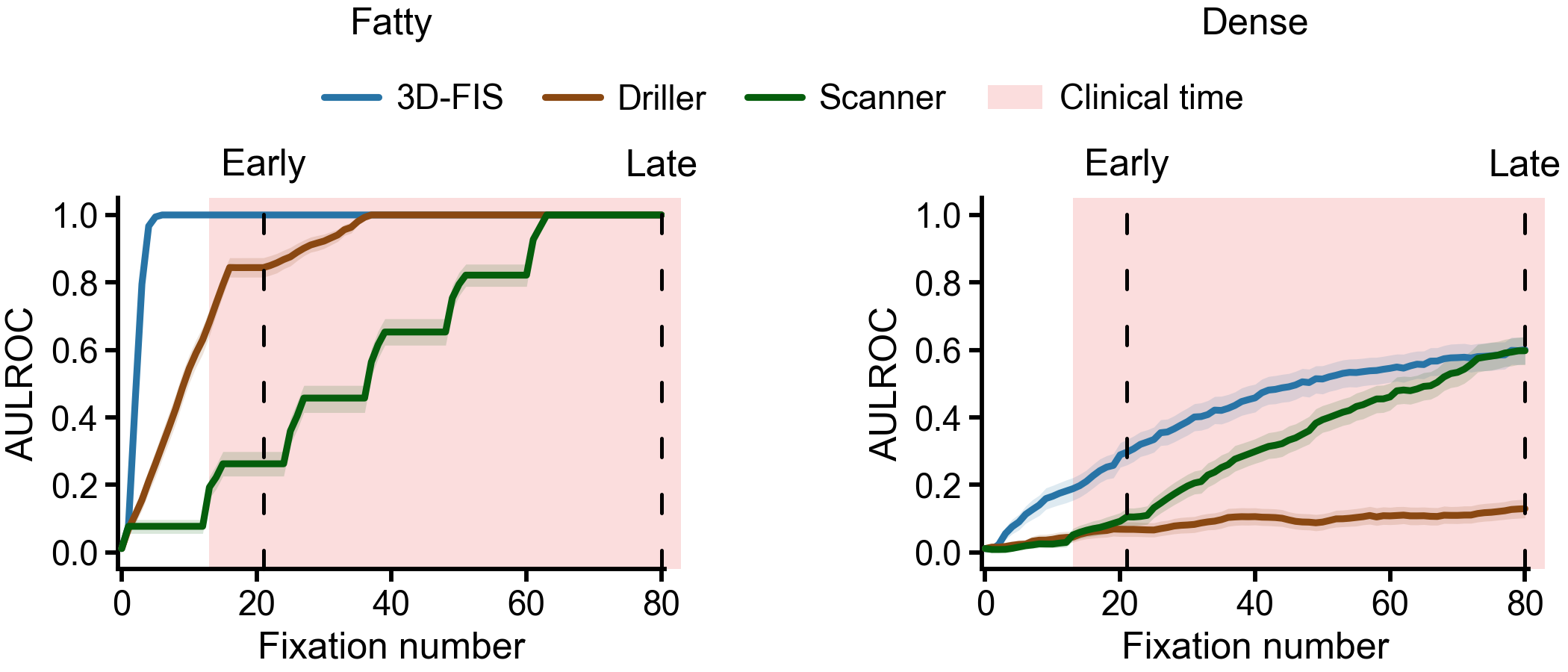}}%
  \end{minipage}}
\prow
\noindent\makebox[\linewidth][c]{%
  \panel[43mm]{fig:fatty-dense-ideal-fix}{\spanw{2.5}}{%
    \includegraphics[width=\linewidth,height=\panelmax,keepaspectratio]{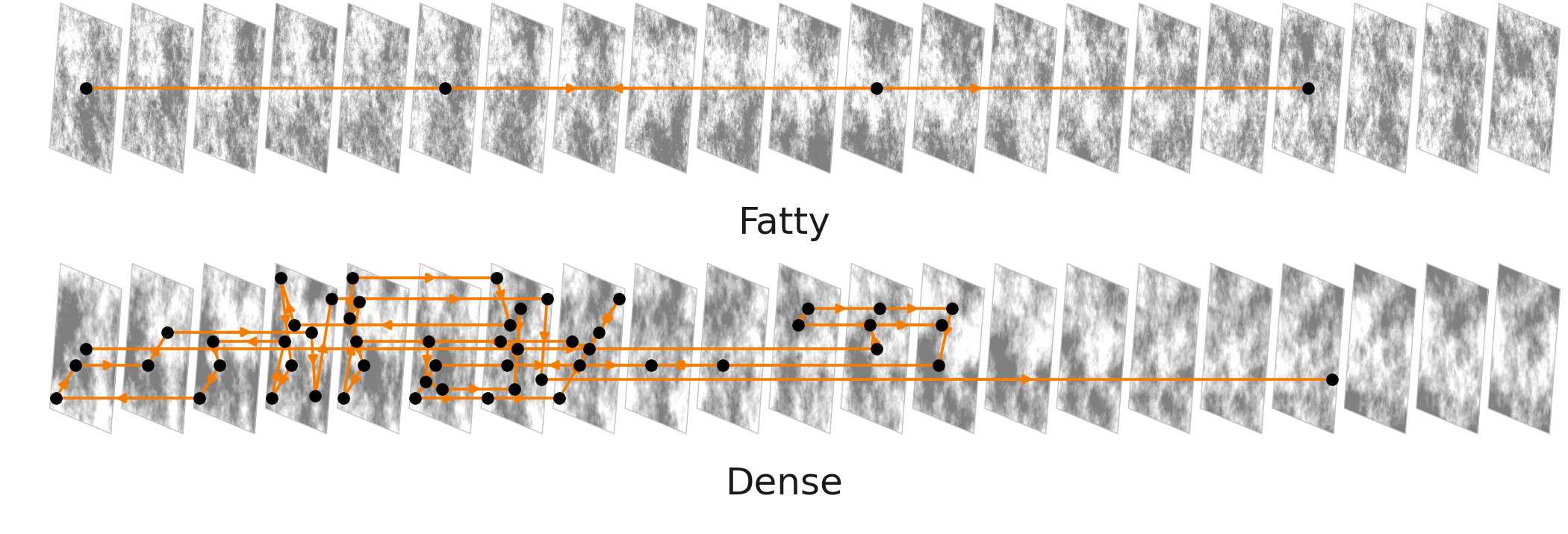}}\pgap
  \panel{fig:fatty-dense-ideal-act}{\spanw{0.75}}{%
    \includegraphics[width=\linewidth,height=\panelmax,keepaspectratio]{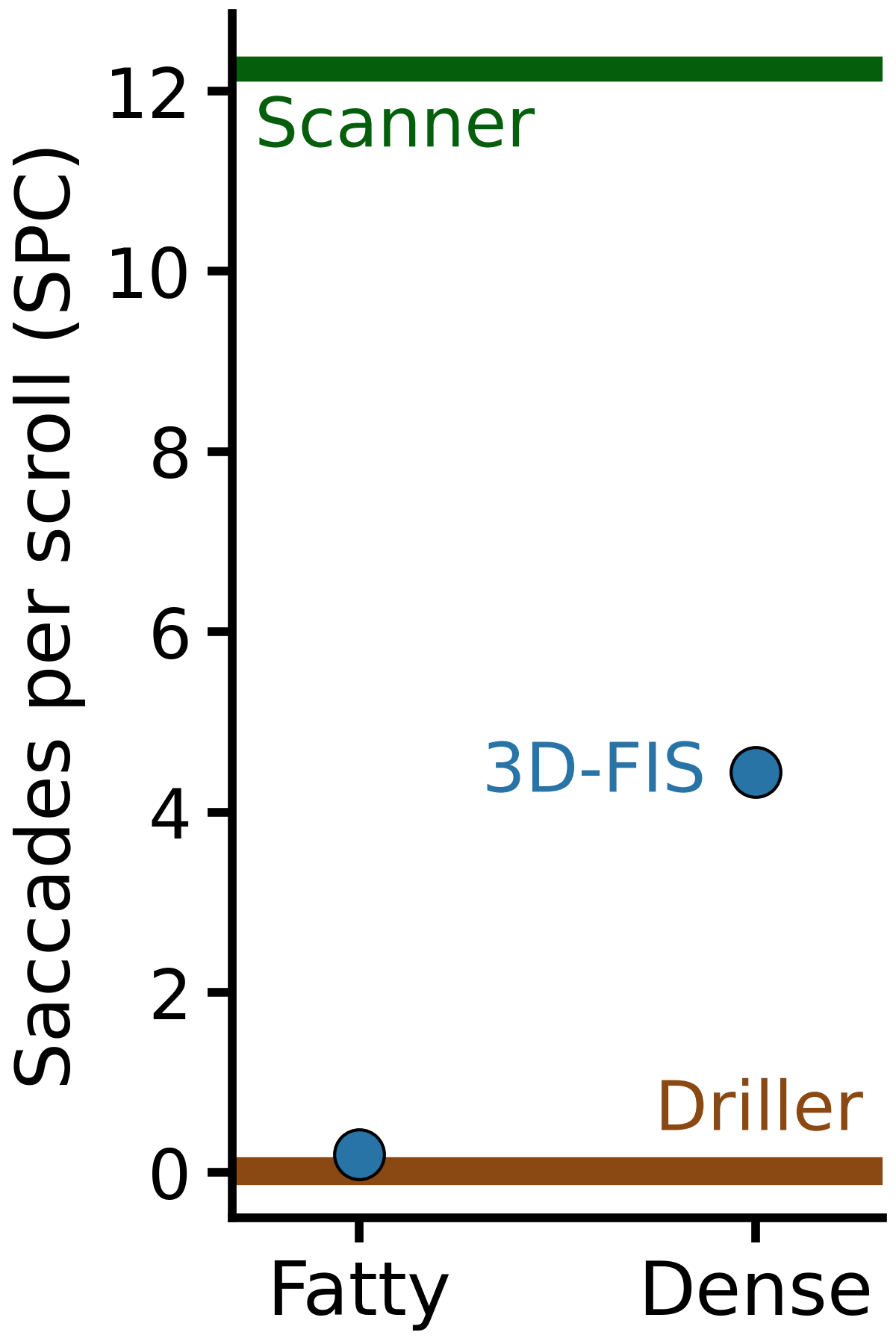}}\pgap
  \panel{fig:fatty-dense-ideal-cover}{\spanw{0.75}}{%
    \includegraphics[width=\linewidth,height=\panelmax,keepaspectratio]{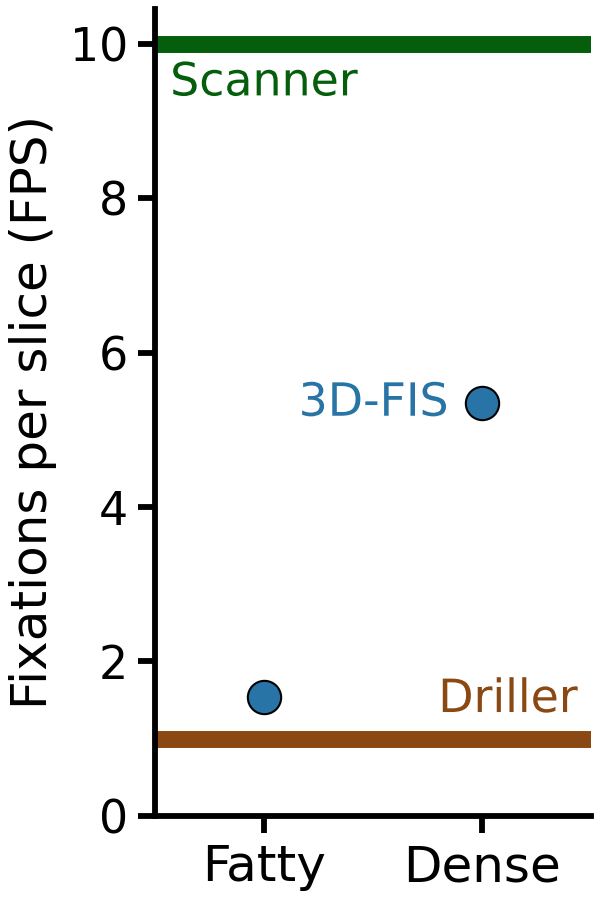}}}
\caption{Human and model search strategy and performance in fatty and dense backgrounds.
  (A) Gaussian target and synthetic power-law noise backgrounds generated using exponents estimated from extremely fatty and dense DBT images.
  (B) Human proportion correct for detection in extremely fatty and dense DBT backgrounds as a function of retinal eccentricity. Error bars indicate confidence intervals from two-level (participant, trial) bootstrapping.
  (C) Human and model localization accuracy in fatty and dense backgrounds after 21 (early) and 80 (late) fixations.
  (D) AULROC as a function of fixation number, with bootstrap confidence intervals. Dashed vertical lines mark the early and late fixation counts used for comparison with humans.
  (E) Example fixation sequences of the 3D-FIS model in fatty (top) and dense (bottom) backgrounds.
  (F) Saccades per scroll of the 3D-FIS model in fatty and dense backgrounds at the fixation count at which it reaches 90\% of its maximum proportion correct.
  (G) Fixations per slice of the 3D-FIS model in fatty and dense backgrounds over the first 20 fixations. In (F) and (G), horizontal lines show the driller and scanner values across both backgrounds. Error bars for the 3D-FIS model are omitted due to minimal uncertainty.}
\label{fig:fatty-dense}
\end{figure}

To measure detectability in the two different background types with respect to retinal eccentricity, 14 participants completed a yes/no cued detection task with 50\% prevalence and density conditions counterbalanced. Stimuli were presented for 250~ms, selected to match the median fixation duration in visual search \cite{AdjustmentFixationHooge1998}. Possible target locations were blocked, spatially cued, and at different retinal eccentricities (verified with an eye tracker). Results showed that the target was more visible in fatty than in dense backgrounds across eccentricities (Fig.~\ref{fig:fatty-dense-pc}; fatty vs. dense, proportion correct with optimal criterion, $p < 0.001$ for an eccentricity of 0 and eccentricities $>0$).

In the main search task, the same 14 participants localized the target or reported it absent, in either fatty or dense backgrounds (blocked within-subject design) while instructed to use a drilling or scanning strategy (Fig.~\ref{fig:localization-timeline}). Eye tracking verified search strategies (Fig.~\ref{fig:fatty-dense-human-strat}). As with the search experiment for different targets, we evaluated perceptual accuracy after 21 (early) and 80 (late) fixations.

\subsection{Drilling is more fixation-efficient in fatty backgrounds while scanning is more fixation-efficient in dense backgrounds}

In the fatty background in which the target is more visible in the periphery, human observers attained higher accuracy for the early responses by drilling than by scanning ($p < 0.001$, Fig.~\ref{fig:fatty-dense-perf}). With extended search (late response), humans attained high accuracy irrespective of strategy (Fig.~\ref{fig:fatty-dense-perf}; mean accuracy: drilling, 97.8\%; scanning, 94.9\%). Both the 3D-FIS and the FSMs have target visibility matched to human participants (Fig.~\ref{fig:fatty-dense-pc}). The driller FSM attains higher search accuracy than the scanner FSM for early responses (Fig.~\ref{fig:fatty-dense-perf}; $p < 0.001$), but has lower accuracy than that of the 3D-FIS ($p < 0.001$). The FSMs attain near-perfect accuracy for both search strategies for late responses.

In contrast, in the dense background, where peripheral visibility is lower, early responses showed similar accuracy between drilling and scanning for both humans and models, with scanning marginally better than drilling ($p = 0.021$). The early-response accuracy of 3D-FIS is comparable to human scanning ($p = 0.231$) and better than human drilling ($p = 0.005$), whereas FSMs perform worse than 3D-FIS (driller: $p = 0.001$; scanner: $p = 0.003$). Critically, late responses showed substantially higher accuracy by scanning than by drilling for both humans and models (Fig.~\ref{fig:fatty-dense-perf} and \subref{fig:fatty-dense-aulroc}; both $p < 0.001$). Scanning accuracy did not differ from 3D-FIS for either humans ($p = 0.514$) or models ($p = 0.287$).

\subsection{Predominant drilling is optimal in the fatty background while a combination of drilling and scanning is optimal in the dense background}

Importantly, we assessed whether the fixation strategy of the 3D-FIS varies with background type. The saccades per scroll and fixations per slice of the 3D-FIS match those of a drilling strategy in the fatty background, and become closer to those of a scanner in the dense background (Fig.~\ref{fig:fatty-dense-ideal-fix}--\subref{fig:fatty-dense-ideal-cover}; see Movies~\ref{mv:3dfis-fatty} and~\ref{mv:3dfis-dense} for examples). Quantitatively, the normalized position $R$ shows predominant drilling in the fatty background, with $R(\mathrm{SPS})=0.015$; $R(\mathrm{FPS})=0.060$, and a combination of drilling and scanning in the dense background, with $R(\mathrm{SPS})=0.361$; $R(\mathrm{FPS})=0.483$.

Furthermore, the 3D-FIS model produces fixation patterns with a higher slice-averaged fractal dimension (SFD; defined in Methods subsection \nameref{sec:stat-method}) in dense backgrounds, consistent with a previous study \cite{FractalAnalysisAlamudun2017}. This results from the geometric complexity of emergent scanning, as $R(\mathrm{SFD})=0.085$ and 0.569 in the fatty and dense backgrounds, respectively (at the fixation number that reaches 90\% of the maximum proportion correct for the 3D-FIS).

\subsection{Search strategies in mixed-density backgrounds}

Lastly, breast images commonly contain both fatty and dense regions in which targets have different peripheral visibility. We investigated the influence of drilling strategies when backgrounds contain equal areas of fatty and dense regions and assessed whether search optimization might predict radiologists' greater tendency to fixate in high-density regions \cite{HowMammographicALMousa2014}. Each density type occupied two diagonal quadrants of the background (Fig.~\ref{fig:mix-stimulus}). Observers searched for the intermediate-sized target (Gaussian target measured 0.64$^\circ$ $\times$ 0.64$^\circ$, across five slices, with a within-slice width of 2 SD) that has equal probability of appearing in the fatty or dense regions.

\begin{figure}[p]
\centering
\setgrid{6}\setrowh{0.36}
\noindent\makebox[\linewidth][c]{%
  \panel{fig:mix-stimulus}{\spanw{1}}{%
    \includegraphics[width=\linewidth,height=\panelmax,keepaspectratio]{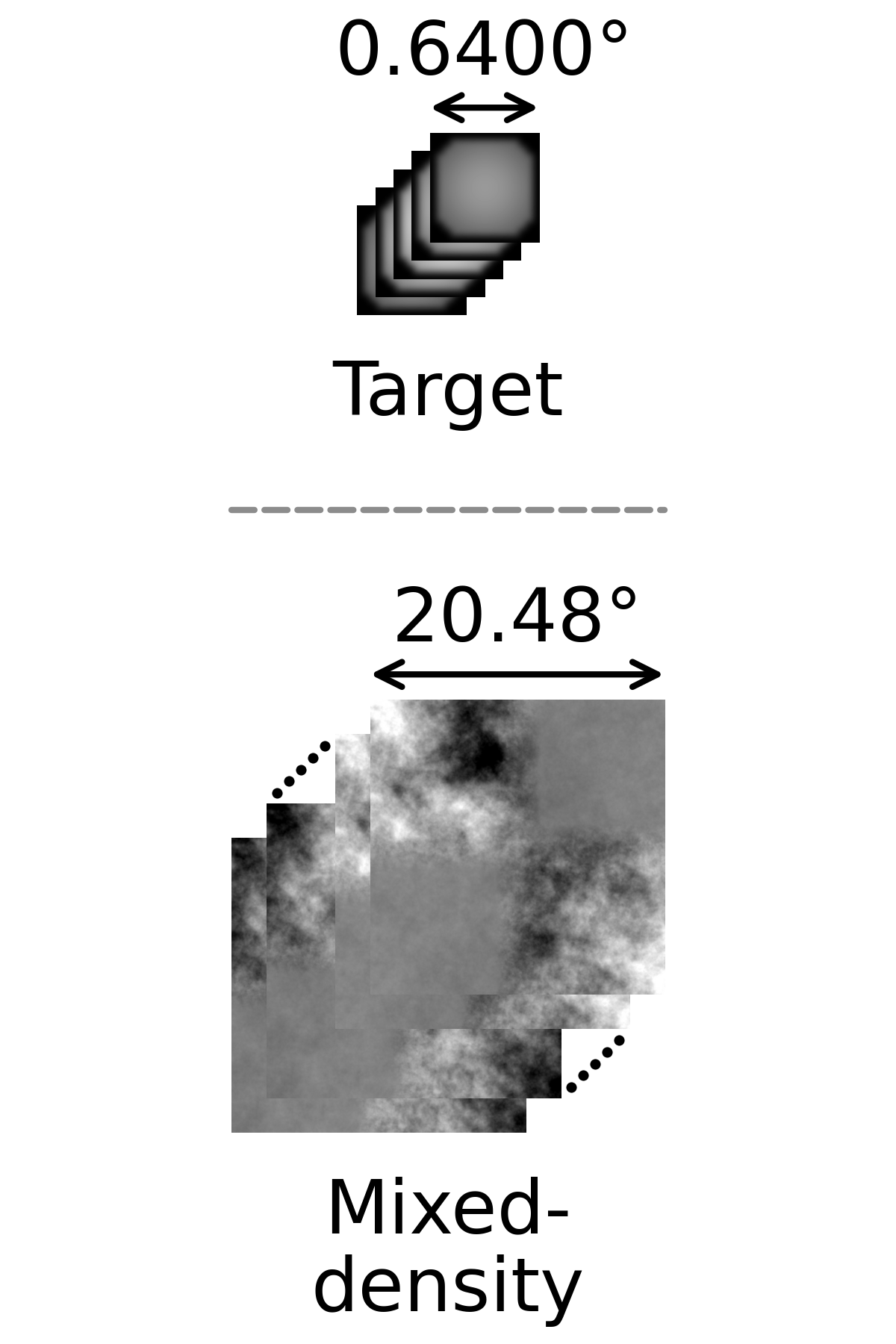}}\pgap
  \panel{fig:mix-pc}{\spanw{1}}{%
    \includegraphics[width=\linewidth,height=\panelmax,keepaspectratio]{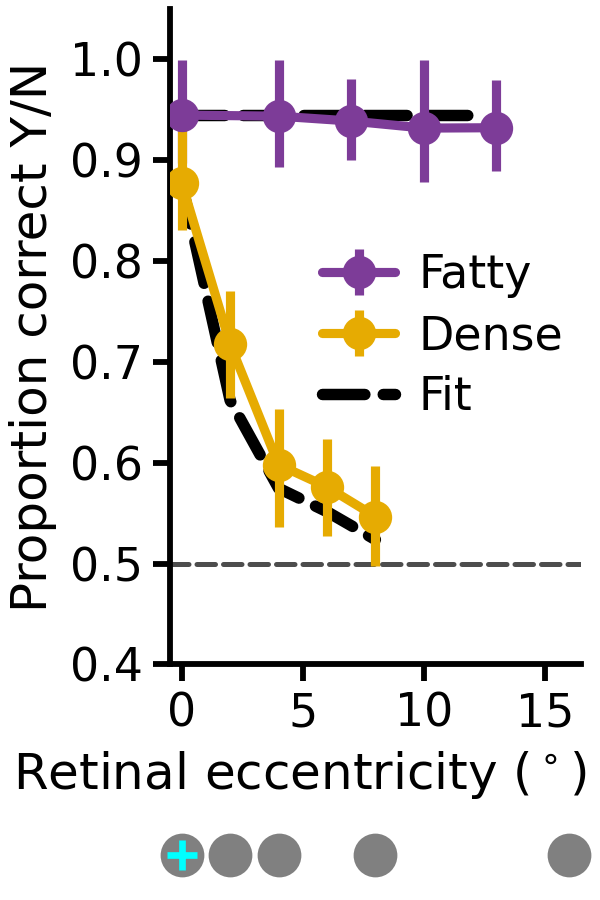}}\pgap
  \panel{fig:mix-aulroc}{\spanw{1}}{%
    \includegraphics[width=\linewidth,height=\panelmax,keepaspectratio]{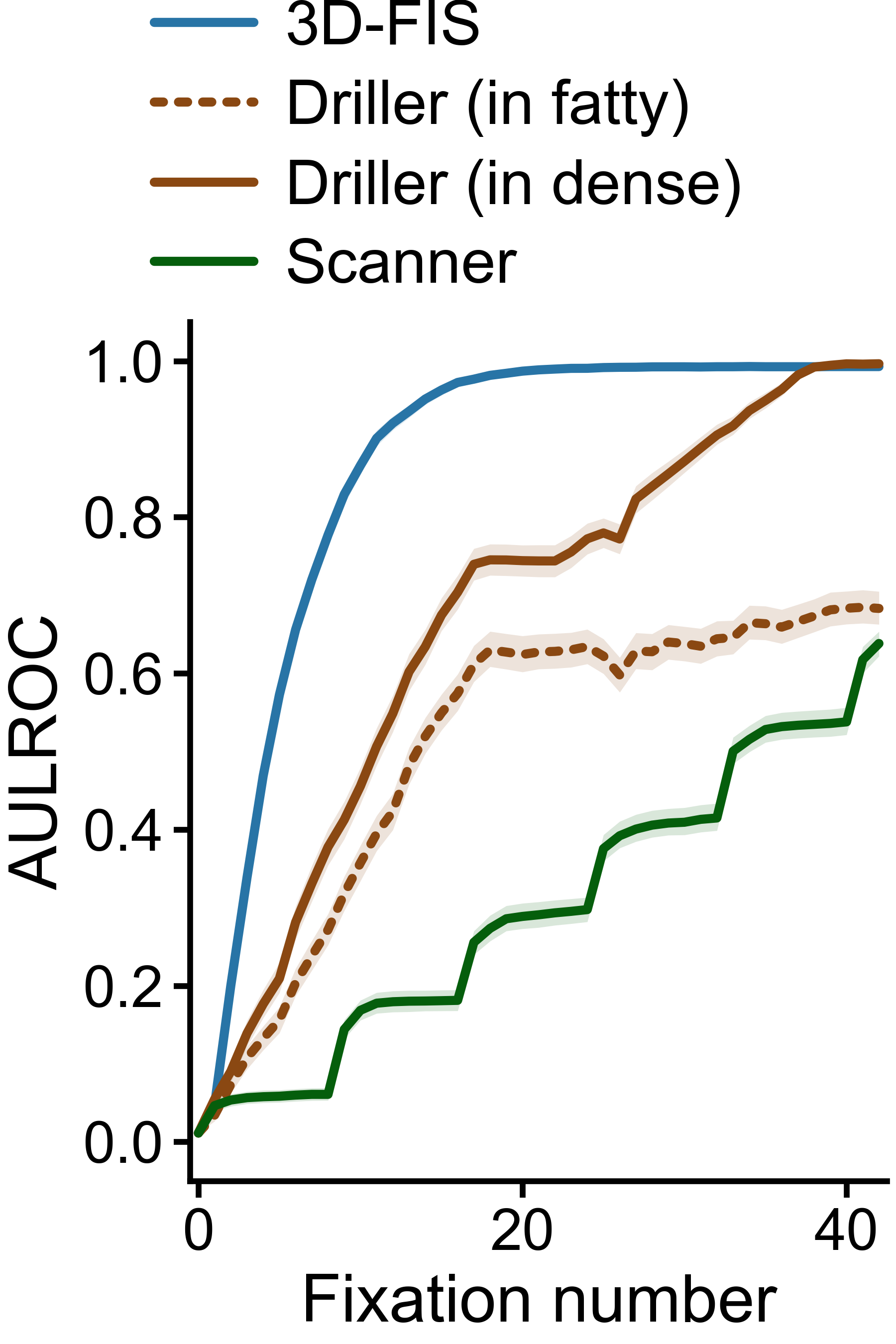}}\pgap
  \panel[38mm]{fig:mix-ideal-fix}{\spanw{3}}{%
    \includegraphics[width=\linewidth,height=\panelmax,keepaspectratio]{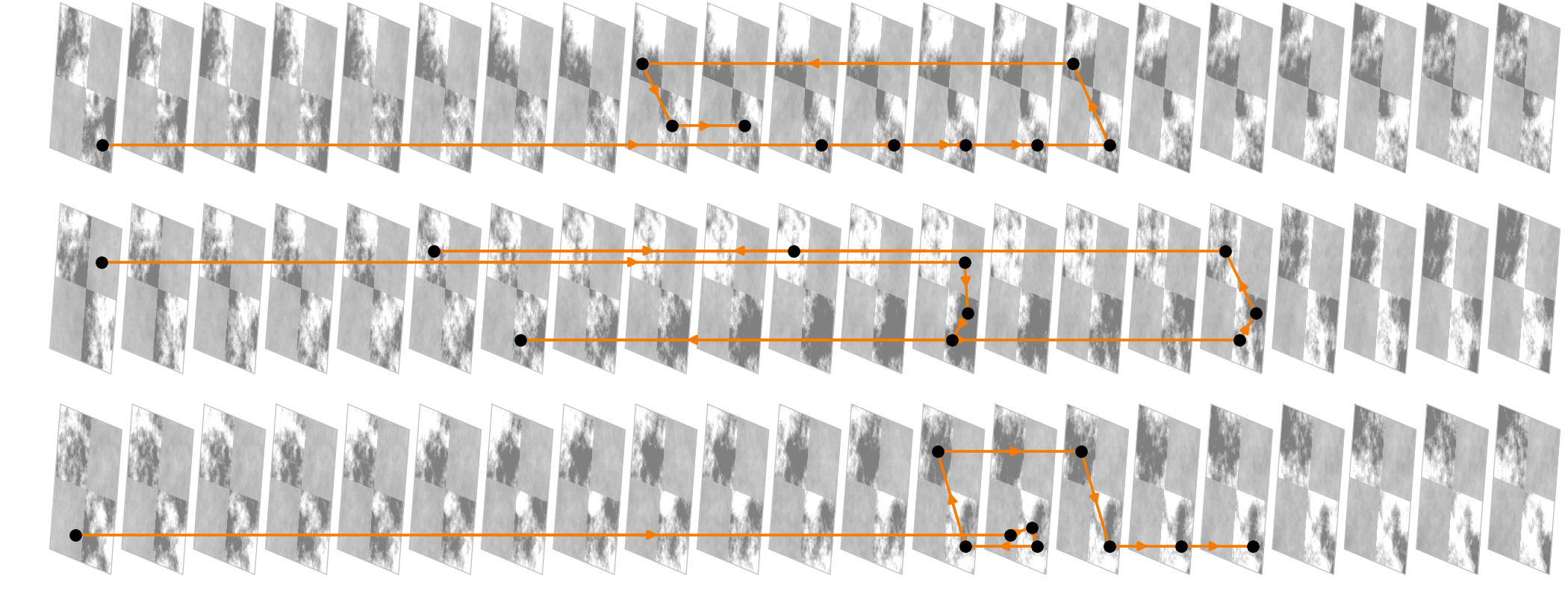}}}
\prow
\noindent\makebox[\linewidth][c]{%
  \panel{fig:mix-perf}{\spanw{4.6}}{%
    \includegraphics[width=\linewidth,height=\panelmax,keepaspectratio]{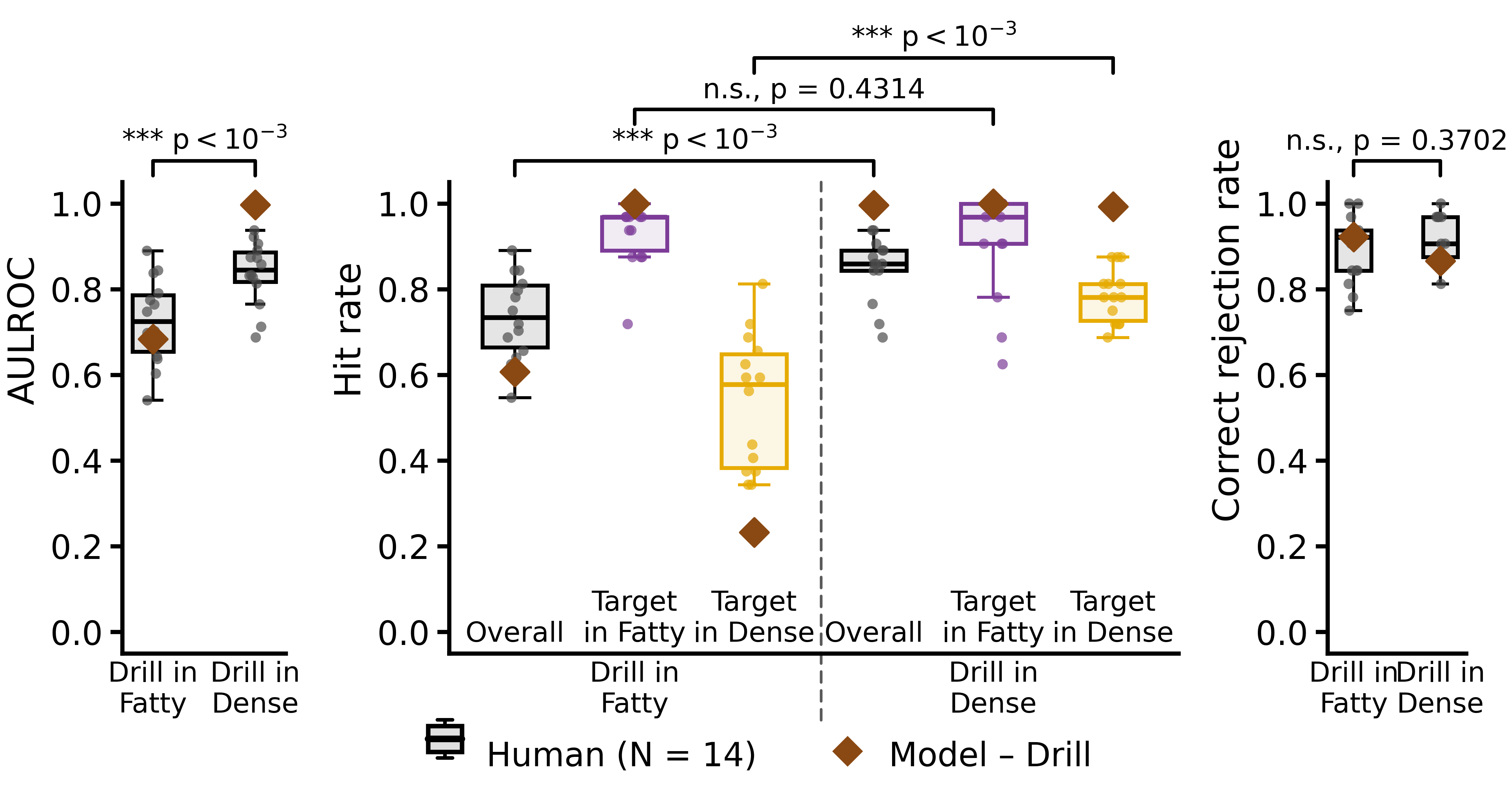}}\pgap
  \panel[66mm]{fig:mix-ideal-fix-heat}{\spanw{1.4}}{%
    \includegraphics[width=\linewidth,height=\panelmax,keepaspectratio]{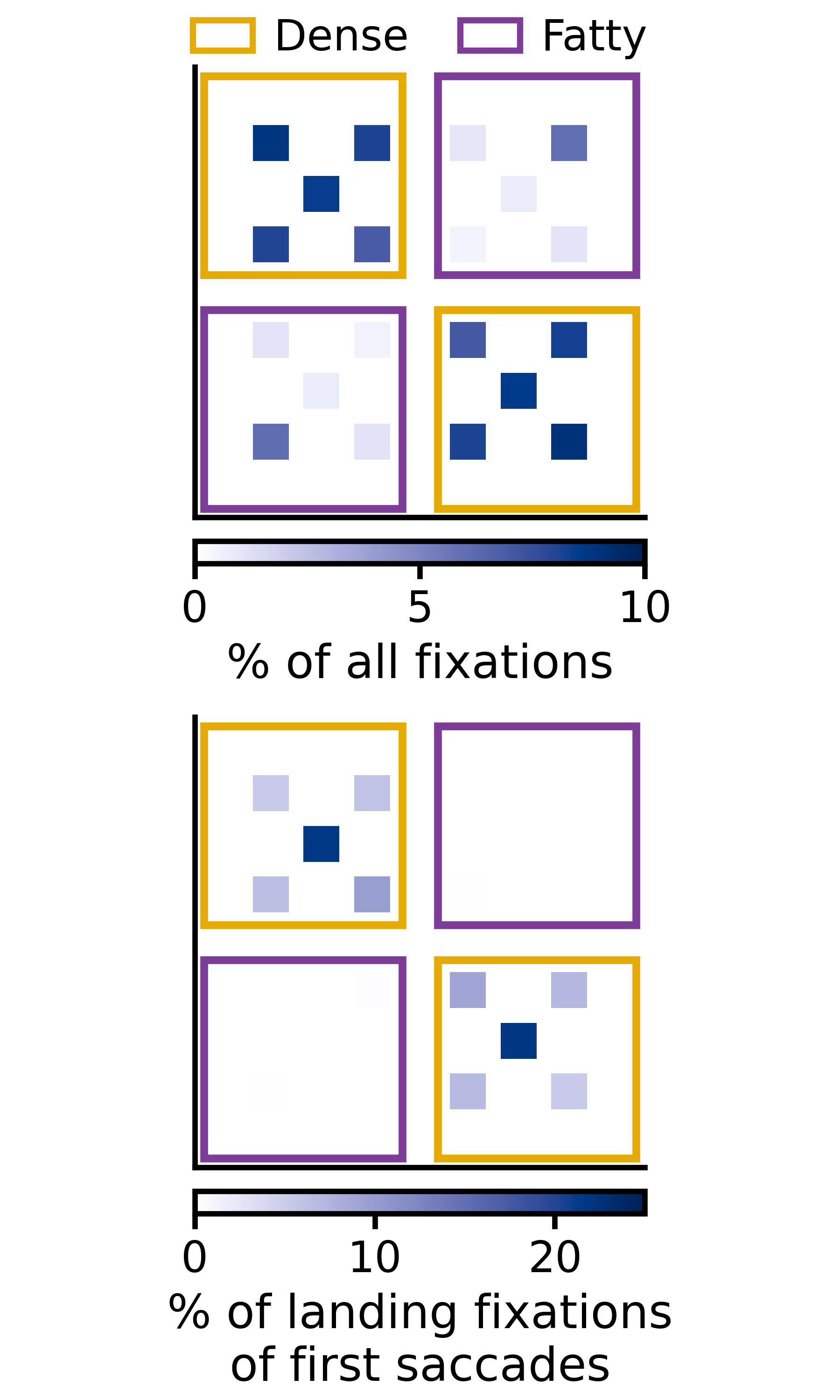}}}
\caption{Human and model search strategy and performance in the mixed-density background. (A) Gaussian targets and synthetic power-law noise background with fatty and dense regions. (B) Proportion correct with optimal criterion for detection as a function of retinal eccentricity. Error bars indicate confidence intervals with two-level (participant, trial) bootstrapping. (C) AULROC as a function of fixation number with bootstrap confidence intervals. (D) Examples of fixation sequences of the 3D-FIS model in the mixed-density background. (E) Performance metrics conditioned by fixations in fatty or dense regions and targets in fatty or dense regions. Annotated $p$ values are for human observers only. (F) Fixation density of the 3D-FIS model in the mixed-density background, with the upper heatmap for all fixations, and the lower heatmap for all landing fixations of the first saccade (within a slice) in each trial.}
\label{fig:mix}
\end{figure}

\subsection{Drilling achieves higher accuracy in dense regions than in fatty regions}

To assess whether fixating exclusively in fatty or dense regions differentiates localization accuracy, we measured search performance while observers drilled in fatty or dense regions with 42 fixations per trial. Real-time feedback from eye tracking ensured that observers followed the instructed drilling strategy. Results showed that observers attained higher localization accuracy when they drilled in dense regions rather than in fatty regions (Fig.~\ref{fig:mix-perf}). Drilling in dense regions resulted in higher AULROC ($\Delta = 0.113$; $p < 0.001$) and hit rate ($\Delta = 0.113$; $p < 0.001$), while correct rejection rate did not differ significantly ($\Delta = 0.025$; $p = 0.370$). The improved overall hit rate was due to missing fewer targets in dense regions while fixating in dense regions (Fig.~\ref{fig:mix-perf}; $\Delta = 0.248$; $p < 0.001$). Drilling in dense regions can cover targets in fatty regions peripherally, as localization of targets appearing in fatty regions did not differ significantly when drilling in dense or fatty regions ($\Delta = -0.022$; $p = 0.431$). Consistent with human results, the driller FSM has higher localization accuracy when drilling in dense rather than fatty regions ($\Delta = 0.389$; $p < 0.001$).

\subsection{Predominant drilling in dense regions is the optimal search strategy in the mixed-density background}

The 3D-FIS is considerably more fixation-efficient than both drilling and scanning in the mixed-density background (Fig.~\ref{fig:mix-aulroc}). Specifically, across 42 fixations, the 3D-FIS exceeds the driller FSM in mean AULROC by 0.274 ($p < 0.001$), and the scanner FSM by 0.559 ($p < 0.001$). As illustrated by Fig.~\ref{fig:mix-ideal-fix} and quantified below (see also Movie~\ref{mv:3dfis-mix}), the 3D-FIS mostly drills in dense regions of the background, with $R(\mathrm{SPS})=0.066$, $R(\mathrm{FPS})=0.140$, and $R(\mathrm{SFD})=0.267$. The first saccade (within a slice) of the 3D-FIS lands in dense regions in 99.4\% of the trials, and 81.2\% of all fixations are in dense regions \mbox{(Fig.~\ref{fig:mix-ideal-fix-heat})}. Among trials with targets in dense regions, the 3D-FIS directly fixates the target in \mbox{97.9\%} of trials and \mbox{89.1\%} of target-containing slices. In contrast, among trials with targets in fatty regions, the corresponding rates are \mbox{3.8\%} of trials and \mbox{1.9\%} of target-containing slices.

\subsection{Generalization of the dependence of target detectability on eccentricity to clinical fatty and dense breast imaging backgrounds}

Our psychophysical experiments varying background types created synthetic backgrounds that captured the noise power spectra and contrast of clinical breast imaging backgrounds but differed in higher-order statistics. To assess whether the interaction between peripheral target detectability and background type generalized to clinical backgrounds, we conducted a supplementary study measuring various types of targets (mainly masses and architectural distortions) in clinical DBT images from extremely fatty and dense breasts (Fig.~\ref{fig:DBT-eccentricity}). We measured eccentricity-dependent visibility in thirteen participants, with 64 trials per density condition per participant across four eccentricity levels. Clinical targets were more peripherally visible in the fatty than dense breasts (fatty vs. dense, proportion correct with optimal criterion, $p = 0.117$ for an eccentricity of 0, and $p < 0.001$ for eccentricities $>0$).

\subsection{Generalization of 3D-FIS and FSMs to other scenarios}

Our analyses were restricted to certain combinations of targets and backgrounds, which fall short of the range of clinically actionable targets in breast images. We conducted further simulations to extend the analysis to a wider variety of scenarios. We found that the crossover interactions of driller and scanner FSMs for Mass and Calc targets persisted in backgrounds with separable power-law exponents and without interslice noise correlation ($\beta_z=0$). The results also held for a Calc target that spans three instead of five slices with isotropic or $\beta_z=0$ backgrounds. 3D-FIS results for a cluster of 10 Calc-sized patches at random non-overlapping positions (Calc Cluster) also showed more scanning (Figs.~\ref{fig:mass-calc-variate} and~\ref{fig:drill-scan-all}). Our main analysis estimated the power-law exponents across 35--112 slices. In clinical DBT images, the correlation depends on the angular range, slice spacing, and reconstruction algorithm. Thus, we evaluated the 3D-FIS with varying correlation across slices. The drilling/scanning dissociation in fatty and dense backgrounds persisted when the power-law exponent $\beta_z$ was set to $\beta_{xy}$ or $0$ (Fig.~\ref{fig:fatty-dense-variate}; $p < 0.001$ in all conditions). The 3D-FIS consistently scanned more in the dense background than in the fatty background (Fig.~\ref{fig:drill-scan-all}; all $p < 0.001$).

\section{Discussion}

\subsection{Drilling and Scanning Strategies as Perceptual Optimization: Peripheral visibility is a main factor modulating the performance-maximizing 3D search strategy}

Studies have documented a range of radiologist search strategies with 3D volumetric images, but little is known about their perceptual function and whether properties of the human visual system explain them. Across manipulations of target size, background texture and composition, our computational and psychophysical findings identify peripheral target visibility as a critical factor in fixation-efficient 3D search. When a target can be easily detected in the periphery, drilling allows rapid coverage of the volume with little loss of information. When peripheral visibility is low, scanning with additional fixations improves performance. The performance-maximizing strategy of the 3D-FIS model shows predominant drilling with high peripheral visibility, and a combination of drilling and scanning with low peripheral visibility.

Peripheral target visibility affects the minimum number of fixations required to reach an accuracy level (fixation efficiency). Consistent with the psychophysical results, our model predicted that the smaller Calc target would require more fixations. Lago \textit{et al.} \cite{UnderexplorationThreeDimensionalLago2021} observed that extended search time significantly improved search performance for the Calc target but was unhelpful for the Mass target, consistent with the 3D-FIS model in our simulation (ranges of 7--28 and 50--95 fixations in Fig.~\ref{fig:mass-calc-aulroc}).

Dynamic adjustment of search strategy based on peripheral visibility may be a general principle applicable to other 3D search scenarios. For example, when target visibility varies across slices, a fixation-efficient strategy may involve an adaptive approach, drilling through slices with high peripheral visibility and scanning more within slices with low peripheral target visibility.

\subsection{3D Search Strategies Across Imaging Modalities}

Our findings are most directly applicable to digital breast tomosynthesis, which informed the design of our synthetic backgrounds and targets. However, our conceptual framework might also explain search strategies with other 3D medical imaging modalities. In abdominal CT, where abnormalities can be detected in the visual periphery \cite{MeasurementsDetectabilityDiaz2012,MeasurementUsefulLago2020}, expert radiologists attained higher accuracy with fixed-speed scrolling and limited scanning \cite{EffectExpertiseBertram2013,EyeMovementsBertram2016}; better localization performance is correlated with lower rates of gaze transitions between anatomical segments \cite{ReadingFastPillai2026} and more direction change in scrolling \cite{SearchLowcontrastBa2020}.

Other studies observed combinations of drilling and scanning strategies. In breast ultrasound, radiologists tended to scan in coronal views and drill in transverse views \cite{WhatEyeWolfe2022}. In multiparametric prostate MRI for prostate cancer detection, radiologists alternated drilling and scanning \cite{QuantitativeMetricsAu2026}. We suggest that the presented approach measuring peripheral detectability and estimating optimal sequential viewing actions (eye movements, scrolling, and zooming) might further the understanding of the perceptual function of these search behaviors across imaging modalities.

\subsection{Implications for AI-aided radiologist search}

Studies have shown that artificial intelligence (AI) can improve radiologist diagnostic accuracy in medical imaging \cite{GreaterBenefitsKlein2024,ImpactAIPark2024,InfluenceAIGommers2025}, though AI and radiologists make different false-positive errors in DBT images \cite{ArtificialIntelligenceShahrvini2026}. AI aids can improve detection performance for small DBT phantoms \cite{GreaterBenefitsKlein2024} and for cancers in 2D mammograms \cite{InfluenceAIGommers2025} and DBT images \cite{ImpactAIPark2024}.
Integration of AI with radiologists and estimation of the potential benefits of AI aids require understanding when radiologists might be searching sub-optimally. Our modeling approach provides a framework to determine optimal strategies for targets and backgrounds that result in varying peripheral visibility, and could potentially be used to estimate the performance benefits of search guidance by AI aids.

\subsection{Limitations and Extensions of Our Foveated Search Models}

The foveated search models likely differ from human perception and cognition during 3D search in several ways. First, the models have no re-fixations because they suffer neither memory loss nor internal noise when integrating observations across fixations. In contrast, radiologists often re-fixate on previously fixated locations in medical images \cite{RecurrenceQuantificationGandomkar2018,CharacteristicsExpertWilliams2021}. Second, the foveated search models know and apply covariance across within-slice and interslice locations perfectly; human searchers may not integrate information precisely across 3D locations. Third, our foveated models do not account for the increase in target visibility within each fixation duration until saturation \cite{HumanVisualZhou2021,SustainedTransientLegge1978,ModellingIncreaseLuntinen1995} (see \emph{\nameref{sec:temporal}}, for further discussion). Fourth, the 3D-FIS model, like the original 2D ideal searcher \cite{OptimalEyeNajemnik2005}, only looks ahead one step to determine the statistically optimal fixation. Human observers have shown multi-step planning in very simple tasks \cite{MultistepPlanningHoppe2019}.

\subsection{Generalizability to experts, other lesion types, and multiple lesions}

We did not study a radiologist population but instead trained participants who were naive to screening mammography. Conducting large-scale psychophysical studies with radiologists is not viable due to time commitment and cost. However, the underlying assumption of the approach is that both our participants and radiologists are limited by similar bottlenecks of peripheral visual processing determined by the physiology of the eye-brain. Previous studies have shown that psychophysical findings with trained participants can generalize to radiologists \cite{AutomatedComputerEckstein2003,ComputationalAssessmentWen2016,MeasurementUsefulLago2020,UnderexplorationThreeDimensionalLago2021}.

Clinical DBT interpretation also involves anatomical priors, varying lesion types, and multiple potential abnormalities. Our study was restricted to several targets and a much higher prevalence (50\% or 67\%) than the clinical rate (typically lower than 5\%). When targets are rarer, the miss rate may increase while the false alarm rate decreases \cite{RareItemsWolfe2005,PrevalenceEffectGur2007}, but future studies should investigate how prevalence influences human and optimal search strategies.

We have shown that even when the target is equally likely to appear in fatty and dense regions, the 3D-FIS predominantly drills in dense regions; the improvement of drilling in dense rather than in fatty regions comes from detecting more targets in dense regions. Moreover, breast cancer occurs more frequently in dense breast regions \cite{GreatlyIncreasedUrsin2005,LocalizedFibroglandularPereira2011}. Incorporating this difference in prevalence into our foveated search models will further bias fixations toward dense regions.

Our analysis considered a mass-like target and a single-microcalcification target. However, clinical lesions vary in size and shape. Our supplementary analysis showed that the main dissociation between drilling and scanning extended to other simulated lesions, including clusters of microcalcifications (Fig.~\ref{fig:mass-calc-variate}).

Another limitation is that we considered searching for a single target at a time rather than for both simultaneously. Radiologists have been observed to search in two stages: attraction by salient features and systematic inspection \cite{VisualSearchMello-Thoms2007}. Radiologists also tend to fixate masses earlier than microcalcification clusters \cite{VisualScanningKrupinski1996}. These observations suggest that radiologists might adopt a strategy to first look for masses by drilling and then scan more systematically for microcalcifications. 3D search strategy may also interact with subsequent search misses, in which finding one target lowers detection of a second \cite{SelfInducedAttentionalAdamo2013,TaxonomyErrorsCain2013}. Future research should extend the 3D-FIS to simultaneously search for a distribution of target types, even though the combinatorial growth of the joint probability space makes this approach computationally demanding.

\section{Materials and methods}

\subsection{Foveated search models for psychophysical experiments}\label{sec:foveated-models}

We simulated foveated search models for the psychophysical experiments with at least 1\,000 trials per model per condition and spatially uniform prevalence. We matched the targets and backgrounds, and the pixel density (pixels/$^\circ$) in each experiment, taking the upsampled-pixel setup into account. We conceptualize the visual search process as a sequence of discrete cycles. Each cycle consists of three components: information integration (``how the searcher combines cumulative visual inputs''), fixation selection (``where the searcher inspects next''), and termination evaluation (``when the searcher stops searching and commits to a decision''). In our study, a fixed number of fixations terminated search. Search models differ only in fixation selection.

For information integration, models observe using template responses that are dot products between templates and stimuli. Templates were obtained by double-whitening the target in the Fourier domain and then projecting onto an eccentricity-dependent Gabor channel bank. Central frequencies of Gabor channels decrease as the distance increases between the point of fixation and the location of interest. Based on a standard channel model \cite{LesionDetectionEckstein1995}, we set central frequencies at the fovea $\boldsymbol{f}(0)$ to be 0.125, 0.25, 0.5, 1, 2, 4, 8, and 16 cycles/$^\circ$, and allowed eight orientations for each frequency. Then central frequencies were scaled to match sensitivity fall-off in the psychophysical experiment:

\begin{equation}
\boldsymbol{f}(e)=\frac{\boldsymbol{f}(0)}{1+k e^b}
\end{equation}

where $e$ is eccentricity and $k$ and $b$ are fitted parameters, with $k,b>0$.

Our study has deterministic targets added to power-law Gaussian noise backgrounds---a case in which template responses $\boldsymbol{R}$ follow a multivariate normal distribution across slice locations, fixations, and templates, and in which the covariance $\mathbf{\Sigma}$ is identical under both target-present and target-absent conditions:

\begin{equation}
\begin{aligned}
\boldsymbol{R} | \text{present} &\sim \mathcal{N}(\boldsymbol{\mu}_p,\ \mathbf{\Sigma})\\
\boldsymbol{R} | \text{absent} &\sim \mathcal{N}(\boldsymbol{\mu}_a,\ \mathbf{\Sigma})
\end{aligned}
\end{equation}

where $\boldsymbol{\mu}_p$ and $\boldsymbol{\mu}_a$ are the mean vectors for responses.

The overall LLR between target-present and all-absent hypotheses is

\begin{equation}
\begin{split}
LLR(\boldsymbol{R};x)&=\ln\frac{p(\boldsymbol{R}|H_1:x)}{p(\boldsymbol{R}|H_0:0)}\\
&=(\boldsymbol{\mu_p}-\boldsymbol{\mu_a})^\top\mathbf{\Sigma}^{-1}\boldsymbol{R}\\
&\quad+\frac{1}{2}(\boldsymbol{\mu_a}^\top\mathbf{\Sigma}^{-1}\boldsymbol{\mu_a}-\boldsymbol{\mu_p}^\top\mathbf{\Sigma}^{-1}\boldsymbol{\mu_p})
\end{split}
\end{equation}

where $x$ is a (3D) target location, and $0$ is target absence. By definition, $LLR(\boldsymbol{R};{0})=0$.

Without loss of generality, we subtract baseline values from the templates so that $\boldsymbol{\mu}_a=0$. In the most general case, a distinct value must be used for every location, fixation, and template. For spatially uniform and temporally stationary noise, a single baseline value per template suffices. Then the overall LLR becomes

\begin{equation}
LLR=\boldsymbol{d'}^\top \boldsymbol{R'}-\frac{1}{2}||\boldsymbol{d'}||^2
\label{eq:llr-dp-Rp}
\end{equation}

where $\boldsymbol{d'}=\mathbf{\Sigma}^{-1/2}(\boldsymbol{\mu_p}-\boldsymbol{\mu_a})$ is the pre-whitened signal mean, with 2-norm $||\boldsymbol{d'}||=\sqrt{\sum\limits_{i}d_i^{'2}}$, and $\boldsymbol{R'}=\mathbf{\Sigma}^{-1/2}\boldsymbol{R}$ is the vector of pre-whitened template responses. For slice locations that no target slice is expected to occupy under the target-present hypothesis, $\boldsymbol{\mu_p}=\boldsymbol{\mu_a}$ and $\boldsymbol{d'}=0$. We estimated $\boldsymbol{d'}$ and $\mathbf{\Sigma}$ with 100\,000 independent background volumes for each unique condition.

The number of entries of $\boldsymbol{d'}$ and $\boldsymbol{R'}$ increases as the number of search cycles increases. Unobserved locations---slices not displayed in the stimulus---do not elicit template responses and thus do not enter into the computation of $LLR$.

Extremely strong correlations (ESC) among observations are processed in two stages. In the first stage, we prune redundancy at a slice location by removing observations with ESC (absolute value $>0.95$) and retaining the response with the lowest eccentricity, with ties won by the earliest fixation. This avoids double counting and reduces the size of the covariance matrix. In the second stage, we ridge-regularize the covariance matrix by adding a small diagonal term $\lambda \mathbf{I}$ to stabilize inversion, with $\lambda$ set to 0.04.

The posterior probability after fixation $n$ is given by

\begin{equation}
p_x(n) \propto p_x(0)\cdot e^{LLR(\boldsymbol{R};x)}
\end{equation}

For prior $p_x(0)$, unless otherwise specified, the target-absent prior is $p_0(0)=0.5$, while the target-present prior spreads uniformly over all present locations.

The driller FSM replicated the drilling fixations in our psychophysical experiments. It used the same axes in each quadrant, fixated perfectly through all slices, and moved first to the quadrant diagonally opposite the starting quadrant, and then to random quadrants. The scanner FSM made eight within-slice fixations before advancing by two slices, or 12 within-slice fixations before advancing by three slices. The within-slice fixation was placed at the 2D slice location corresponding to the highest posterior among the 3D target locations that intersect with the current slice.

We extended the original 2D ideal searcher \cite{OptimalEyeNajemnik2005} and formulated the 3D-FIS. This model selects a fixation by maximizing the expected probability that the Bayesian MAP estimate, if the candidate fixation were made, matches the actual target location, or

\begin{equation}
\hat{g}(n+1) = \underset{g \in \mathbb{G}_{n+1}}{\arg\max} \sum_{x \in \mathbb{X}} p_x(n)\; p(\hat{x}(n+1)=x|x,g)
\end{equation}

where $n=1,2,\ldots$ is the fixation number, $\hat{g}(n)$ is the selected $n$-th fixation, $\mathbb{G}_n$ is the location space for the $n$-th fixation, $\mathbb{X}$ is the location hypothesis space, and the MAP estimate after $n$ fixations is $\hat{x}(n)=\underset{x \in \mathbb{X}}{\arg\max}\; p_x(n)$. In our 3D search setup, $\mathbb{G}_n=\mathbb{G}=\mathbb{G}^-\cup\mathbb{G}^|$, where $\mathbb{G}^-$ contains all possible fixation locations in the current slice, and $\mathbb{G}^|$ contains all possible fixation locations in the current axis. We constrained actions so that they could not change both the axis and slice at the same time. A random searcher chooses among permitted actions uniformly.

Now we compute the $p(\hat{x}(n+1)=x|x,g)$ term under the same condition that template responses $\boldsymbol{R}$ follow a multivariate normal distribution across locations, fixations, and templates, and that the covariance $\mathbf{\Sigma}$ is identical under both target-present and target-absent conditions.

For $x$ to be the MAP estimate after the $n+1$-th fixation, we need

\begin{equation}
\begin{split}
\forall {x'}\in \mathbb{X},\ & p(\hat{x}(n+1)=x|x,g)\\
&\geq p(\hat{x}(n+1)={x'}|x,g)
\end{split}
\end{equation}

which is equivalent to

\begin{equation}
\begin{split}
\forall {x'}\in \mathbb{X},\ & \ln\frac{p(\hat{x}(n+1)=x|x,g)}{{p(\hat{x}(n+1)=0|x,g)}}\\
&\geq\ln\frac{p(\hat{x}(n+1)={x'}|x,g)}{p(\hat{x}(n+1)=0|x,g)},
\end{split}
\label{eq:llr-dominance}
\end{equation}
assuming $p(\hat{x}(n+1)=0|x,g)>0$ or $p(\hat{x}(n+1)=0|x,g)\to0^+$.

Let the tilde notation denote augmented vectors concatenating observed (current $n$ fixations) and prospective (the $n+1$-th fixation) components:

\begin{equation}
\boldsymbol{\tilde{d}'}_{x} = \begin{pmatrix}\boldsymbol{d'}_{x} \\ \boldsymbol{d'}^+_{x}\end{pmatrix}, \qquad \boldsymbol{\tilde{R}'} = \begin{pmatrix}\boldsymbol{r'} \\ \boldsymbol{R'}^+\end{pmatrix}
\end{equation}

where $\boldsymbol{d'}_{x}$ and $\boldsymbol{r'}$ are the pre-whitened values over observed $n$ fixations, and $\boldsymbol{d'}^+_{x}$ and $\boldsymbol{R'}^+$ denote their counterparts for the prospective $(n+1)$-th fixation. They are pre-whitened with the same covariance matrix that includes both observed and prospective dimensions. Given $x$ and $g$, only the prospective template response $\boldsymbol{R'}^+\sim \mathcal{N}(\boldsymbol{d'}^+_x,\mathbf{I})$ is a random variable.

From~\eqref{eq:llr-dp-Rp} and \eqref{eq:llr-dominance}, we obtain inequalities

\begin{equation}
\begin{split}
\forall {x'}\in \mathbb{X},\ & \ln\frac{p_x(0)}{p_{x'}(0)}+(\boldsymbol{\tilde d'}_x-\boldsymbol{\tilde d'}_{x'})^\top\boldsymbol{\tilde R'}\\
&-\frac{1}{2}(||\boldsymbol{\tilde d'}_x||^2-||\boldsymbol{\tilde d'}_{x'}||^2)\geq 0
\end{split}
\end{equation}

Further group the terms:

\begin{equation}
\forall {x'}\in \mathbb{X}, \boldsymbol{\delta}^{+\top}\boldsymbol{Z} + \frac{1}{2}||\boldsymbol{\delta}^+||^2 + \Delta\geq 0
\end{equation}

where $\boldsymbol{Z}\overset{i.i.d}{\sim} \mathcal{N}(0,1)$, prospective visibility difference $\boldsymbol{\delta}^+=\boldsymbol{d'}^+_x-\boldsymbol{d'}^+_{x'}$, prospect-dependent log-posterior difference $\Delta=\ln\frac{p_x(0)}{p_{x'}(0)}+(\boldsymbol{d'}_x-\boldsymbol{d'}_{x'})^\top \boldsymbol{r'}-\frac{1}{2}(||\boldsymbol{d'}_x||^2-||\boldsymbol{d'}_{x'}||^2)$.

This $p(\hat{x}(n+1)=x|x,g)$ probability can then be estimated with Monte Carlo sampling of $\boldsymbol{Z}$.

Here we show that $p(\hat{x}(n+1)=x|x,g)$ has an analytical form under the assumption that $\forall x, {x'}\in \mathbb{X}, x\neq {x'}, \boldsymbol{d'}^{+\top}_{x}\boldsymbol{d'}^+_{{x'}}=0$.

Corollary 4.6.10 of Casella and Berger \cite{StatisticalInferenceCasella2002} states that if $X_i(i=1,\ldots,n)$ are mutually independent random variables with $X_i\sim N(\mu_i,\sigma_i^2)$, then

\begin{equation}
\begin{split}
\forall a_i,b_i,\ & \sum\limits_{i=1}^n(a_iX_i+b_i)\\
&\sim N\left(\sum\limits_{i=1}^n(a_i\mu_i+b_i),\sum\limits_{i=1}^n a_i^2\sigma_i^2\right)
\end{split}
\end{equation}

Given $x$, ${x'}$, and the corollary above, $\boldsymbol{\delta}^{+\top}\boldsymbol{Z}=\boldsymbol{d'}^{+\top}_x\boldsymbol{Z}-\boldsymbol{d'}^{+\top}_{x'}\boldsymbol{Z}=||\boldsymbol{d'}^+_x||Z_x-||\boldsymbol{d'}^+_{x'}||Z_{x'}$. Result 4.5(b) of Johnson and Wichern \cite{AppliedMultivariateJohnson2007} states that components of a multivariate normal distribution are independently distributed if the joint distribution has zero covariance. So when $\forall x, {x'}\in \mathbb{X}, x\neq {x'}, \operatorname{Cov}(\boldsymbol{d'}^{+\top}_x\boldsymbol{Z}, \boldsymbol{d'}^{+\top}_{x'}\boldsymbol{Z})=\boldsymbol{d'}^{+\top}_{x}\boldsymbol{d'}^+_{{x'}}=0$, we have $\forall x, {x'}\in \mathbb{X}, x\neq {x'}, Z_x\perp Z_{x'}$, while $||\boldsymbol{\delta}^+||^2=||\boldsymbol{d'}^{+\top}_{x}||^2+||\boldsymbol{d'}^+_{{x'}}||^2$.

If $\forall x, {x'}\in \mathbb{X}, x\neq {x'}, \boldsymbol{d'}^{+\top}_{x}\boldsymbol{d'}^+_{{x'}}=0$, the inequalities become

\begin{equation}
\begin{split}
\forall {x'}\in \mathbb{X},\ & ||\boldsymbol{d'}^+_{x'}||Z_{x'}\leq||\boldsymbol{d'}^+_x||Z_x\\
&+\frac{1}{2}(||\boldsymbol{d'}^{+\top}_{x}||^2+||\boldsymbol{d'}^+_{{x'}}||^2)+\Delta
\end{split}
\end{equation}

Marginalizing over $Z_{x}$, we can express $p(\hat{x}(n+1)=x|x,g)=\int\limits_{-\infty}^{\infty} \phi(z)\prod\limits_{{x'}\neq x}D(x,{x'},g,z)dz$, and

\begingroup
\fontsize{10}{12}\selectfont
\begin{equation}
D(x,{x'},g,z)=
\begin{cases} \Phi\left(\dfrac{z||\boldsymbol{d'}^+_x||+\frac{1}{2}(||\boldsymbol{d'}^+_x||^2+||\boldsymbol{d'}^+_{x'}||^2)+ \Delta}{||\boldsymbol{d'}^+_{x'}||}\right)&\text{ if }||\boldsymbol{d'}^+_{x'}||>0 \\[5pt]
\mathds{1}_{||\boldsymbol{d'}^+_x||z+\frac{1}{2}||\boldsymbol{d'}^+_x||^2+\Delta>0}&\text{ if }||\boldsymbol{d'}^+_{x'}||=0, ||\boldsymbol{d'}^+_x||>0\\[5pt]
\mathds{1}_{\Delta>0}&\text{ if }||\boldsymbol{d'}^+_x||=||\boldsymbol{d'}^+_{x'}||=0, \Delta\neq 0 \\[5pt]
\Phi(z)&\text{ if }||\boldsymbol{d'}^+_x||=||\boldsymbol{d'}^+_{x'}||=0,\Delta=0
\end{cases}
\label{eq:d-cases}
\end{equation}
\endgroup

where $\mathds{1}$ is the indicator function and $\phi$ and $\Phi$ are, respectively, the probability density function and cumulative distribution function of the standard normal distribution.

Specifically, when $||\boldsymbol{d'}^+_x||=||\boldsymbol{d'}^+_{x'}||=0,\Delta=0$, set $||\boldsymbol{d'}^+_x||=||\boldsymbol{d'}^+_{x'}||=\varepsilon\to 0$, so

\begin{equation}
D(x,{x'},g,z)=\Phi(\frac{z \varepsilon+0+\frac{1}{2}(\varepsilon^2+\varepsilon^2)}{\varepsilon})=\Phi(z+\varepsilon)\to \Phi(z)
\end{equation}

If this special case occurs for all ${x'}$ with respect to $x$, and $|\mathbb{X}|$ is the number of location hypotheses, then $p(\hat{x}(n+1)=x|x,g)=\int_{-\infty}^{\infty} \phi(z)\Phi(z)^{|\mathbb{X}|-1}dz=\frac{1}{|\mathbb{X}|}$---a random guess for the MAP estimate.

When the posterior probability of one target location becomes extremely high ($>0.95$), the ideal search rule becomes random. In this regime, our 3D-FIS model instead systematically covers the 3D target location with the highest posterior probability. This prioritization considers that unlike in 2D search, template matching in 3D is only partial at each fixation, with one slice observed at a time.

\subsection{Experiment with Mass and Calc targets}

All participants were students or researchers at the University of California, Santa Barbara, with normal or corrected-to-normal vision, and gave informed written consent. The human-subjects research protocol of this study (protocol no. 20-21-0368) was approved by the University of California, Santa Barbara. The 12 participants in this experiment ranged in age from 19 to 28 years (mean = 20.8 years, SD = 2.41 years), and 75\% were female.

With participants' heads stabilized on a chin rest, their eye movements were tracked with a desktop-mounted EyeLink 1000 Plus \cite{EyeLink1000SRResearchLtd.2013}. The eye tracker had a sampling rate of 500~Hz, saccade velocity threshold of 30$^\circ$/s, saccade acceleration threshold of 8\,000$^\circ$/s$^2$, saccade motion threshold of 0.1$^\circ$, and ellipse-based pupil fitting. The eye tracker was calibrated and validated at the start of each session with a nine-point grid system; drift correction was performed at the start of each trial.

The stimuli were displayed on a medical-grade monitor (Barco MDRC 1119) with a resolution of 1\,280 $\times$ 1\,024 pixels (37.6 $\times$ 30.1~cm, corresponding to 20$^\circ$ $\times$ 16$^\circ$) at a refresh rate of 60~Hz and a distance of 106.6~cm from participants' eyes, at 64 pixels/$^\circ$. Each slice of the stimuli was expanded from 512 $\times$ 512 pixels to 1\,024 $\times$ 1\,024 pixels with 2 $\times$ 2 upsampled pixels. Pixel values were the same within each upsampled block. The stimuli were gamma-corrected before display. Experiments were implemented using PsychoPy \cite{PsychoPy2ExperimentsPeirce2019}.

The Mass target measured 80 $\times$ 80 pixels (1.25$^\circ$ $\times$ 1.25$^\circ$) across five slices; the Calc target measured 4 $\times$ 4 pixels (0.0625$^\circ$ $\times$ 0.0625$^\circ$) across five slices (Fig.~\ref{fig:mass-calc-stimulus}). Both targets followed a Gaussian profile spanning 6 SD within each slice. The target amplitude, defined as the Frobenius norm, was 9.5 for each slice of the Mass target and 0.8 for each slice of the Calc target. Amplitude values were selected based on a pilot yes/no cued detection task so that they were roughly equally detectable in the fovea. Both targets had a prevalence of 50\%. When present, they were added to the underlying background rather than occluding it. The $f^{-2.8}$ noise background was generated by frequency filtering of white noise. It measured 1\,024 $\times$ 1\,024 pixels across 21 slices, 10\% root-mean-square contrast, and a radial power spectral density proportional to spatial frequency raised to the power of $-2.8$, similar to the exponent in 2D mammograms \cite{MammographicStructureBurgess1999,StatisticalNatureHeine1999,MammographicTextureCastella2008} and DBT images \cite{ComparisonPowerEngstrom2009,NPSComparisonChen2011}. Mathematically, power spectral density

\begin{equation}
S(\boldsymbol{f})\propto f^{-\beta}, \beta=2.8
\end{equation}

where $\boldsymbol{f}$ is the spatial-frequency vector, and $f=\sqrt{f_x^2+f_y^2+f_z^2}$ is the scalar radial spatial frequency. For all power-law noise backgrounds in our study, volumes were generated at twice the final depth (42 slices) and cropped to the leading 21 slices, which removes the circular wrap between the top and bottom slices.

Participants first completed a localization task and then a yes/no cued detection task. The localization task had four randomly counterbalanced blocked conditions (systematic drilling and scanning for Mass and Calc targets); the detection task had two reverse-counterbalanced conditions (Mass and Calc targets) with spatial location blocked. Each participant had 384 localization trials (96 trials per condition) and 1\,632 detection trials (800 trials among 25 locations for the Mass target, and 832 trials among 13 locations for the Calc target). An example showing the stimulus, target, and possible target locations was displayed before each session in both tasks.

In the localization task, a 2D target slice had 25 possible locations within an image slice and 525 possible locations in a 3D volume with 21 slices. In such a volume, a 3D target with five slices had 425 possible locations. The closest distance between two within-slice locations was 2.5$^\circ$. On a localization trial, participants were asked twice for localization responses, after 21 and 80 spatially separated (2.67$^\circ$) fixations (counted per slice) within the stimulus region. A localization response consisted of a slice range of the target and one of the 25 within-slice locations. The slice range was selected by a mouse left-click and could be precisely adjusted with up and down arrow keys. The within-slice location was selected by another mouse left-click. Feedback on both the slice range and the within-slice location was given only after the second localization response of each trial. A response was counted as correct if the within-slice location was exactly selected and the slice range overlapped with the ground-truth range. 

Scrolling was automated at a speed of five slices/s in both conditions. The scrollbar that indicated image slice location was either at the left or the right of the stimulus, each for 50\% of the trials. In the drilling condition, participants were directed to fixate at drilling axes, one axis at a time. Drilling axes overlapped with the central target location of the four quadrants. When scrolling reached the top or bottom slice, participants were asked to fixate at a randomly chosen unvisited quadrant. Drilling then continued in the opposite direction. Whenever a participant's gaze drifted away by more than 2.0$^\circ$, the task was paused as a gray background replaced the stimuli, until the participant returned their fixation to the drilling axis. In the scanning condition, automated scrolling of two slices was triggered when eight fixations occurred within a slice. During practice, fixation locations were visualized with 50\%-opaque circles and participants were instructed to distribute fixations across the stimuli.

In the yes/no cued detection task, targets and background had the same content as in the localization task except that they were only 2D. In a detection trial, the participant fixated at the center of the display, viewing a spatial cue of the blocked target location for 200~ms, a gray background for 200~ms, and the stimulus for 200~ms. The 200~ms duration was selected to match scrolling speed in the localization task. Then a yes/no response was requested and feedback was given after the response.

\subsection{Experiment with fatty and dense backgrounds}

The 14 participants in this experiment ranged in age from 18 to 25 years (mean = 20.5 years, SD = 1.65 years), and 64\% were female. The eye tracker and monitor display (including upsampling) were the same as in the previous experiment, except that the stimuli were at 50 pixels/$^\circ$. No participant was verbally informed of the breast density condition of the stimuli.

Our stimuli were constructed based on the BCS-DBT dataset \cite{DataSetBuda2021}. This dataset comprises 5\,060 patients and more than 22\,000 DBT volumes acquired on a Hologic Selenia Dimensions system at Duke University Hospital, including 201 biopsy cases. Visual inspection indicated that most biopsy sites in our experiments had the shape of a mass, architectural distortion, or both. For each DBT volume, we first generated a 2D synthetic mammogram by mean intensity projection and then estimated breast density using the Medical Open Network for AI (MONAI) Model Zoo breast density classification network \cite{MultireconstructionStudyGupta2022}. This MONAI model is an Inception-V3--based classifier trained via transfer learning on clinical mammography data from the Mayo Clinic picture archiving and communication system (PACS), including full-field digital mammography, Hologic C-View, Intelligent 2D, and tomosynthesis projection images. The network outputs probabilities for the four Breast Imaging Reporting and Data System (BI-RADS) breast density categories (A--D); we converted these probabilities into a continuous density score by taking a probability-weighted average of the ordinal labels (0--3) and normalizing to the range [0, 1]. Extremely fatty and dense images were then selected based on the density score.

Our synthetic target was a six-slice Gaussian target with area matched to the median area of all biopsy bounding boxes in extremely fatty and dense DBT images, which was 20 $\times$ 20 pixels (0.40$^\circ$ $\times$ 0.40$^\circ$). Each slice of the target had an SD of 0.20$^\circ$ (Fig.~\ref{fig:fatty-dense-stimulus}) and a width of 2 SD. The target had a prevalence of 50\%. The target amplitude, defined as the Frobenius norm at display resolution, was 1.6 across the two densities. Possible target locations were spaced 4.0$^\circ$~apart. The power-law exponents of our synthetic backgrounds (512 $\times$ 512 pixels across 21 slices) were estimated from extremely fatty and dense DBT images. We separated in-plane and depth directions to independently estimate power-law exponents of DBT images in fatty and dense conditions. Power spectral density

\begin{equation}
S(\boldsymbol{f})\propto f_{xy}^{-\beta_{xy}}\cdot f_z^{-\beta_z}
\label{eq:power-spectrum}
\end{equation}

where $f_{xy}=\sqrt{f_x^2+f_y^2}$ is the in-plane spatial frequency. Before estimating power-law exponents, we downsampled the DBT images by a factor of four, yielding a typical size close to 512 $\times$ 512 pixels and 21 slices. To estimate $\beta_{xy}$, at most four patches (7$^\circ$ $\times$ 7$^\circ$) were extracted from the central slice of each volume, excluding the pectoralis region. Based on~\eqref{eq:power-spectrum}, we estimated that extremely fatty images have $\beta_{xy}=2.50$, $\beta_{z}=1.40$, and that extremely dense images have $\beta_{xy}=3.11$, $\beta_{z}=1.75$. Both $\beta_{xy}$ and $\beta_{z}$ differed between extremely fatty and extremely dense images (both $p < 0.001$). The ratio of the 85th-percentile local SD in dense patches to the 15th-percentile local SD in fatty patches (1$^\circ$ $\times$ 1$^\circ$) was 9.92, which was used to scale contrast of synthetic images. The displayed root-mean-square (RMS) contrast was 25\% in dense and 2.5\% in fatty backgrounds (display range $[-1,1]$).

The localization task had 192 trials per participant. Trials were split into eight blocks of 24, two blocks for each of four conditions (fatty or dense background, drilling or scanning), yielding 48 trials per condition. Condition order followed a Williams Latin square over the four conditions in the first four blocks and was mirrored in the last four blocks. In the scanning condition, automated scrolling of three slices was triggered when 12 fixations occurred within a slice. The response had two parts. Participants first rated confidence on an eight-point scale. Choosing a target-present rating opened the localization screen. The slice range, always six slices, was selected by a mouse left-click on the scrollbar and adjusted with the up and down arrow keys; the within-slice location was selected by a left-click on one of the possible target locations. Feedback identified one of five outcomes: miss, correct rejection, false alarm, hit, or false hit. The detection task had 400 trials per participant. Trials were split evenly between fatty and dense backgrounds over four blocks of 100. On a detection trial, the participant fixated at a white cross until fixation had remained within 1.5$^\circ$~of the cross for 500~ms. A dim target-width ring then appeared at the cued location for 250~ms with the cross off. The cross reappeared for 200~ms, followed by the stimulus for 250~ms. Any drift restarted the sequence. Participants gave the same eight-point confidence rating as in the localization task.

\subsection{Experiment in the mixed-density backgrounds}

The 14 participants ranged in age from 19 to 29 years (mean = 21.3 years, SD = 2.70 years), and 79\% were female. The stimuli were 83.3~cm from participants' eyes, at 50 pixels/$^\circ$. Other configurations of the eye tracker and display were identical to those used in the experiment with Mass and Calc targets.

Each stimulus carried two mammographic densities with the exponent $\beta_z$ set to $\beta_{xy}$. The image plane was split along its two center lines into four quadrants; one diagonal pair of quadrants was fatty and the other diagonal pair was dense. A cross-shaped band with a width of 3.2$^\circ$~along each center line had the local power-law exponent and the local contrast blended between the two densities by inverse distance to the nearest density region, so that no block edge was visible. The SD in fatty regions was held at 0.1 times that in the dense region. The background had an overall RMS contrast of 20\%, corresponding to 29\% in dense and 2.9\% in fatty regions. Example images and the parameter transition are shown in Fig.~\ref{fig:mix-parameter-example}.

The target was a Gaussian with a width of 2 SD and a size of 32 $\times$ 32 pixels, or 0.64$^\circ$ $\times$ 0.64$^\circ$. In the localization task, the target was replicated across five consecutive slices and had a prevalence of 67\%. The target amplitude, defined as the Frobenius norm at display resolution and unit-standard-deviation background, was 20.0, held constant across the two densities. In the yes/no cued detection task, target and background had the same content as in the localization task except that they were only 2D and that the target had a prevalence of 50\%.

The localization task had 192 trials per participant, all in the drilling condition. Trials were split into four blocks of 48. Possible target locations were spaced 3.2$^\circ$~apart. The detection task had 400 trials per participant, crossing the density at the fixation location with the density at the cued target location. 

\subsection{Clinical fixation counts}\label{sec:clinical-fix}

To relate simulated and clinical search effort, we scaled clinical fixation counts linearly by the ratio of simulated to clinical search volume (field of view in $(^\circ)^2$ $\times$ number of slices). Study-level values are in Table~\ref{tab:clinical-time-window}.

\subsection{Statistical analysis and additional methods}\label{sec:stat-method}

$p$ values for psychophysical experiments were two-sided and calculated using a two-level (participants and trials), participant-paired bootstrap with 10\,000 bootstrap resamples of trials, stratified by target presence and, whenever applicable, eccentricity. $p$ values for model simulations were two-sided, calculated from 10\,000 bootstrap resamples of trials. When comparing average model performance, the fixation ranges for AULROC extended from the initial fixation to the fixation right before performance ceilings.

For each simulated trial, saccades per scroll ($\mathrm{SPS}$) was the number of nonzero in-plane movements between consecutive fixations on the same slice divided by the number of transitions between slices. Fixations per slice ($\mathrm{FPS}$) was the number of fixations divided by the number of distinct slices visited. Slice-averaged fractal dimension ($\mathrm{SFD}$) was the median across visited slices of the box-counting dimension of the within-slice scanpaths. Each slice with no within-slice path or no computable dimension was assigned a value of zero.

We define a normalized position $R$ along the drilling--scanning axis with respect to a strategy metric $M$ in~\eqref{eq:strat-metric-position}.

\begin{equation}
R(M)=\frac{M_{\mathrm{3D\text{-}FIS}}-M_{\mathrm{Driller}}}{M_{\mathrm{Scanner}}-M_{\mathrm{Driller}}}
\label{eq:strat-metric-position}
\end{equation}

\section*{Data and code availability}
\addcontentsline{toc}{section}{Data and code availability}
Please contact the corresponding author for the data and code used in this study.

\section*{Acknowledgments}
\addcontentsline{toc}{section}{Acknowledgments}
We acknowledge support from the National Institutes of Health through grant no. R01EB026427 and thank Eric G. Ines for assisting in one of the three experiments and Craig Abbey and Wilson S. Geisler for their valuable insights.

\subsection*{Author contributions}
A.Z. and M.P.E. designed research and wrote the paper. A.Z. performed research and analyzed data.

\subsection*{Competing interests}
The authors declare no competing interest.

\clearpage
\pdfbookmark[1]{References}{refs}
\bibliographystyle{unsrt}
\bibliography{refs}

\clearpage
\setcounter{figure}{0}
\setcounter{table}{0}
\renewcommand{\thefigure}{S\arabic{figure}}
\renewcommand{\thetable}{S\arabic{table}}
\renewcommand{\theHfigure}{supp.\arabic{figure}}
\renewcommand{\theHtable}{supp.\arabic{table}}
\phantomsection
\section*{Supporting information}
\addcontentsline{toc}{section}{Supporting information}

This supporting information provides participant strategy metrics, additional model simulations, DBT image statistics, the clinical fixation-count table, and example movies.

\subsection{Temporal accumulation of target visibility}\label{sec:temporal}

Although the number of spatially separated fixations was held constant across experimental conditions, search time was not. In the experiment with Mass and Calc targets, scanning took longer than drilling (means of 34.4~s for scanning vs. 18.5~s for drilling) because fixation duration within a slice was longer than fixation duration during a slice change (determined by drilling speed). Our foveated models do not account for the increase in target visibility with fixation duration until saturation \cite{HumanVisualZhou2021,SustainedTransientLegge1978,ModellingIncreaseLuntinen1995}. Overly fast fly-through navigation reduced the polyp detection rate in CT colonography \cite{IncreasingNavigationPlumb2017}. We expect that fast drilling, similar to rapid saccades, can limit search performance in DBT images. Psychophysical experiments could measure this temporal dependence, allowing it to be incorporated into foveated models.

\subsection{Supplementary movies}
\newcounter{movie}
\renewcommand{\themovie}{S\arabic{movie}}
\newcommand{\smovie}[2]{%
  \par\medskip\noindent\refstepcounter{movie}\label{mv:#1}%
  \textbf{Movie \themovie.} #2\par}

\smovie{3dfis-mass}{Example search trial of the 3D foveated ideal searcher (3D-FIS) for the Mass target (file: 3D-FIS-mass.mp4). The movie shows the slice being viewed and the fixation sequence of the model across the volume.}

\smovie{3dfis-calc}{Example search trial of the 3D-FIS for the Calc target (file: 3D-FIS-calc.mp4).}

\smovie{3dfis-fatty}{Example search trial of the 3D-FIS in a fatty background (file: 3D-FIS-fatty.mp4).}

\smovie{3dfis-dense}{Example search trial of the 3D-FIS in a dense background (file: 3D-FIS-dense.mp4).}

\smovie{3dfis-mix}{Example search trial of the 3D-FIS in a mixed-density background containing fatty and dense regions (file: 3D-FIS-mix.mp4).}

\subsection{Figures and tables}
\newcommand{\siitem}[3]{%
  \noindent\hyperref[#2]{\makebox[5.6em][l]{#1~\ref*{#2}}#3\dotfill\pageref*{#2}}\par}
\begingroup
\fontsize{10}{14}\selectfont
\siitem{Figure}{fig:mass-calc-human-strat}{Human search strategies for Mass and Calc targets}
\siitem{Figure}{fig:mass-calc-all2}{Hit and correct rejection rates for Mass and Calc targets}
\siitem{Figure}{fig:DBT-image}{DBT images, image dimensions, and peripheral detection}
\siitem{Figure}{fig:fatty-dense-human-strat}{Human search strategies in fatty and dense backgrounds}
\siitem{Figure}{fig:mass-calc-variate}{Model performance across target and background variants}
\siitem{Figure}{fig:drill-scan-all}{Eye movement and scrolling metrics of the 3D-FIS}
\siitem{Figure}{fig:fatty-dense-variate}{Model performance with different interslice correlations}
\siitem{Figure}{fig:mix-parameter-example}{Construction of mixed-density images}
\siitem{Table}{tab:dimension-by-density}{DBT volume dimensions by breast density}
\siitem{Table}{tab:clinical-time-window}{Volume-normalized clinical fixation counts}
\endgroup

\clearpage
\begin{figure}[p]
\centering
\setrowh{0.78}
\includegraphics[width=\linewidth,height=\panelmax,keepaspectratio]{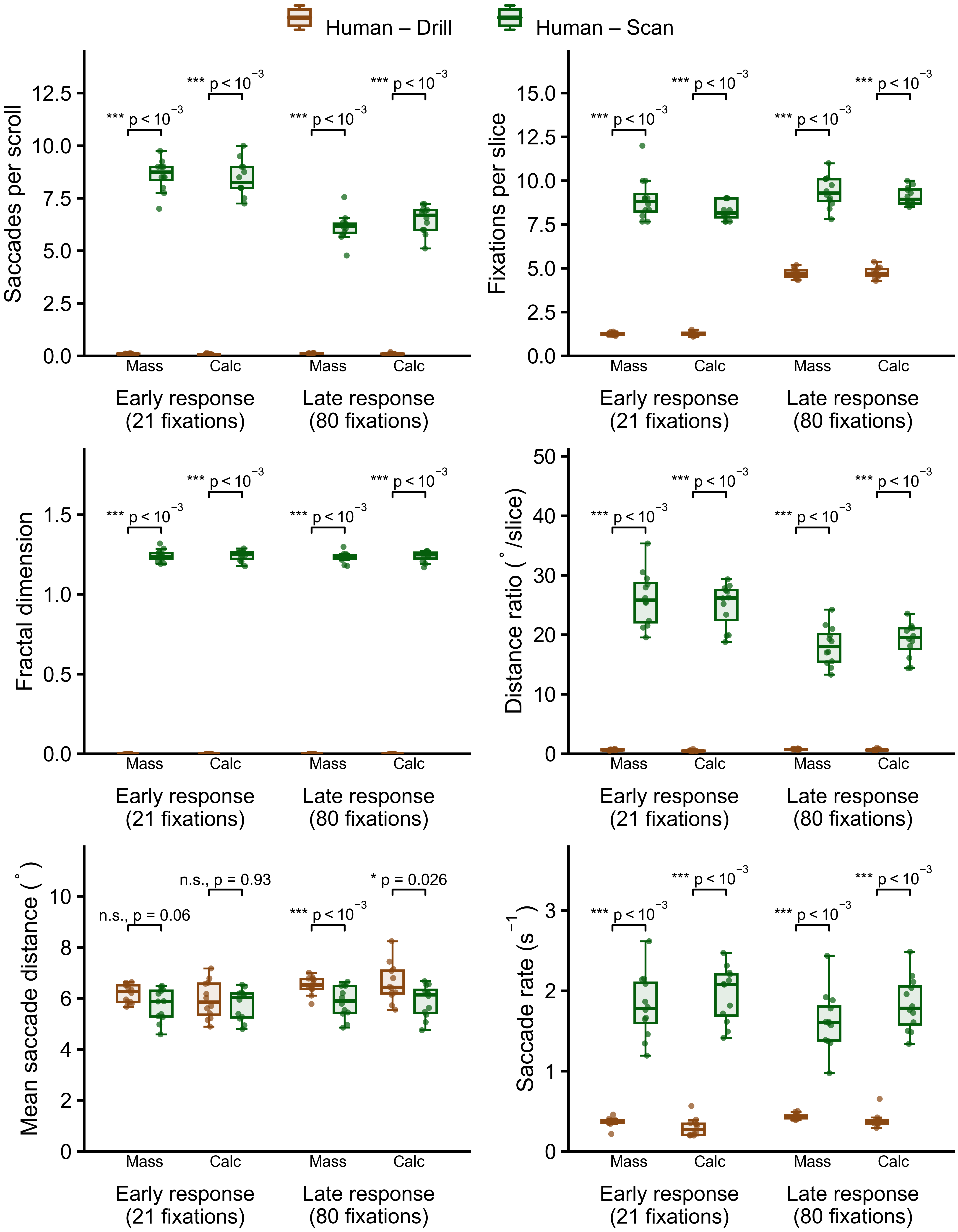}
\caption{Strategy (drilling-vs-scanning) metrics of participants in the experiment with Mass and Calc targets. Each box is a Tukey box over the 12 participants. Each dot is one participant's median across that condition's trials. Distance ratio is the total within-slice saccade distance ($^\circ$) divided by the total depth traveled (sum of slice-to-slice distances). Mean saccade distance is the total within-slice saccade distance ($^\circ$) divided by the number of within-slice saccades. Saccade rate is the number of within-slice saccades per second. A within-slice saccade is an in-plane displacement of at least 2.67$^\circ$~between temporally consecutive fixations on the same slice.}
\label{fig:mass-calc-human-strat}
\end{figure}

\clearpage
\begin{figure}[p]
\centering
\setgrid{1}\setrowh{0.34}
\noindent\makebox[\linewidth][c]{%
  \panel{fig:mass-calc-hit-all}{\spanw{1}}{%
    \includegraphics[width=\linewidth,height=\panelmax,keepaspectratio]{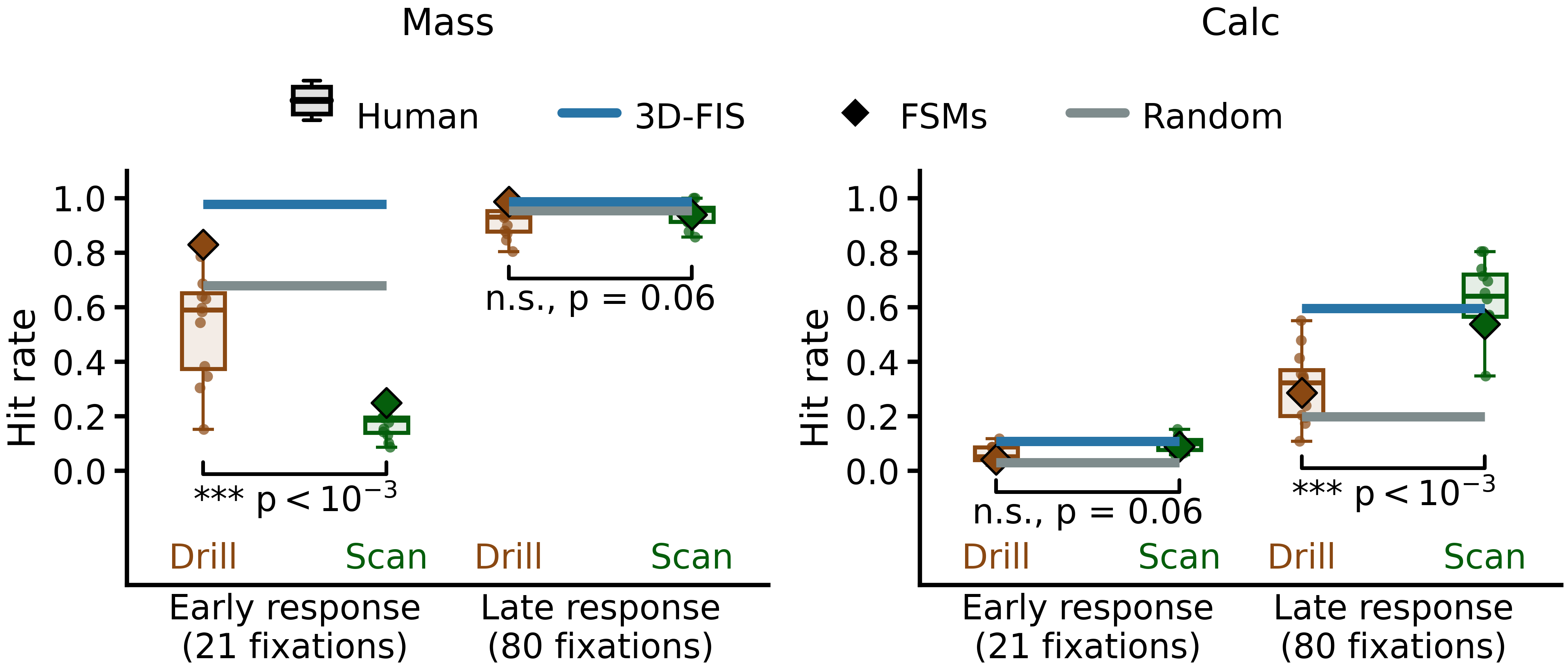}}}
\prow
\noindent\makebox[\linewidth][c]{%
  \panel{fig:mass-calc-cr-all}{\spanw{1}}{%
    \includegraphics[width=\linewidth,height=\panelmax,keepaspectratio]{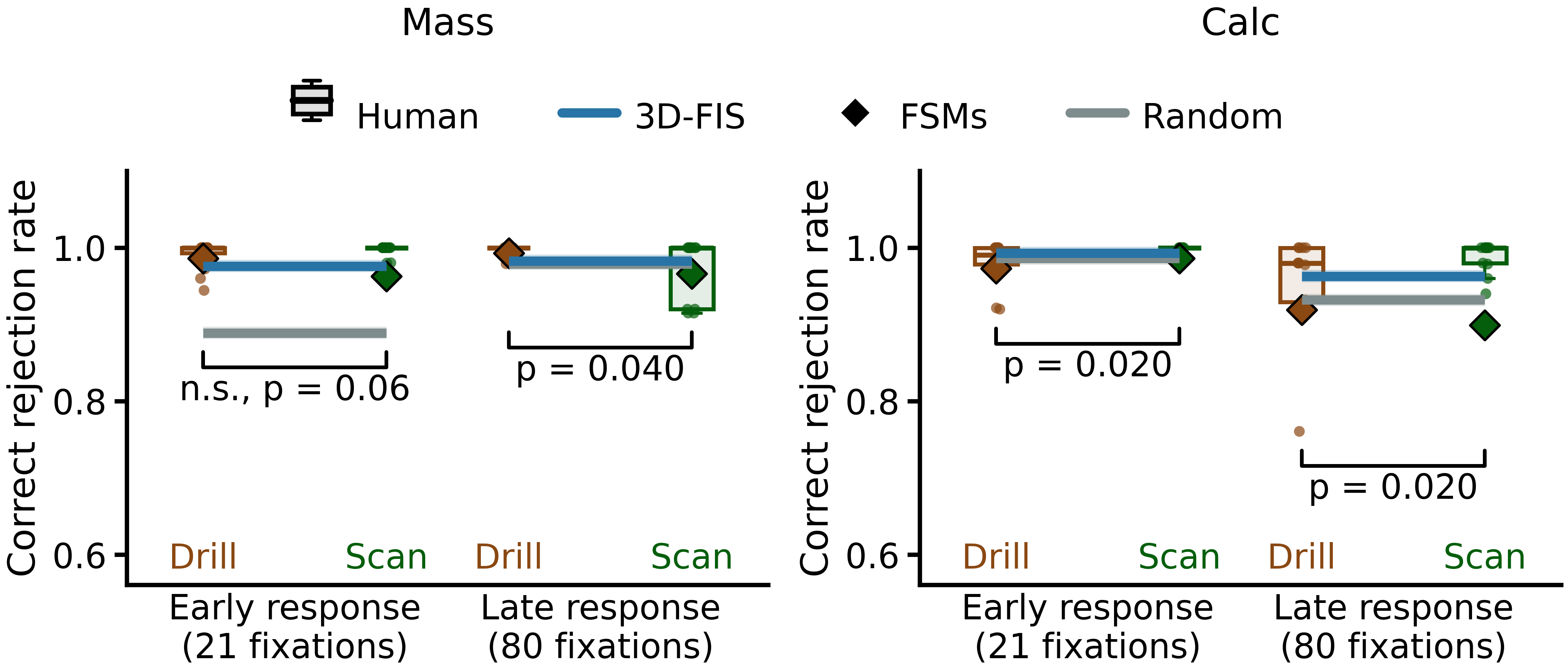}}}
\caption{(A) Hit rates and (B) correct rejection rates of human observers and model searchers in the Mass and Calc experiment.}
\label{fig:mass-calc-all2}
\end{figure}

\clearpage
\begin{figure}[p]
\centering
\setgrid{4}\setrowh{0.50}
\noindent\makebox[\linewidth][c]{%
  \panel{fig:DBT-target-background}{\spanw{2}}{%
    \includegraphics[width=\linewidth,height=\panelmax,keepaspectratio]{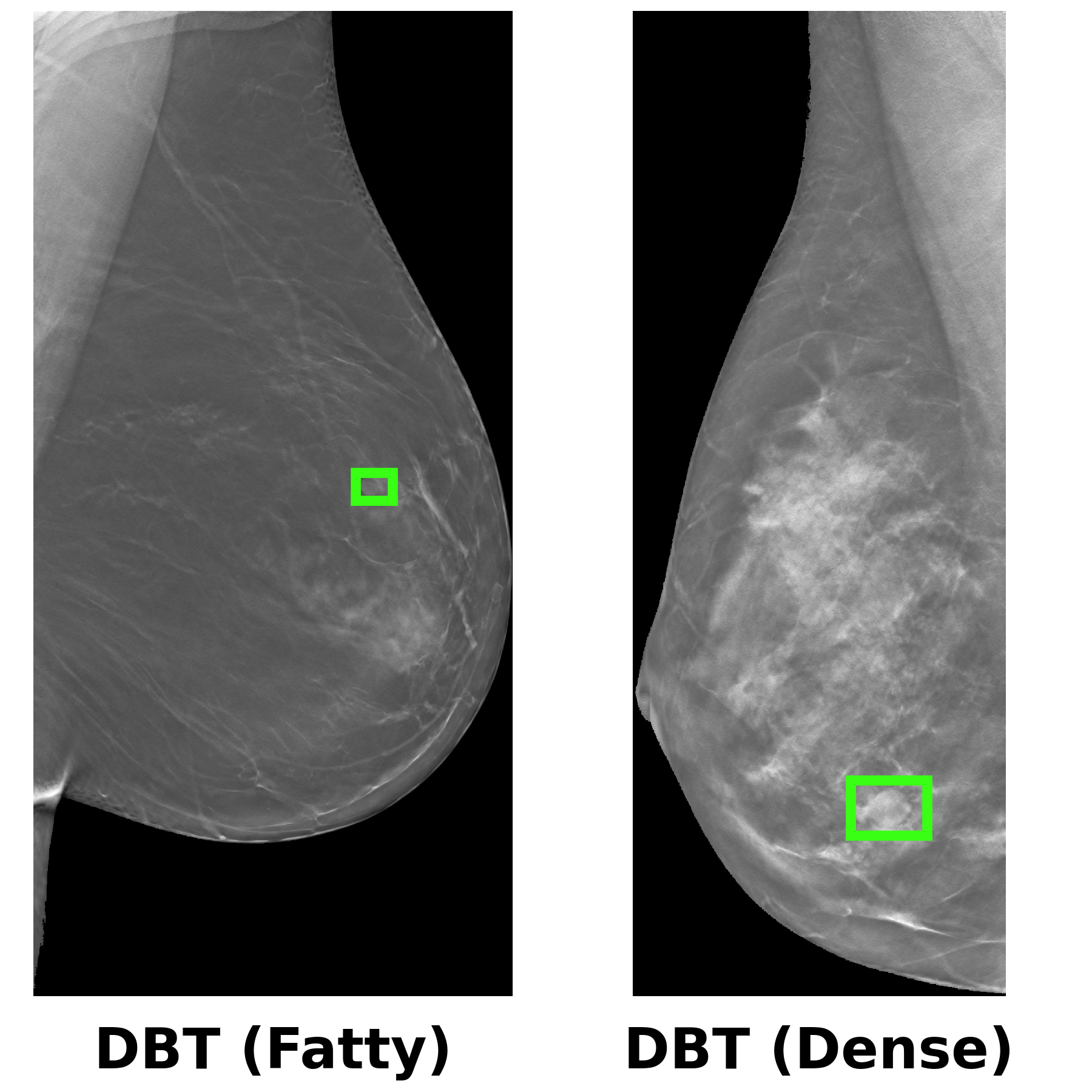}}\pgap
  \panel{fig:dimension-by-density}{\spanw{2}}{%
    \includegraphics[width=\linewidth,height=\panelmax,keepaspectratio]{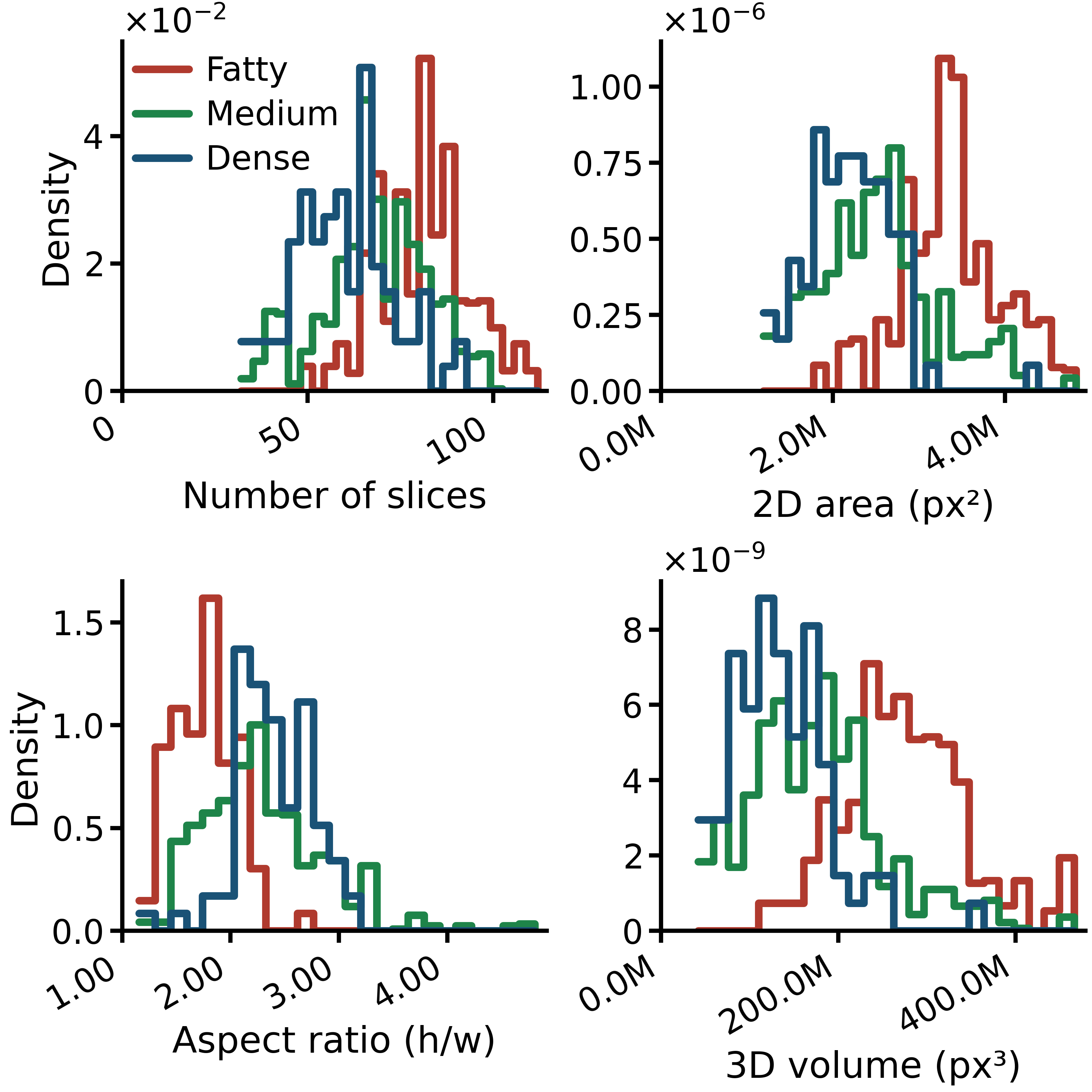}}}
\prow
\noindent\makebox[\linewidth][c]{%
  \panel{fig:DBT-eccentricity}{\spanw{1}}{%
    \includegraphics[width=\linewidth,height=\panelmax,keepaspectratio]{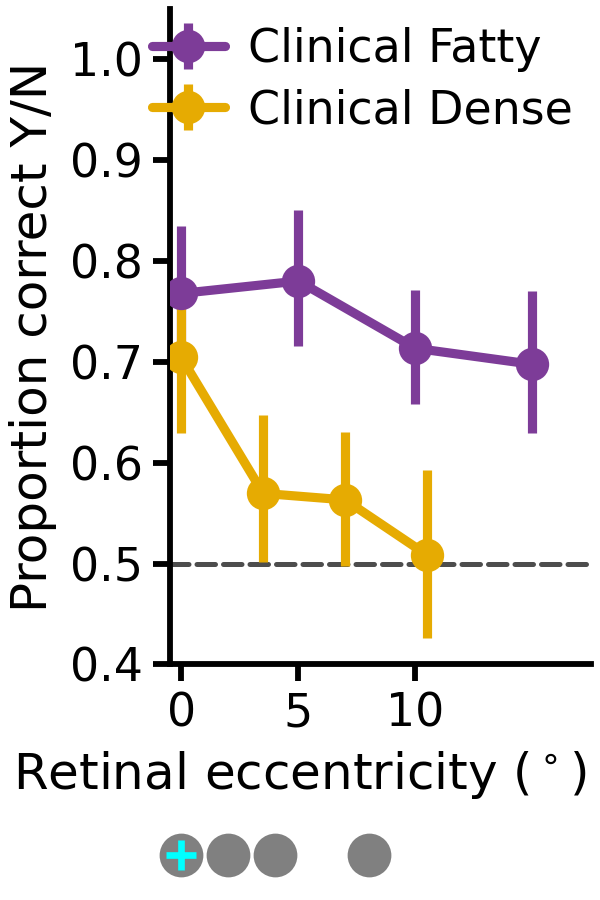}}}
\caption{Examples and dimensions of DBT images, and detection performance across eccentricity. (A) Examples of extremely fatty and dense DBT images. The green bounding box indicates biopsy regions. (B) Histograms of the number of slices, area, aspect ratio, and volume size of extremely fatty and dense DBT images. Bin edges are shared across conditions within each panel (25 bins spanning the pooled range). See Table~\ref{tab:dimension-by-density} for a more quantitative comparison. (C) Detection performance as a function of eccentricity for practiced non-radiologist participants, averaged over various target types in extremely fatty and dense DBT images.}
\label{fig:DBT-image}
\end{figure}

\clearpage
\begin{figure}[p]
\centering
\setrowh{0.78}
\includegraphics[width=\linewidth,height=\panelmax,keepaspectratio]{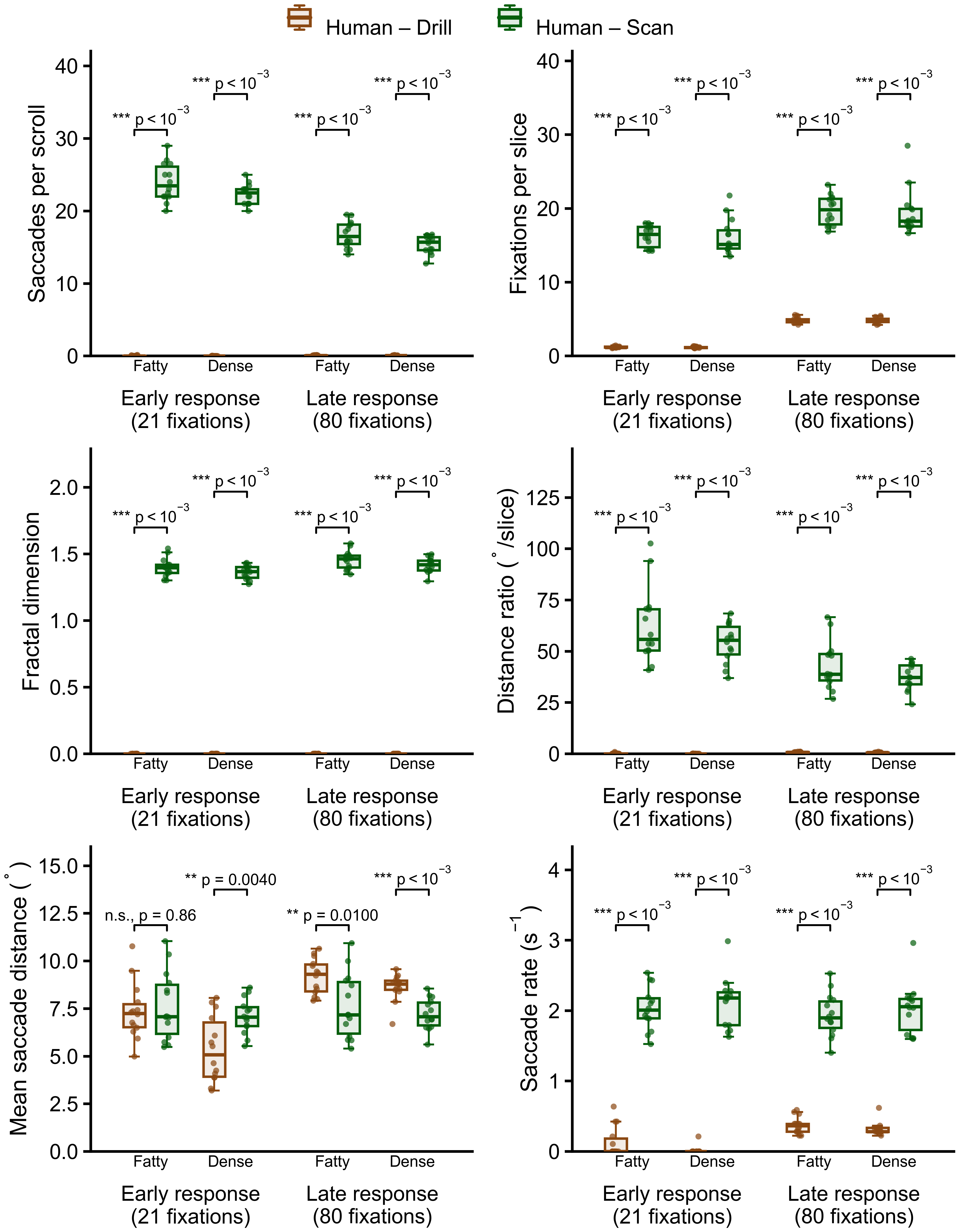}
\caption{Strategy (drilling-vs-scanning) metrics of participants in the experiment with fatty and dense backgrounds. Metrics are shown for the early (21 fixations) and late (80 fixations) responses. Each box is a Tukey box over the 14 participants. Each dot is one participant's median across that condition's trials. Distance ratio is the total within-slice saccade distance ($^\circ$) divided by the total depth traveled (sum of slice-to-slice distances). Mean saccade distance is the total within-slice saccade distance ($^\circ$) divided by the number of within-slice saccades. Saccade rate is the number of within-slice saccades per second. A within-slice saccade is an in-plane displacement of at least 2.67$^\circ$~between temporally consecutive fixations on the same slice.}
\label{fig:fatty-dense-human-strat}
\end{figure}

\clearpage
\begin{figure}[p]
\centering
\setgrid{6}\setrowh{0.17}
\noindent\makebox[\linewidth][c]{%
  \panel{fig:mass-calc-ave-perf}{\spanw{3}}{%
    \includegraphics[width=\linewidth,height=\panelmax,keepaspectratio]{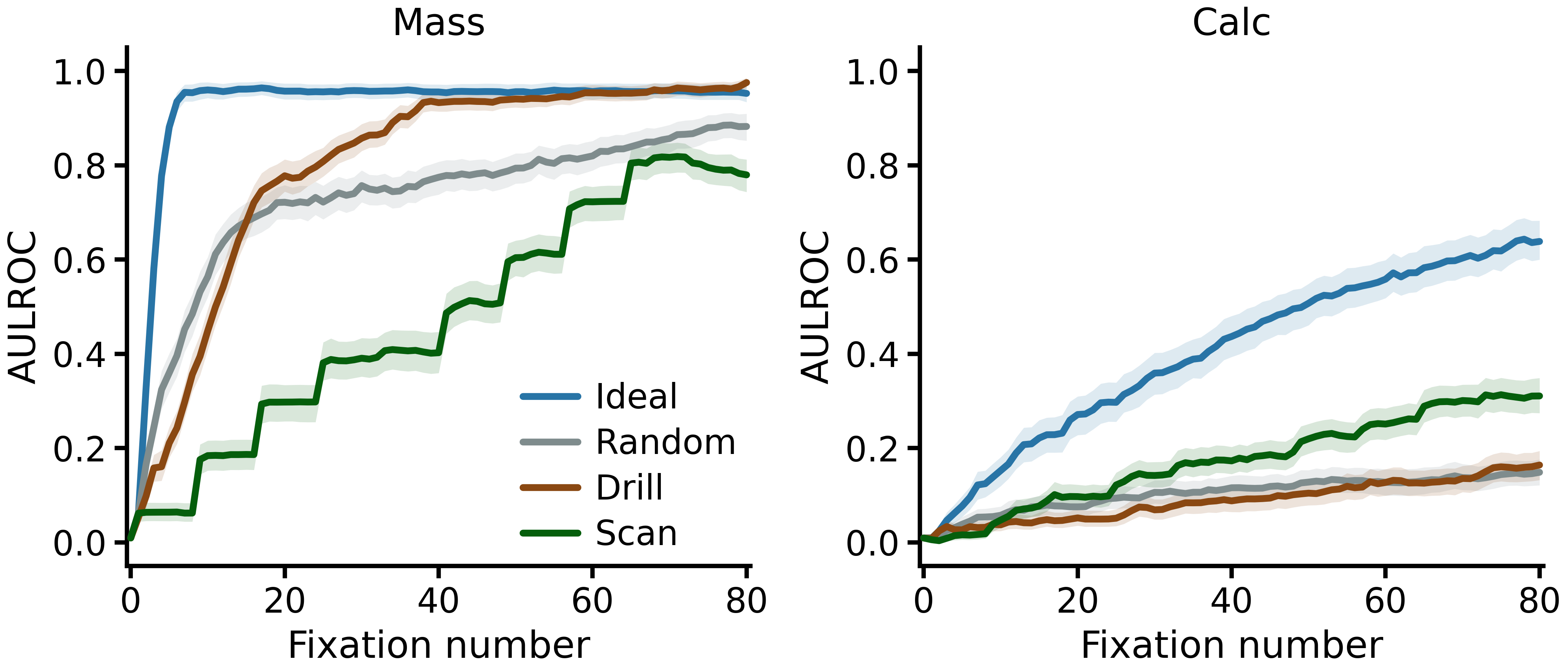}}\pgap
  \panel{fig:mass-calc-z0-perf}{\spanw{3}}{%
    \includegraphics[width=\linewidth,height=\panelmax,keepaspectratio]{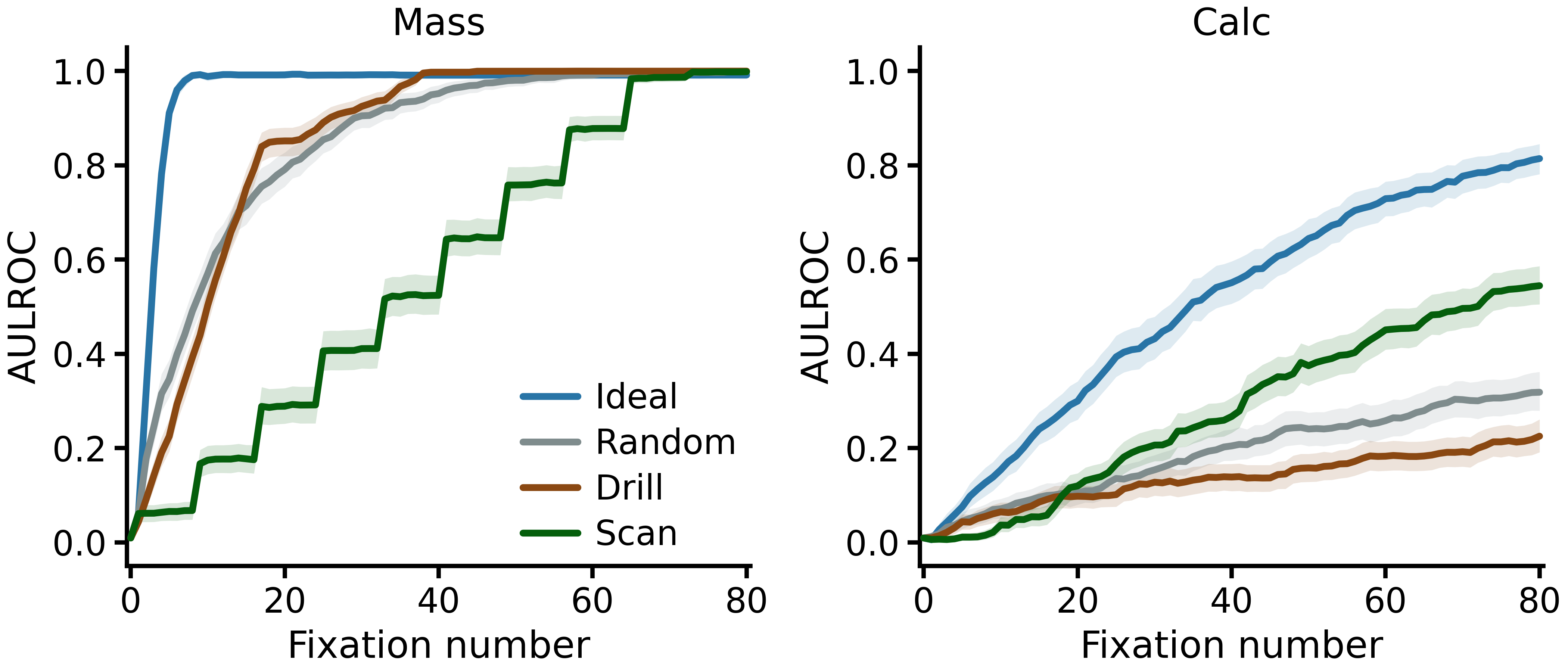}}}
\prow
\noindent\makebox[\linewidth][c]{%
  \panel{fig:calcs-perf}{\spanw{2}}{%
    \includegraphics[width=\linewidth,height=\panelmax,keepaspectratio]{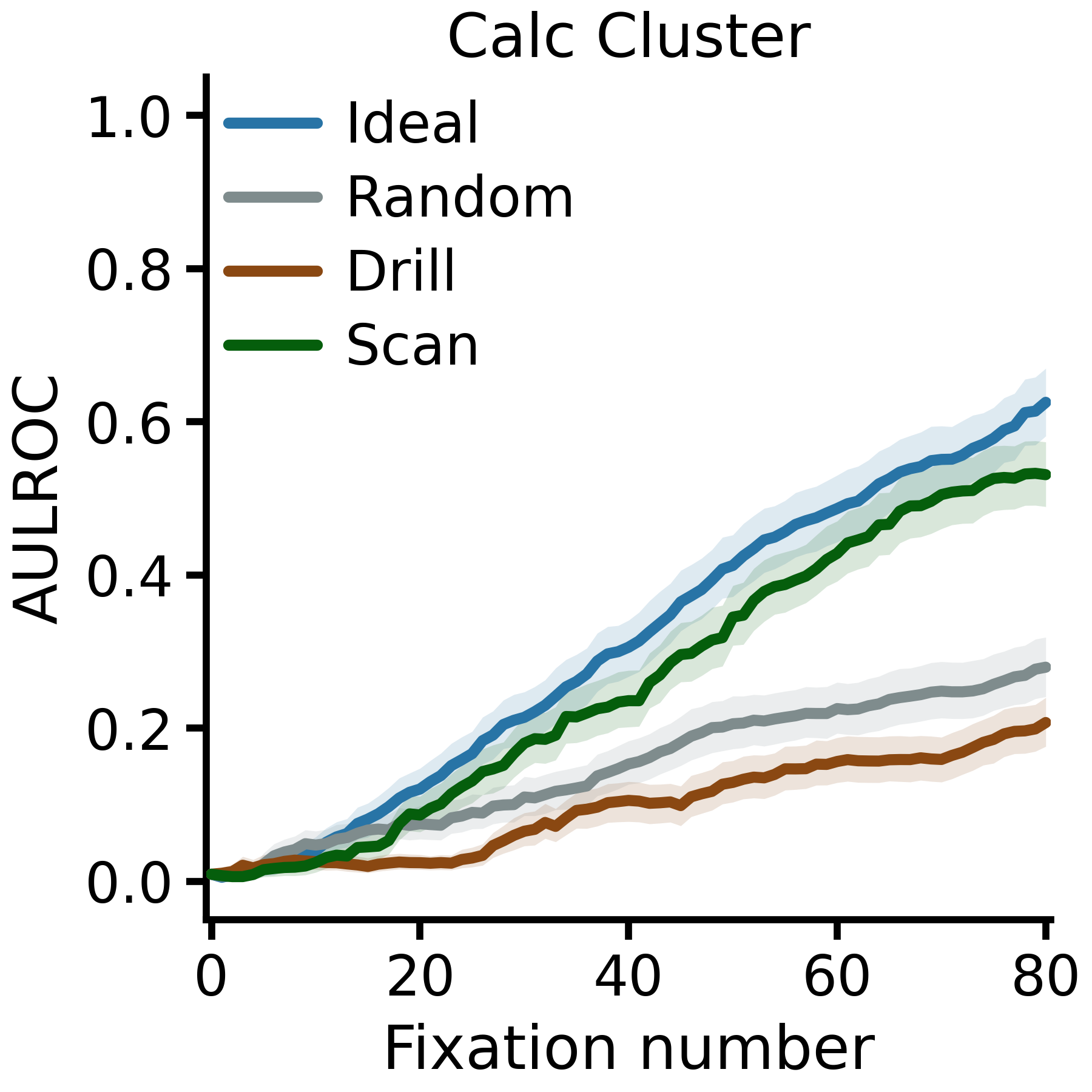}}\pgap
  \panel{fig:calcs-ave-perf}{\spanw{2}}{%
    \includegraphics[width=\linewidth,height=\panelmax,keepaspectratio]{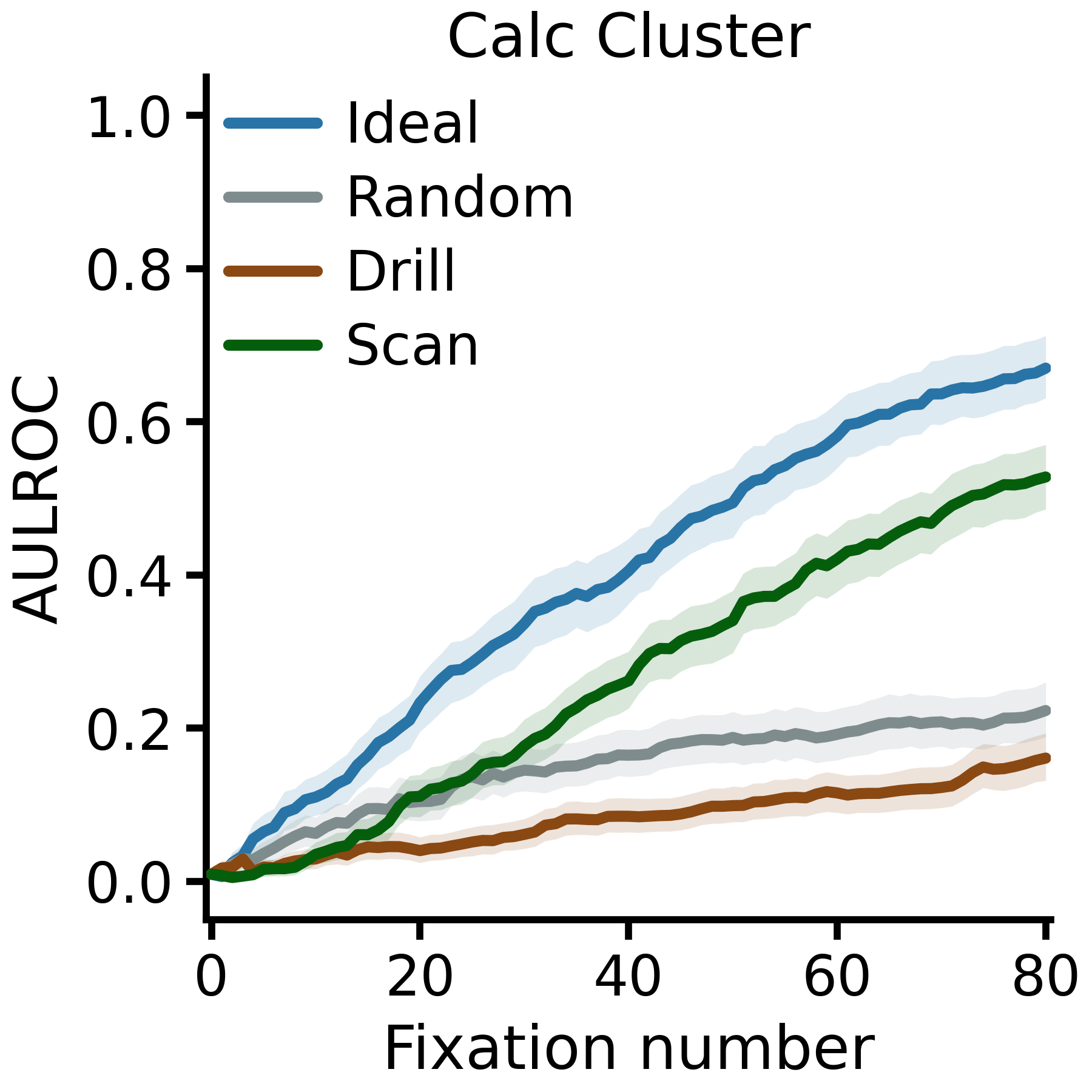}}\pgap
  \panel{fig:calcs-z0-perf}{\spanw{2}}{%
    \includegraphics[width=\linewidth,height=\panelmax,keepaspectratio]{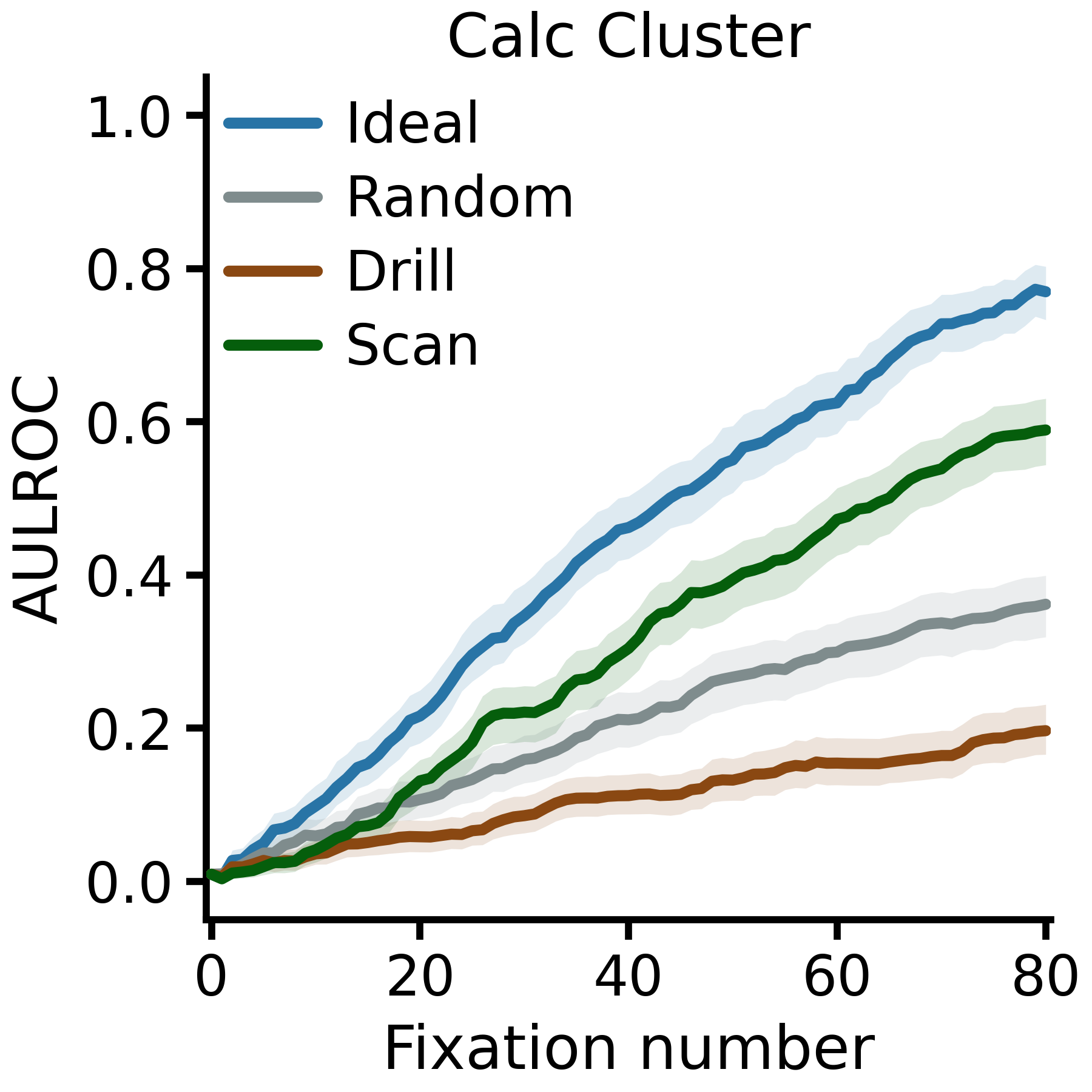}}}
\prow
\noindent\makebox[\linewidth][c]{%
  \panel{fig:3calc-perf}{\spanw{2}}{%
    \includegraphics[width=\linewidth,height=\panelmax,keepaspectratio]{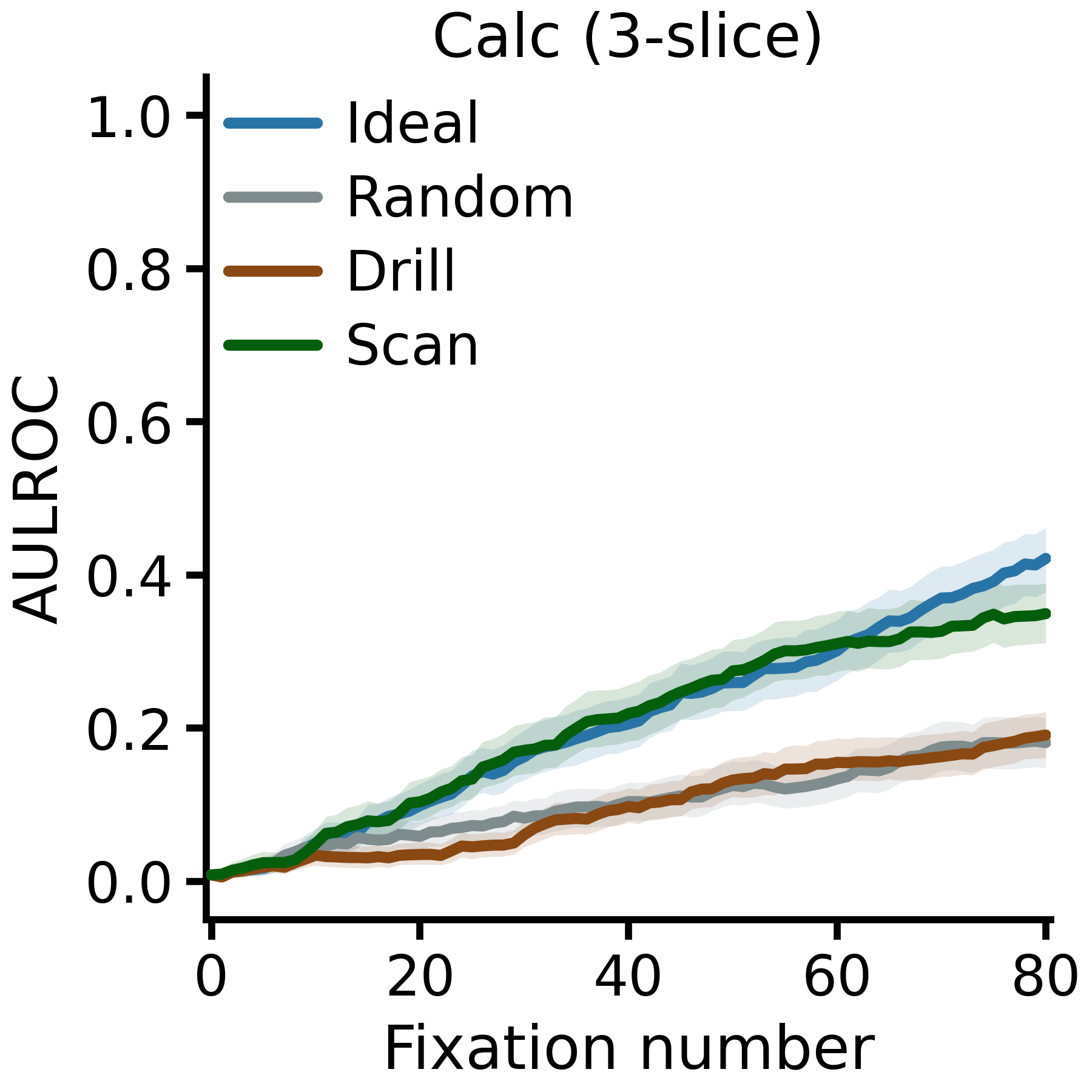}}\pgap
  \panel{fig:3calc-ave-perf}{\spanw{2}}{%
    \includegraphics[width=\linewidth,height=\panelmax,keepaspectratio]{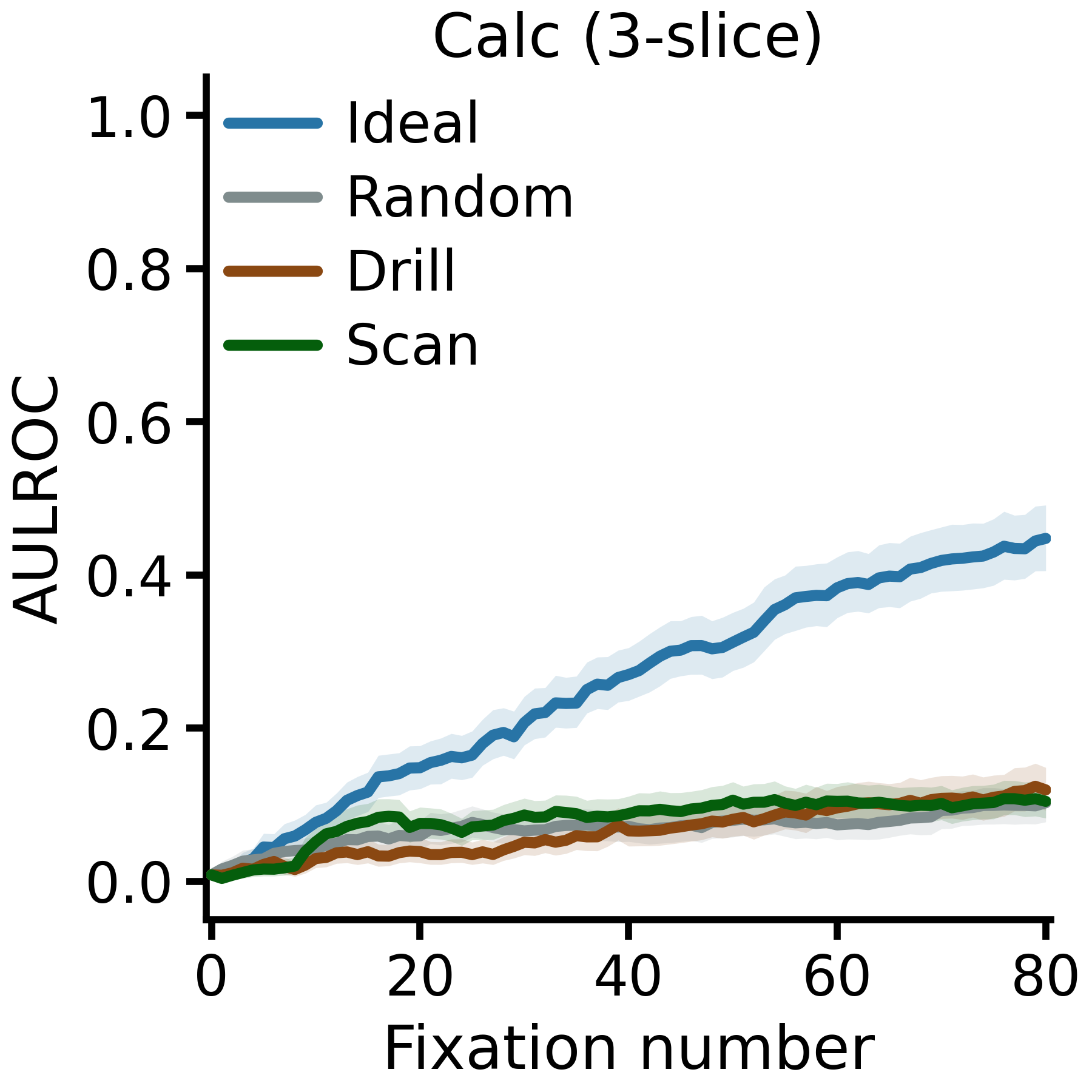}}\pgap
  \panel{fig:3calc-z0-perf}{\spanw{2}}{%
    \includegraphics[width=\linewidth,height=\panelmax,keepaspectratio]{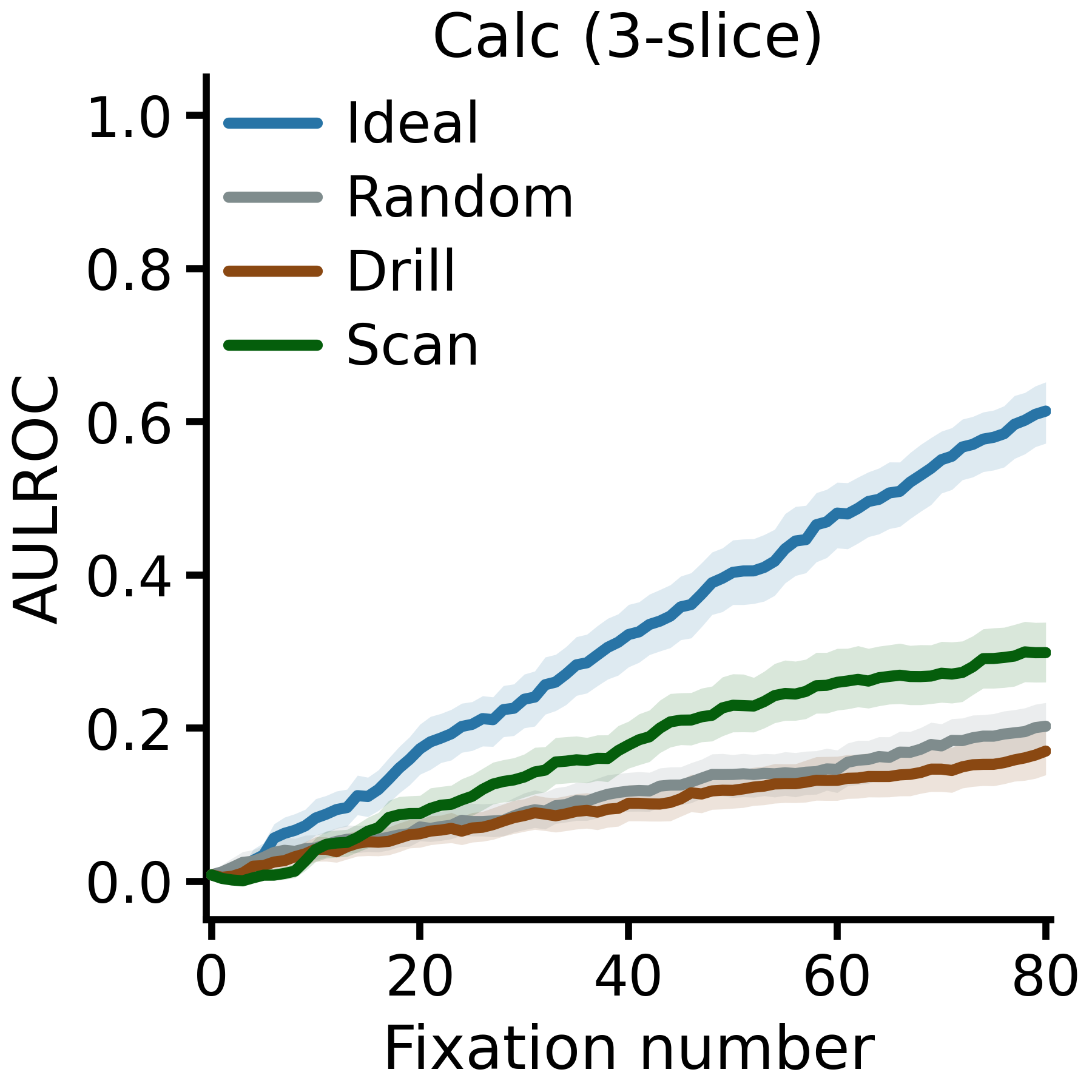}}}
\caption{Model search performance with varying targets and backgrounds similar to those in the experiment with Mass and Calc targets. (A) Mass and Calc targets in a background with separable power-law exponents $\beta_{xy}=2.8011$, $\beta_z=1.5736$, which are the averages of estimates in extremely dense and fatty DBT images. (B) Mass and Calc targets in a background with $\beta_{xy}=2.8$ and $\beta_z=0$, without interslice noise correlation. (C--E) Calc Cluster target (10 Calc patches at random non-overlapping positions on a Mass-sized canvas) in a background with (C) $f^{-2.8}$, (D) $\beta_{xy}=2.8011$, $\beta_z=1.5736$, and (E) $\beta_{xy}=2.8011$, $\beta_z=0$. (F--H) 3-slice Calc target in a background with (F) $f^{-2.8}$, (G) $\beta_{xy}=2.8011$, $\beta_z=1.5736$, and (H) $\beta_{xy}=2.8011$, $\beta_z=0$.}
\label{fig:mass-calc-variate}
\end{figure}

\clearpage
\begin{figure}[p]
\centering
\setrowh{0.7}
\includegraphics[width=\linewidth,height=\panelmax,keepaspectratio]{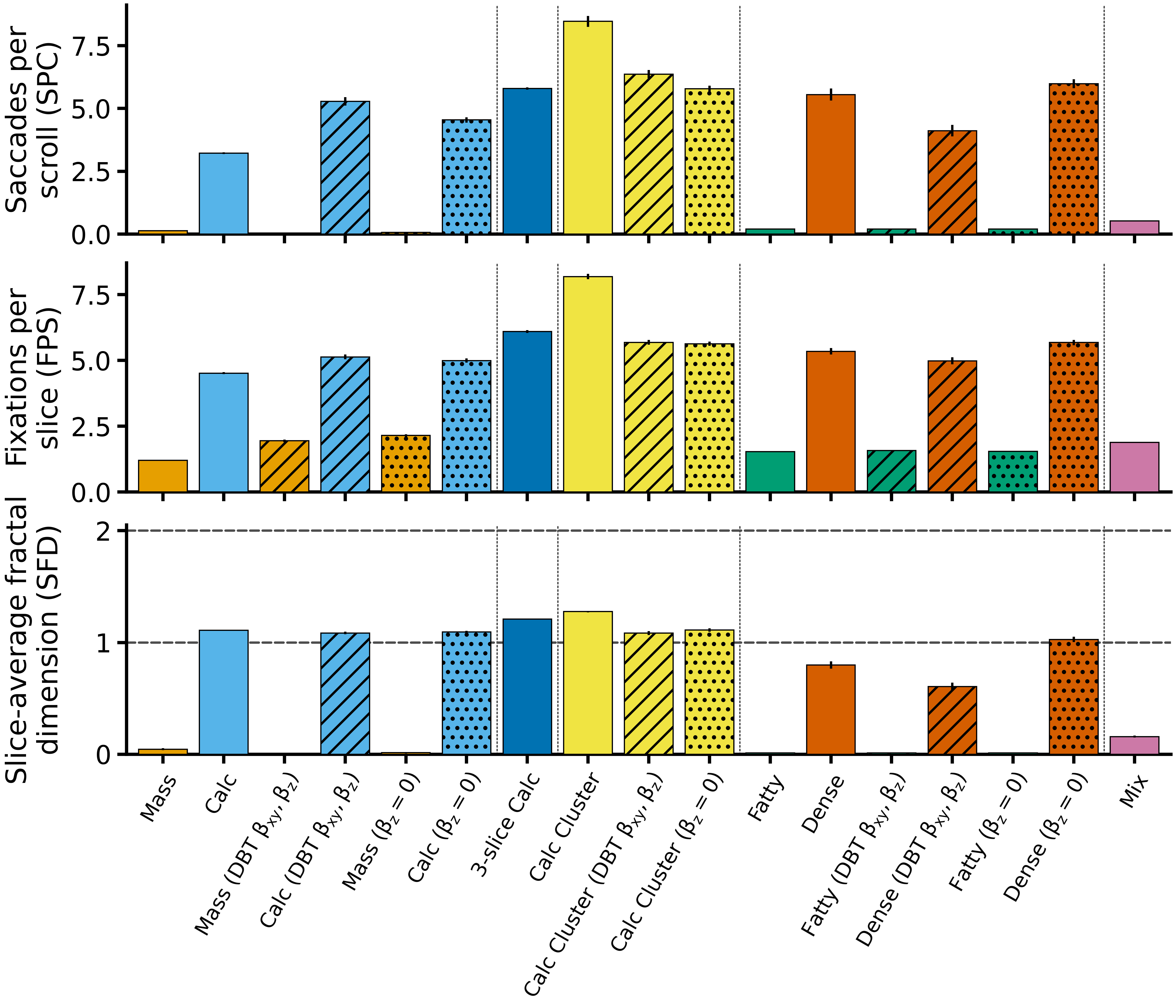}
\caption{Saccades per scroll, fixations per slice, and slice-averaged fractal dimension of the 3D-FIS across target and background conditions. Saccades per scroll and fractal dimension were evaluated at the first fixation count reaching 90\% of the proportion correct at the final fixation. Fixations per slice was evaluated over the first 20 fixations. For Mass, Calc, 3-slice Calc, and Calc Cluster, the DBT exponent label (DBT $\beta_{xy},\beta_z$) denotes the mean exponents from fatty and dense DBT images ($\beta_{xy}=2.8011$, $\beta_z=1.5736$). For Fatty and Dense with that label, $\beta_z$ was set equal to the DBT-derived $\beta_{xy}$ for the corresponding density. The label ($\beta_z=0$) denotes backgrounds without interslice noise correlation. The plotted 3-slice Calc target spans three slices and uses the original $f^{-2.8}$ background. Calc Cluster consists of 10 non-overlapping Calc patches placed at random on a Mass-sized canvas. Mix denotes the mixed-density background. Conditions with proportion correct below 0.60 at the final fixation were omitted. Error bars show 95\% bootstrap confidence intervals of the mean across trials.}
\label{fig:drill-scan-all}
\end{figure}

\clearpage
\begin{figure}[p]
\centering
\setgrid{1}\setrowh{0.34}
\noindent\makebox[\linewidth][c]{%
  \panel{fig:fatty-dense-iso-perf}{\spanw{1}}{%
    \includegraphics[width=\linewidth,height=\panelmax,keepaspectratio]{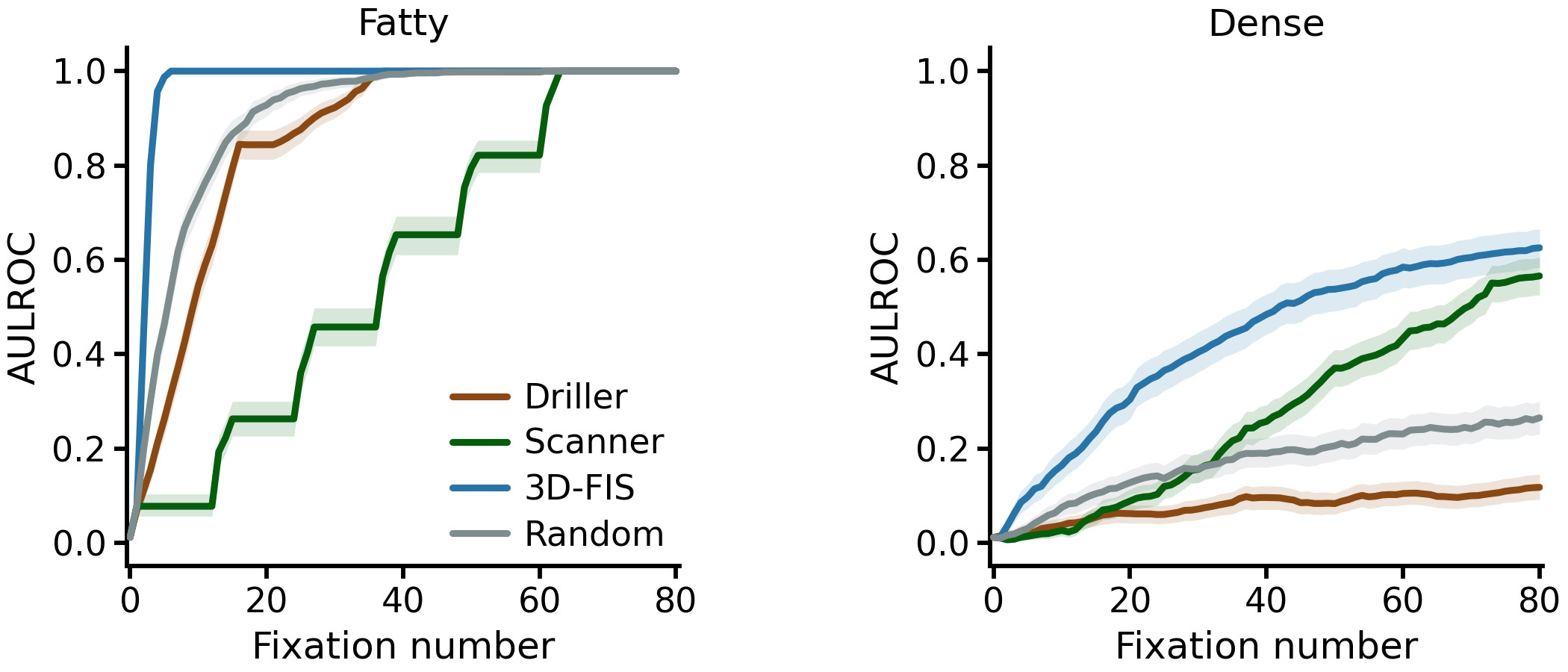}}}
\prow
\noindent\makebox[\linewidth][c]{%
  \panel{fig:fatty-dense-z0-perf}{\spanw{1}}{%
    \includegraphics[width=\linewidth,height=\panelmax,keepaspectratio]{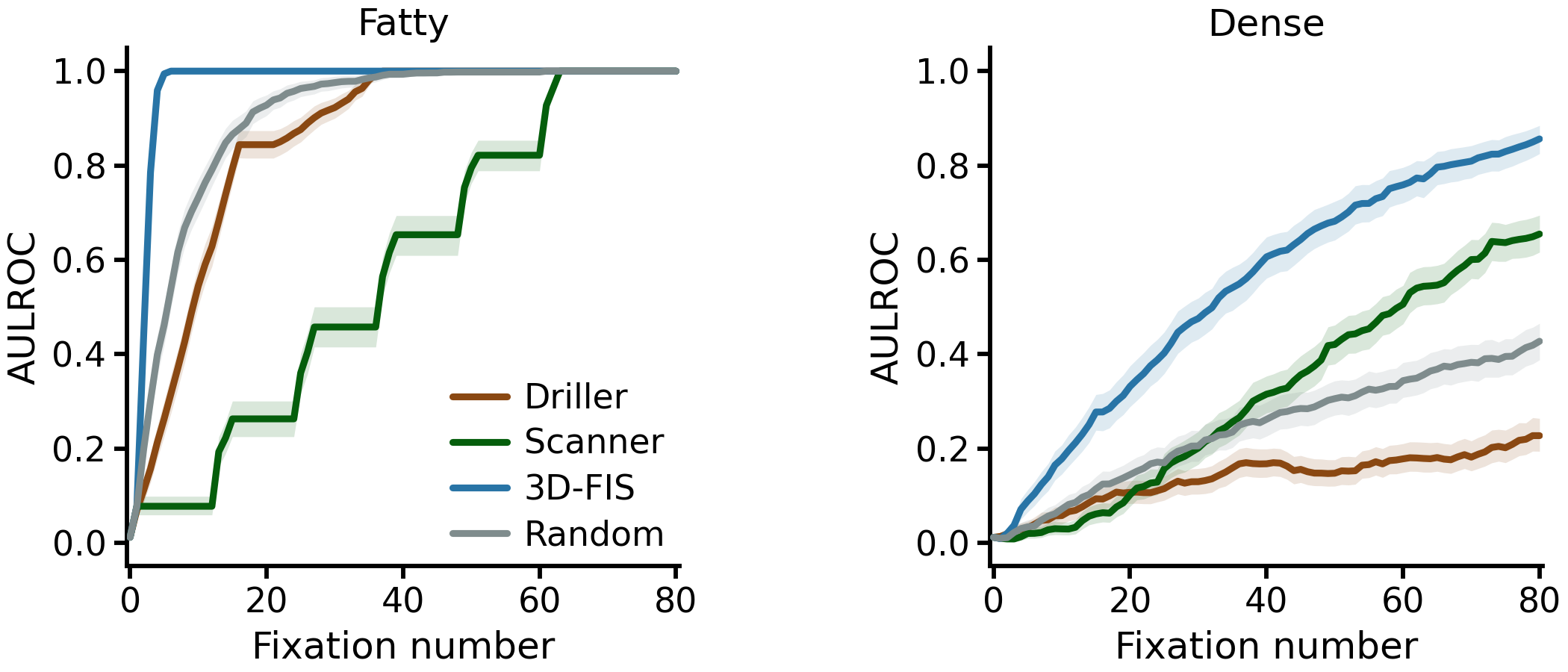}}}
\caption{Model search performance with varying backgrounds similar to those in the experiment in fatty and dense backgrounds. (A) Background with separable power exponent $\beta_z$ set to be the same as $\beta_{xy}$, per density condition. (B) Background with separable $\beta_z=0$, and with $\beta_{xy}$ per density condition.}
\label{fig:fatty-dense-variate}
\end{figure}

\clearpage
\begin{figure}[p]
\centering
\setrowh{0.65}
\includegraphics[width=\linewidth,height=\panelmax,keepaspectratio]{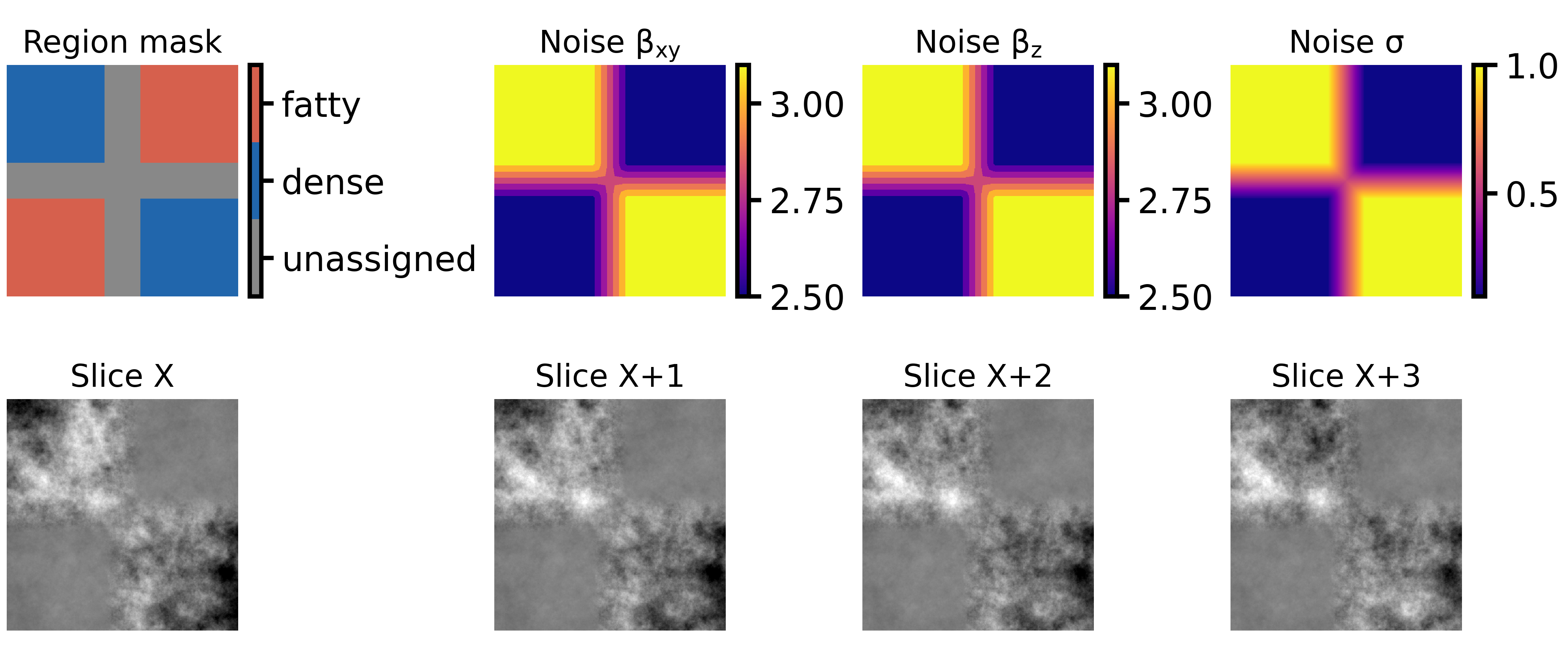}
\caption{Values of parameters for constructing mixed-density images. First row: smooth transition between fatty and dense regions by adjusting the exponent and contrast parameters based on spatial distance. Second row: example of a mixed-density image with multiple slices.}
\label{fig:mix-parameter-example}
\end{figure}

\clearpage
\begin{table}[!ht]
\centering
\caption{Mean (standard deviation) of image dimensions of the DBT volumes presented in each breast-density condition.}
\label{tab:dimension-by-density}
\fontsize{10}{12}\selectfont
\setlength{\tabcolsep}{3pt}
\renewcommand{\arraystretch}{1.25}
\begin{tabular*}{\linewidth}{@{\extracolsep{\fill}}lcccc@{}}
\toprule
& Number of slices & 2D area ($\mathrm{px}^2$) & Aspect ratio (h/w) & 3D volume ($\mathrm{px}^3$)\\
\midrule
Fatty & 80.9 (12.3) & $3.38\times10^{6}$ ($5.74\times10^{5}$) & 1.76 (0.274) & $2.75\times10^{8}$ ($7.09\times10^{7}$)\\
Medium & 68.2 (14.2) & $2.53\times10^{6}$ ($6.96\times10^{5}$) & 2.31 (0.563) & $1.78\times10^{8}$ ($7.61\times10^{7}$)\\
Dense & 60 (12.8) & $2.2\times10^{6}$ ($5.02\times10^{5}$) & 2.4 (0.349) & $1.36\times10^{8}$ ($5.37\times10^{7}$)\\
\bottomrule
\end{tabular*}
\end{table}

\begin{table}[!ht]
\centering
\caption{Volume-normalized estimates of clinical fixation counts under the assumption that fixation counts scale linearly with search volume. Pixels with * were not reported and were estimated from medical imaging devices. Pixels/$^\circ$~with * were not reported and are typical values. The number of fixations marked with * was not reported and was estimated from search time and 180--330~ms per fixation \cite{35thSirRayner2009}. The reference experiment is the Mass vs. Calc experiment in our study; the other two experiments in our study share the scaling logic.}
\label{tab:clinical-time-window}
\fontsize{8}{9.5}\selectfont
\setlength{\tabcolsep}{1.6pt}
\renewcommand{\arraystretch}{1.3}
\begin{tabular*}{\linewidth}{@{\extracolsep{\fill}}>{\raggedright\arraybackslash}p{2.74cm}*{2}{>{\centering\arraybackslash}p{1.3cm}}>{\centering\arraybackslash}p{1.68cm}>{\centering\arraybackslash}p{1.32cm}*{2}{>{\centering\arraybackslash}p{1.64cm}}>{\centering\arraybackslash}p{1.65cm}>{\centering\arraybackslash}p{1.85cm}@{}}
\toprule
Study & Pixels & Pixels/$^\circ$ & Field of view (${^\circ}^2$) & Number of slices & Volume size ratio & Search time (min) & Number of fixations & Number of fixations matched to our study\\
\midrule
ours (Mass vs. Calc experiment) & 512 $\times$ 512 & 32 & 256 & 21 & 1 & / & / & /\\
Good \textit{et al.} \cite{DigitalBreastGood2008} & 1664 $\times$ 2048* & 65--75* & 605.8--806.6 & 60--80 & 6.76--12.00 & $2.72\pm1.44$ & 233--1387* & 19--205\\
Gur \textit{et al.} \cite{DigitalBreastGur2009} & 1664 $\times$ 2048* & 65--75* & 605.8--806.6 & 50--90 & 5.63--13.50 & $2.05\pm1.46$ & 107--1170* & 8--208\\
Drew \textit{et al.} \cite{ScannersDrillersDrew2013} & 512 $\times$ 512 & 30.2--35.9 & 203.4--287.4 & 121--290 & 4.58--15.50 & $\sim$3 (58\% of trials) & 545--1000* & 35--218\\
Aizenman \textit{et al.} \cite{ComparingSearchAizenman2017} & 1996 $\times$ 2457 & 67 & 1092.5 & 52--79 & 10.57--16.06 & $\sim$1.22 & 222--407* & 14--39\\
Lago \textit{et al.} \cite{UnderexplorationThreeDimensionalLago2021} (Figure 4. Radiologists) & 2048 $\times$ 1792 & 65--75* & 652.4--868.6 & 64 & 7.77--10.34 & 0.53--0.85 & 96--283* & 9--36\\
Lago \textit{et al.} \cite{UnderexplorationThreeDimensionalLago2021} (Figure 3. Normal search time) & 1024 $\times$ 820 & 45 & 414.7 & 100 & 7.71 & 0.31--0.65 & 56--216* & 7--28\\
Lago \textit{et al.} \cite{UnderexplorationThreeDimensionalLago2021} (Figure 3. Extended search time) & 1024 $\times$ 820 & 45 & 414.7 & 100 & 7.71 & 2.11--2.20 & 384--733* & 50--95\\
\bottomrule
\end{tabular*}
\end{table}

\end{document}